\documentclass[a4paper,11pt]{article}
\pdfoutput=1
\usepackage{xcolor}

\usepackage{neutralstyle}
\usepackage{amsmath,amssymb,amsfonts} 
\usepackage{graphicx}
\usepackage[utf8]{inputenc}
\usepackage{slashed}
\usepackage{bbold}
\usepackage{subcaption}
\usepackage{physics}
\usepackage{enumitem}
\usepackage{mathtools}
\numberwithin{equation}{section}
\numberwithin{figure}{section}
\numberwithin{table}{section}
\usepackage{pdftexcmds}
\def\qsection{00_front}

\usepackage{cleveref}
\crefname{figure}{figure}{figures}
\crefname{subfigure}{figure}{figures}
\crefname{table}{table}{tables}
\allowdisplaybreaks[3]

\newcommand{\ie}{\textit{i.e.}~}
\newcommand{\eg}{\textit{e.g.}~}

\newcommand{\citere}[1]{ref.~\cite{#1}}
\newcommand{\citeres}[1]{refs.~\cite{#1}}

\newcommand{\bdry}{boundary}
\newcommand{\Bdry}{Boundary}

\newcommand{\Sym}{\mathrm{Sym}}
\newcommand{\Kff}{\mathcal{K}_{\rm FF}}
\newcommand{\Hrem}{\mathcal{H}}
\newcommand{\Hint}{\mathrm{H}}
\newcommand{\HFF}{\mathcal{H}_{\mathrm{FF}}}
\newcommand{\hatKff}{\hat{\mathcal{K}}_{\rm FF}}
\newcommand{\vref}{\eta}
\newcommand{\A}{\mathcal{A}}
\newcommand{\BCT}{\delta_{B} \A}
\newcommand{\UVCT}{\delta_{UV}\A}
\newcommand{\UV}{{\rm UV}}
\newcommand{\Rop}{\overline{R}}
\newcommand{\UVb}[1]{{\rm UV}\left[#1\right]}
\newcommand{\lp}[2]{\ell_{#1}^{[#2]}}
\newcommand{\nintII}{\int_{\!\ell_1\ell_2}\!}
\newcommand{\epsIR}{\epsilon}
\newcommand{\MUV}{M}
\newcommand{\DM}[2][0]{\ifcase#1 #2^2-M^2\or(#2^2-M^2)\else(#2^2-M^2)^{#1}\fi}
\newcommand{\MSb}{\overline{\rm{MS}}}
\newcommand{\nf}[1]{n_f^{(#1)}}
\newcommand{\na}{n_\gamma}
\newcommand{\diag}{C}

\definecolor{figblue}{RGB}{150,173,232}
\definecolor{figorange}{RGB}{245,166,35}
\definecolor{figred}{RGB}{223,74,74}

\author[a]{Charalampos Anastasiou,}
\emailAdd{babis@phys.ethz.ch}
\author[a]{Christian Biello,}
\emailAdd{cbiello@phys.ethz.ch}
\author[a]{Andrea Favorito,}
\emailAdd{afavorito@phys.ethz.ch}
\author[a]{Giulio Gambuti,}
\emailAdd{ggambuti@phys.ethz.ch}
\author[a]{Roshni Sahoo,}
\emailAdd{rsahoo@phys.ethz.ch}
\author[b]{George Sterman}
\emailAdd{george.sterman@stonybrook.edu}
\affiliation[a]{Institute for Theoretical Physics, ETH Zurich,\\8093 Z\"urich, Switzerland}
\affiliation[b]{ C.N.\ Yang Institute for Theoretical Physics and\\Department of Physics and Astronomy,\\Stony Brook University,\\Stony Brook NY, 11794-3840 USA}

\preprint{YITP-SB-2026-20}
\title{A general construction of locally finite two-loop\\[2mm] amplitudes in massless Quantum Electrodynamics}

\hypersetup{pdftitle={A general construction of locally finite two-loop amplitudes in massless Quantum Electrodynamics},
    pdfauthor={C. Anastasiou, C. Biello, A. Favorito, G. Gambuti, R. Sahoo, G. Sterman}}

\abstract{
We construct two-loop integrands in Feynman gauge for scattering amplitudes in massless Quantum Electrodynamics (QED) with arbitrary external states 
that are locally free of non-integrable ultraviolet (UV) and infrared (IR) singularities.
All UV divergences are removed via a new local renormalisation scheme, for which we compute the corresponding counterterms up to two loops. The IR factorisation of the integrands in any soft or collinear limit is achieved by introducing a set of local counterterms that vanish upon integration and take the form of universal, non-local Feynman rules. We then derive a set of scalar soft and collinear factors, and assemble them into an integrand-level scalar IR subtraction formula which reproduces the known IR structure of two-loop abelian amplitudes in dimensional regularisation.
We verify the finiteness of a range of finite-remainder amplitude integrands numerically in all their
singular limits. This work opens the way to the
direct numerical evaluation of arbitrary two-loop QED amplitudes in four dimensions.
}

\begin{document}
\maketitle

\input{figures/figures}

\def\qsection{01_introduction}\section{Introduction}
\label{sec:intro}

The factorisation of scattering amplitudes in their soft and collinear limits is
one of the best understood properties of gauge theories. Its origin lies in the
pinch singularities of Feynman integrals and their classification through the
Landau equations~\cite{Landau:1960jol,Coleman:1965xm,Sterman:1978bi,Sterman:1978bj,Libby:1978qf}, systematised as the regions of the asymptotic expansion~\cite{Beneke:1997zp} of
amplitudes~\cite{Gardi:2022khw,Ma:2023hrt,Gardi:2024axt,Jones:2024mfg,Ma:2025emu,Ma:2026pjx}. It underlies both the cancellation of infrared divergences in inclusive
observables~\cite{Bloch:1937pw,Kinoshita:1962ur,Lee:1964is} and the factorisation theorems of
perturbative QCD~\cite{Collins:1989gx,Sterman:1995fz,Collins:2011zzd}. At the level of
integrated amplitudes, the infrared singularities are determined by universal soft
and collinear functions~\cite{Akhoury:1978vq,Sen:1982bt,Collins:1989bt,Korchemsky:1994jb,Catani:1998bh,Sterman:2002qn,Aybat:2006wq,Aybat:2006mz,Dixon:2008gr,Becher:2009cu,Gardi:2009qi,Gardi:2009zv,Ferroglia:2009ii,Becher:2019avh,Agarwal:2021ais},
a structure that is manifest in soft-collinear effective
theory~\cite{Bauer:2000yr} with all-order studies in~\citeres{Feige:2014wja,Erdogan:2014gha,Ma:2019hjq}. Factorisation is nevertheless
subtle: in hadronic collisions, strict collinear factorisation is violated in
space-like collinear limits~\cite{Catani:2012iw,Forshaw:2012bi,Schwartz:2017nmr,Buccioni:2026mfg,Chen:2026dnj},
Glauber-phase effects give rise to super-leading logarithms in non-global
observables~\cite{Becher:2021zkk,Becher:2023mtx}, and only recently has it been shown
how factorisation is restored~\cite{Becher:2024kmk,Becher:2025igg,Banfi:2025mra,Becher:2026kbr}. 

Whether, and how, the same
factorisation can be made to hold \emph{locally} (at the level of the loop integrand)
is a deep question in its own right: the factorisation of
integrated amplitudes relies on cancellations among diagrams, on Ward identities and
on the freedom to shift loop momenta, none of which is automatic point by point in
loop-momentum space.

The present work builds on the framework for isolating singularities at integrand level described in~\citere{Anastasiou:2020sdt}, in which the two-loop integrand of an amplitude is modified by terms that integrate to zero, which we will be referring to as \emph{\bdry{} counterterms} in this paper, so that it factorises locally in every infrared limit. The singularities can then be
removed by local counterterms built from universal soft and collinear factors,
leaving an integrand that is integrable in four dimensions. The framework has been
applied to the two-loop QED amplitudes for off-shell multi-photon production in
$e^+e^-$ annihilation~\cite{Anastasiou:2020sdt}, and to the two-loop QCD corrections
to the production of massive electroweak bosons, in quark annihilation~\cite{Anastasiou:2022eym,Campbell:2026dsk} and
through gluon fusion~\cite{Anastasiou:2024xvk}, and to photoproduction in quark
annihilation~\cite{Anastasiou:2025cvy}. A similar framework has been used in
three-loop form factors~\cite{Haindl:2025jte}, gluon-fusion Higgs-boson production with a jet~\cite{Venkata:2026hox} and real-virtual corrections to
electroweak production~\cite{Anastasiou:2026kpm}, where both the loop and the real
radiation are treated locally.
In all these cases, the infrared singularities are associated with at most a
single dipole, \ie with only two external states which can take part in IR-singular configurations.

In this paper we go further and investigate the local
singular structure of amplitudes with several jets. To this
end, we consider massless quantum electrodynamics and construct locally finite
two-loop integrands for amplitudes with an arbitrary number of external fermions
and photons, and hence of collinear directions. Our construction leads to three
main results:
\begin{itemize}
    \item \emph{local renormalisation}: we define local UV counterterms for the
    fermion, the vertex and the light-by-light subgraphs
    at any loop order. Those for photon self-energies are computed up to two loops. These counterterms remove the UV divergences locally while ensuring that 
    the vertex and fermion-field renormalisation constants coincide at the integrated level ($Z_1=Z_2$), 
    and the four-photon counterterm integrates to zero, as required by gauge invariance;
    \item \emph{local factorisation}: for amplitudes up to two loops, 
    we introduce \bdry{} counterterms which
    integrate to zero and are themselves UV finite, and which make the integrand
    factorise onto the product of a lower-order integrand and a scalar factor
    in all soft and collinear limits. They take the form of non-local
    Feynman rules for one- and two-loop vertex and propagator insertions, and are
    universal: once derived, they apply to any QED process, irrespective of the
    number and type of external states;
    \item \emph{local subtraction}: we define finite-remainder integrands 
    by removing the physical singularities with a new formula, built from 
    the scalar soft and collinear kernels mentioned above. 
    The integrated version of our subtraction formula reproduces 
    the known infrared poles of generic two-loop amplitudes in abelian theories.
\end{itemize}
Beyond its conceptual interest, local factorisation has a practical consequence:
once the singularities of the integrand are isolated and removed locally, the
finite remainders of amplitudes can be evaluated by direct numerical integration
over the loop momenta, in four dimensions. This requires a
representation of the integrand suited to numerical integration, and substantial
progress has been made in this direction in recent years. A central role is played by
the loop-tree duality~\cite{Catani:2008xa,Bierenbaum:2010cy,Buchta:2015wna,Runkel:2019yrs,Capatti:2019ypt,Capatti:2019edf,Aguilera-Verdugo:2020set,Aguilera-Verdugo:2020kzc,Capatti:2020ytd,Ramirez-Uribe:2020hes,Sborlini:2021owe},
which recasts loop integrals as phase-space-like integrals over on-shell
momenta, and its applications to threshold
singularities~\cite{Kermanschah:2021wbk,Kermanschah:2022mpb,Capatti:2022mly} and local
renormalisation~\cite{Rios-Sanchez:2024xtv}. Related momentum-space representations include time-ordered
perturbation theory~\cite{Sterman:1993hfp,Sterman:2023xdj}, cross-free
families~\cite{Capatti:2023shz} and flow-oriented perturbation
theory~\cite{Borinsky:2022msp,Salas-Bernardez:2023aqt}. Local
unitarity~\cite{Capatti:2020xjc,Capatti:2021bsm,Capatti:2022tit,Capatti:2023omc} extends
these ideas to differential cross sections that are locally free of infrared
singularities, and has been applied to light-by-light scattering at next-to-leading
order (NLO)~\cite{AH:2023kor} and to next-to-next-to-leading order (NNLO) corrections to
$\gamma\gamma\to Q\bar Q$~\cite{Capatti:2025khs}. 
The direct numerical integration of integrands which feature threshold singularities requires further care. The method of contour deformation \cite{Soper:1999xk,Becker:2010ng} embeds the loop momenta in a complex space where an integration contour that avoids the corresponding poles can be traced. As a more recent alternative, threshold subtraction~\cite{Kermanschah:2021wbk} removes these singularities via local counterterms which are then added back after analytic integration. The latter method was applied to the $N_f$ contribution to
electroweak vector-boson production~\cite{Kermanschah:2024utt,Kermanschah:2026ptv}, to diphoton and
triphoton production via quark loops~\cite{Kermanschah:2025wlo}, and to
$q\bar q\to Z\gamma$~\cite{Kermanschah:2026odl,Kermanschah:2026dzb}. Earlier numerical approaches
to one- and multi-loop amplitudes were developed in~\citeres{Soper:1999xk,Nagy:2003qn,Nagy:2006xy,Gong:2008ww,Becker:2010ng,Becker:2012bi},
and four-dimensional regularisation schemes have been proposed in~\citeres{Pittau:2012zd,Gnendiger:2017pys}.

A local subtraction method enabling the numerical evaluation of virtual corrections would complement the techniques used for real emissions. Such a treatment is increasingly important as the precision achieved at the LHC, and anticipated at future lepton and hadron colliders, calls for predictions at NNLO and beyond for a growing number of processes with increasing multiplicity~\cite{Huss:2022ful}.

In this context, the singularities of real radiation, arising from the integration over unresolved regions of phase space, are under good control in both abelian and non-abelian gauge theories.
They are removed either by local subtraction schemes, established at NLO in~\citeres{Frixione:1995ms,Catani:1996vz} and extended to NNLO in~\citeres{Gehrmann-DeRidder:2005btv,Daleo:2006xa,Braun-White:2023sgd,Fox:2024bfp,Somogyi:2005xz,Somogyi:2006da,Somogyi:2006db,DelDuca:2016ily,DelDuca:2026tdg,DelDuca:2025yph,Czakon:2010td,Czakon:2011ve,Czakon:2014oma,Caola:2017dug,Caola:2019nzf,Asteriadis:2019dte,Devoto:2023rpv,Devoto:2025jql,Magnea:2018hab,Magnea:2018ebr,Bertolotti:2022aih,Herzog:2018ily}, or by slicing methods~\cite{Catani:2007vq,Grazzini:2017mhc,Gaunt:2015pea,Boughezal:2015aha,Boughezal:2015eha}. In all these approaches, however,
the virtual corrections enter through their process-dependent finite remainders,
which are computed process by process with analytic or semi-analytic
techniques~\cite{Tkachov:1981wb,Chetyrkin:1981qh,Laporta:2000dsw,Anastasiou:2023koq,Anastasiou:2004vj,Lee:2012cn,Maierhofer:2017gsa,Smirnov:2019qkx,Peraro:2016wsq,Peraro:2019svx,Abreu:2017xsl,Abreu:2020xvt,Kotikov:1990kg,Remiddi:1997ny,Gehrmann:1999as,Henn:2013pwa,Moriello:2019yhu,Hidding:2020ytt,Liu:2017jxz,Liu:2022chg,Binoth:2000ps,Borowka:2017idc},
at a cost that grows with the number of legs and scales. Locally factorised integrands could therefore open an alternative route to NNLO
predictions, complementary to analytic calculations, either in combination with
these subtraction schemes for the real radiation, or through a fully local
treatment in which the real and virtual contributions
are combined before loop and phase-space integration~\cite{Anastasiou:2026kpm,Capatti:2020xjc,Capatti:2022tit}.

The paper is organised as follows. After introducing our notation in~\cref{sec:notation}, in~\cref{sec:strategy} we classify the
ultraviolet and infrared divergences of two-loop QED amplitudes and outline our
strategy. In \cref{sec:uv} we present the construction of local renormalisation counterterms to all orders and derive the one- and two-loop UV counterterms, including their integrated constants. In
\cref{sec:factorisation} we derive the \bdry{} counterterms that remove the
unphysical singularities and guarantee the local factorisation of physical ones. 
In \cref{sec:localfact} we show how the
resulting integrand factorises locally in all soft and collinear limits, and derive the
universal soft and collinear factors entering our subtraction formula, presented in
\cref{sec:subtraction}. 
In \cref{sec:checks} we describe our numerical checks and conclude in
\cref{sec:conclusions}.

\def\qsection{02_notation}\section{Notation and conventions}\label{sec:notation}
We work in $d=4-2\epsilon$ dimensions~\cite{tHooft:1972tcz,Bollini:1972ui}, with the bare coupling $\alpha_0=e_0^2/(4\pi)$. We consider $n_f$ massless fermion flavours
of charges $Q_f\,e$, where $e$ is the elementary electric charge, and write \begin{align}\label{eq:nfkdef}
\nf{k}\equiv\sum_{f=1}^{n_f}(Q_f)^k\,,
\end{align}
so that $\nf{0}=n_f$. For loop integrations we use the shorthand notation
\begin{align}\label{eq:intnorm}
\int_{\ell_1\dots\ell_n}=\prod_{i=1}^n\left[e^{\epsilon\gamma_E}\mu^{2\epsilon}\!\int\!\frac{{\rm d}^d\ell_i}{i\pi^{d/2}}\right]\,,
\end{align}
where we adopted the $\MSb$ normalisation~\cite{Bardeen:1978yd}.
Trading the Feynman-rule measure
for \cref{eq:intnorm}, each loop comes with the bare coupling $e_0^2$ as
\begin{equation}
    \label{eq:modCoupling}
    e_0^2 \,\mu^{2\epsilon}\!\int\!\frac{{\rm d}^d\ell}{(2\pi)^d}=i\,\hat\alpha_0\int_\ell\,,
    \qquad
    \hat\alpha_0\equiv\frac{\alpha_0}{4\pi}\,S_\epsilon\,,
    \qquad
    S_\epsilon=(4\pi)^\epsilon e^{-\epsilon\gamma_E}\,.
\end{equation}
In \cref{sec:uv_constants} we define the renormalised coupling $\alpha$, for which we analogously define $\hat\alpha = \alpha/(4\pi)S_\epsilon$.
All perturbative expansions in this paper are expressed in terms of $\hat\alpha_0$ or $\hat\alpha$. The coefficient of
$\hat\alpha_0^L$ ($\hat\alpha^L$) is denoted by an $(L)$ superscript, \eg $X^{(L)}$, and when referring to the integrand of a quantity we conventionally strip the ${\hat\alpha\int_{\ell}}$ off (${\hat\alpha_0}$ for bare integrands). The factor $i$ of every loop in \cref{eq:modCoupling} is therefore kept in the integrand, also when the latter is drawn as a diagram.
Integrands, counterterms and kernels therefore carry no explicit power of the coupling: the $e^2$ of every loop is absorbed into $\hat\alpha_0$ by \cref{eq:modCoupling}, vertex-type subgraphs are normalised with their tree-level factor $-iQ$ pulled out, and the charges enter only through $Q_i$ and $\nf{k}$. The couplings $e$ that are not absorbed by a loop are stripped off as well, also in the diagrams, so that the photon--fermion vertex reads $-iQ\gamma^\mu$ throughout. For a single charged line of species $i$ we drop the species index and write simply $Q\equiv Q_i$ for its charge, while charges of different lines are written $Q_i$, $Q_a$, \ldots\ with the label of the line. Subgraphs with a closed fermion loop contain the sum over the species running in it and carry the factors $\nf{k}$.

Finally, the auxiliary UV mass $M$ introduced in~\cref{sec:uv} enters the integrated
counterterms through the logarithms
\begin{equation}
    \label{eq:LMdef}
    L_M\equiv\ln\frac{\mu^2}{M^2}\,.
\end{equation}
Throughout this manuscript we leave the Feynman $i \varepsilon$ causal prescription in propagator denominators implicit.
\def\qsection{03_strategy}\section[Singular limits and strategy]{Singular limits and strategy}
\label{sec:strategy}

The goal of this section is to classify the divergences that appear in one- and two-loop QED amplitudes and to outline our strategy for taming them.
The corresponding limits fall into the following categories:
\begin{enumerate}[label=(\roman*)]
\item ultraviolet (UV) limits: regions of integration in which one or more loop momenta become arbitrarily large;
\item soft limits: regions of integration in which one or more massless internal momenta vanish;
\item collinear limits: regions of integration in which one or more massless internal momenta become collinear to an external massless momentum.
\end{enumerate}
We characterise each limit by a rescaling controlled by a dimensionless parameter $\rho \to 0^+$.
The momenta and coefficients on the right-hand side of each rescaling rule are held fixed as $\rho$ varies, and no normalisation condition is imposed on them.
With this, the UV limit associated with a loop momentum $\ell$ is probed by the rescaling
\begin{equation}
\ell^\mu \xrightarrow{\mathrm{UV}} \rho^{-1}\ell^\mu.
\end{equation}
For a UV region involving several independent loop momenta, the same rescaling is applied to all of them with a common parameter $\rho$.
The leading behaviour of the integrand, including its integration measure, is then $\rho^{-\omega_{\mathrm{UV}}}$, where $\omega_{\mathrm{UV}}$ is the superficial UV degree of divergence of the region under consideration.
The cases $\omega_{\mathrm{UV}}<0$, $\omega_{\mathrm{UV}}=0$ and $\omega_{\mathrm{UV}}>0$ correspond to UV-convergent, logarithmically divergent and power-like divergent regions, respectively.

Following \citere{Anastasiou:2018rib}, soft and collinear limits are characterised analogously by rescaling the relevant momentum components.
For the collinear limit associated with an external massless momentum $p$, we first decompose the unscaled loop momentum as
\begin{equation}
\ell^\mu = x_\ell \,p^\mu + y_\ell \,\eta^\mu + \ell_\perp^\mu,
\end{equation}
where $\eta$ is an arbitrary light-like reference momentum satisfying
\begin{equation}
\eta^2=0,\qquad p\cdot\eta\neq0,\qquad
\ell_\perp\cdot p=\ell_\perp\cdot\eta=0,
\end{equation}
so that
\begin{equation}
x_\ell=\frac{\ell\cdot\eta}{p\cdot\eta},
\qquad
y_\ell=\frac{\ell\cdot p}{p\cdot\eta}.
\end{equation}
After a suitable choice of loop-momentum routing, the soft and collinear limits are probed by
\begin{equation}\label{eq:limit_parametrisation}
\begin{aligned}
\ell^\mu &\xrightarrow{\text{soft}} \rho\,\ell^\mu,
\\
\ell^\mu &\xrightarrow{\text{collinear to }p}
x_\ell \,p^\mu+\rho\,y_\ell\,\eta^\mu
+\rho^{1/2}\,\ell_\perp^\mu.
\end{aligned}
\end{equation}
The soft rescaling thus suppresses all components of $\ell$ uniformly, whereas the collinear rescaling leaves the component along $p$ unchanged and suppresses the component along $\eta$ and the transverse components by $\rho$ and $\rho^{1/2}$, respectively.
The reference quantities $x_\ell$, $y_\ell$ and $\ell_\perp$ are held fixed and are of order $\rho^0$.

Throughout this paper, power counting in an IR region is understood to apply the appropriate soft or collinear rescalings with a single common parameter $\rho$, while keeping the remaining momentum ratios and directions fixed.
Under these rescalings, the leading behaviour of the integrand\footnote{Here and in what follows, power counting includes the scaling of the loop integration measure.}
of a Feynman diagram, or of a sum of diagrams, is $\rho^{-\omega_{\mathrm{IR}}}$, where $\omega_{\mathrm{IR}}$ is its degree of divergence in the limit under consideration.
As in the UV case, $\omega_{\mathrm{IR}}<0$, $\omega_{\mathrm{IR}}=0$ and $\omega_{\mathrm{IR}}>0$ correspond to IR-convergent, logarithmically divergent and power-like divergent regions, respectively.

 In general UV, soft and collinear limits will appear simultaneously whenever the Feynman diagrams in question have more than one loop, and therefore our analysis has to take into account mixing and nesting of all possible limits. 
 At the amplitude level, UV divergences can be removed via renormalisation followed by an IR subtraction which is performed via UV-renormalised soft and collinear operators, in the style of \citeres{Catani:1998bh,Sterman:2002qn,Aybat:2006wq,Aybat:2006mz,Becher:2009cu,Gardi:2009qi}. The removal of singularities then manifests as a cancellation of poles in the dimensional regulator $\epsilon$.  
 Here we instead perform both renormalisation and IR subtraction before integration over the loop momenta.
We remove UV singularities by adding to the bare amplitude integrand $\A$ local counterterms $\delta_{UV}\A$, which push $\omega_{UV}$ below zero for every possible UV limit. The effect after integration is a redefinition of the electromagnetic coupling $\alpha_0 = Z_3^{-1}\alpha$, which is discussed in detail in \cref{sec:uv}.
We then add further \bdry{} counterterms, which we collectively denote by $\BCT$, to the UV-convergent amplitude integrand $\A + \delta_{UV}\A$, and symmetrise part of the integrand over appropriate loop-momentum labels so that in each soft and/or collinear limit the integrand factorises as a product of a lower-order amplitude and a scalar soft/collinear factor. The integrand modifications $\BCT$ are defined to be UV-convergent and to vanish exactly upon integration, leaving the value of the amplitude unchanged. The \bdry{} counterterms in $\BCT$ can be expressed as lower-order diagrams with one- or two-loop vertex and propagator insertions which take the form of \emph{non-local Feynman rules}. These turn out to be universal across all processes in QED. As a consequence, once they have been computed for one process they can be directly applied to any other process, regardless of the types or number of external states. They are derived and discussed in \cref{sec:factorisation}.

To summarise, from our procedure one obtains the renormalised integrand
\begin{equation}
 \label{eq:ren_mod_amp}
    \A_r = \A + \UVCT + \BCT 
\end{equation}
which is locally free of UV divergences and exhibits local factorisation in all IR limits.

Out of the three types of divergences, the collinear type is the most complicated to deal with, because the factorisation of Feynman-gauge integrands in these limits requires non-trivial cancellations among a multitude of Feynman diagrams. Since collinear divergences shape our formalism, we first review two concepts needed for their factorisation: the tree-level local Ward identities and the appearance of longitudinal polarisations.
To facilitate the discussion, following~\citere{Anastasiou:2020sdt}, we introduce the graphical notation below:
\begin{enumerate}[label=(\roman*)]
    \item the symbol $\stwoOnShellSymbol$ denotes an external on-shell state, which  is accompanied by the corresponding polarisation spinor or vector and whose propagator has been amputated;
    \item the symbol $\stwoOffShellSymbol$ denotes an off-shell state, \ie without a polarisation vector and with the corresponding propagator;
    \item the symbol $\stwoLongPolSymbol$ denotes a longitudinally polarised photon, \ie whose Lorentz index is carried by a vector proportional to its own momentum.  
\end{enumerate}

\subsection{Longitudinal polarisations and Ward identities}\label{sec:ward}
\begin{figure}[t]
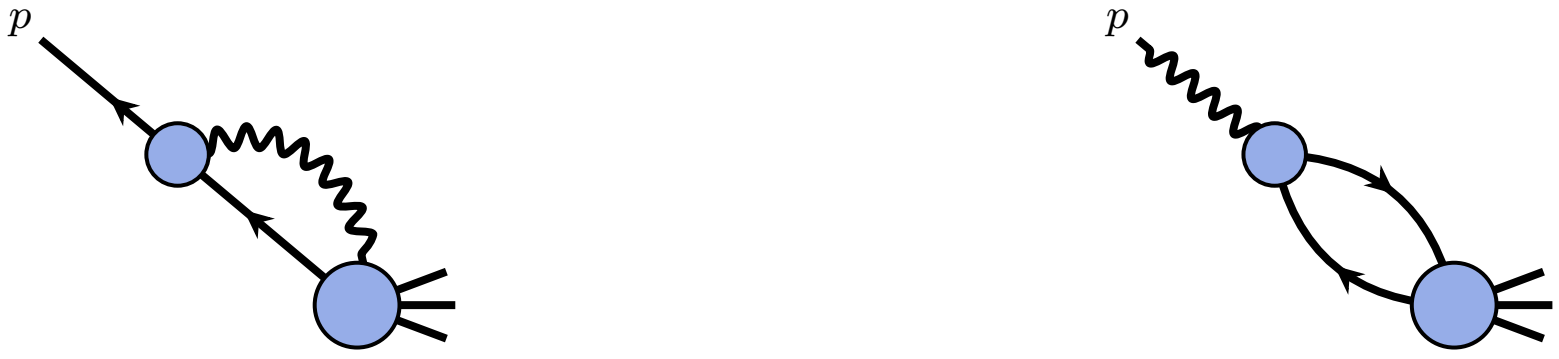

    \centering
    \begin{subfigure}[t]{0.4\textwidth}
        \centering
        \fermionLimitSingle
        \caption{\label{fig:fermion_collinear}}
    \end{subfigure}%
    ~ 
    \begin{subfigure}[t]{0.4\textwidth}
        \centering
        \photonLimitSingle
        \caption{\label{fig:photon_collinear}}
    \end{subfigure}
    \caption{ (a) Class of diagrams corresponding to limits collinear to an external fermion; 
    (b) Class of diagrams corresponding to limits collinear to an external photon.
        \label{fig:possible_collinear}
        }
\end{figure}

Collinear limits can be divided according to their external massless state: (anti-)fermion and photon ones. Photon collinear limits are all spurious for physical polarisations, $\epsilon_p\cdot p=0$, in the sense that they appear as a local feature of the bare amplitude integrand but the corresponding divergences vanish completely upon integration.  In one-loop integrands this is locally manifest without any modification of the integrand because the numerator of the corresponding diagrams vanishes:
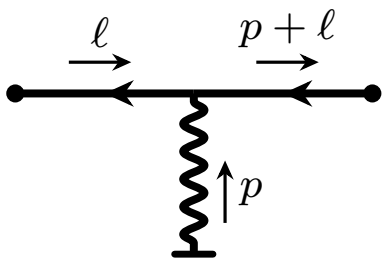
\begin{equation}  \label{eq:photon_collinear_tree}
    \photonSplittingTree
    \sim 
    \slashed{\ell}
    \slashed{\epsilon}_p 
    (\slashed{p}+\slashed{\ell}) \xrightarrow{\ell \parallel p} 0 .
\end{equation}
Beyond one loop, the same vertex can carry a loop correction with loop momentum $k$, and the numerator then no longer vanishes in this limit. It vanishes again once $k$ is integrated, as the vertex can only depend on the momenta of its external legs, which are all proportional to $p$ in this limit, and its contraction with the polarisation vector vanishes by the transversality and masslessness of the photon.  We call such a singularity of the integrand, which is absent after integration, a \emph{transient singularity}. In our formalism we make this vanishing local through a particular \bdry{} counterterm in $\BCT$, discussed in \cref{sec:factorisation}.  

Fermion collinear limits are however generally not spurious and even in one-loop amplitudes their factorisation requires the combination of several Feynman diagrams. Their factorisation in Feynman gauge relies on two facts: (i) when an internal photon becomes collinear to an external fermion it develops a longitudinal polarisation and (ii) the diagrammatic tree-level Ward identities which arise when a longitudinal polarisation is incident on a fermion line. 
The appearance of longitudinal polarisations can be most easily seen in a tree-level emission vertex where one has 
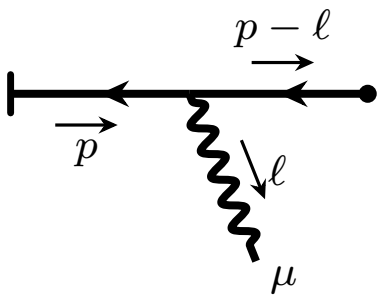
\begin{equation} \label{eq:long_pol_tree}
    \treeEmissionVertex
    \;\sim\;
    \bar{u}(p) (-iQ \gamma^\mu) \frac{-i(\slashed{p}-\slashed{\ell})}{(p-\ell)^2} 
    \;\xrightarrow{\ell \to x_\ell p}\;
    2Q\, \bar{u}(p)  \frac{(1-1/x_\ell) \ell^\mu}{(p-\ell)^2}  ,
\end{equation}
where $Q$ is the charge of the fermion line and the emitted photon index becomes entirely carried by a momentum proportional to $\ell^\mu$, the momentum of the photon itself. Just like for photon collinear limits, when the emission vertex receives perturbative corrections, the locality of this property is lost due to the appearance of a \emph{loop polarisation}~\cite{Anastasiou:2020sdt}. As before, the tree-level-like behaviour can be recovered by the addition of a \bdry{} counterterm.
Loop polarisations are an artefact of the integrand and are present only before the integration over the vertex loop momenta is performed. This fact can be understood via tensor reduction: once the loop momenta of the vertex correction are integrated over, the vertex can only depend on the external momenta $p$ and $\ell$, so its longitudinal part must reduce to a combination of $p^\mu$ and $\ell^\mu$, both proportional to $\ell^\mu$ in the collinear limit. Only locally can a structure proportional to the loop momentum in the vertex correction appear.

Making use of the graphical notation introduced above, the longitudinal polarisation in \cref{eq:long_pol_tree} can be represented as
\begin{equation}\label{eq:tree_collinear_emission}
   2Q\, \bar{u}(p)  \frac{(1-1/x_\ell) \ell^\mu}{(p-\ell)^2}
   \quad\rightarrow\quad
   \treeLongPol\,,
\end{equation}
while the tree-level QED Ward identity is based on the simple algebraic relation 
\begin{equation}
    (\slashed{r}+\slashed{q})^{-1} \slashed{q}\, \slashed{r}^{-1} = 
    \slashed{r}^{-1}  - (\slashed{r}+\slashed{q})^{-1}, 
\end{equation}
which can be drawn as 
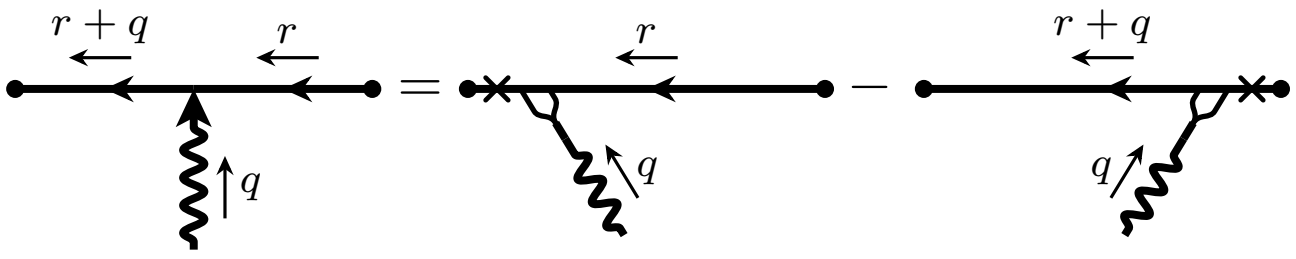
\begin{equation}\label{eq:ward_tree}
    \treeLevelWard\,,
\end{equation}
where we use a cross, $\stwoPinchSymbol$, to denote a pinched (absent) propagator and a photon ending in  $\stwoInjectSymbol$, to denote the momentum-injection Feynman rule
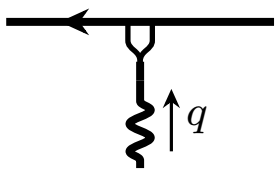
\begin{equation}\label{eq:injection_rule}
    \stwoInjectRule \;=\; Q\,.
\end{equation}
Indeed, with the vertex $-iQ\gamma^\mu$ contracted with the longitudinal polarisation $q_\mu$ and the fermion propagators $S(r)=i\slashed{r}^{-1}$ and $S(r+q)$, the relation above gives $S(r+q)\,(-iQ\slashed{q})\,S(r) = Q\,S(r) - Q\,S(r+q)$.
On the right-hand side of \cref{eq:ward_tree} the photon thus ends at the point where its momentum is injected into the fermion line: the propagator adjacent to that point is pinched, \ie cancelled against the numerator $\slashed{q}$, while the Feynman rules of the remaining propagators are unchanged. A special case of this Ward identity is when either fermion line is on-shell. In that case, the term where the propagator corresponding to the on-shell line is pinched simply vanishes:
\begin{equation}\label{eq:ward_tree_OS}
    \bar{u}(r+q) \slashed{q}\, \slashed{r}^{-1} = 
     - \bar{u}(r+q) 
     \quad
     \implies 
     \quad
     \treeLevelWardOnShell.
\end{equation}
The same holds if the fermion line on the right is on-shell instead, the only difference being the absence of the minus sign on the right-hand side~above. If both fermion lines are on-shell then the expression vanishes entirely.
To understand how the tree-level Ward identity allows multiple diagrams to combine and simplify, we look at the sum over all possible insertions of a longitudinally polarised photon of momentum $\ell$ on a spectator fermion line with an arbitrary number of attached photons of momenta $q_1,\dots,q_n$:
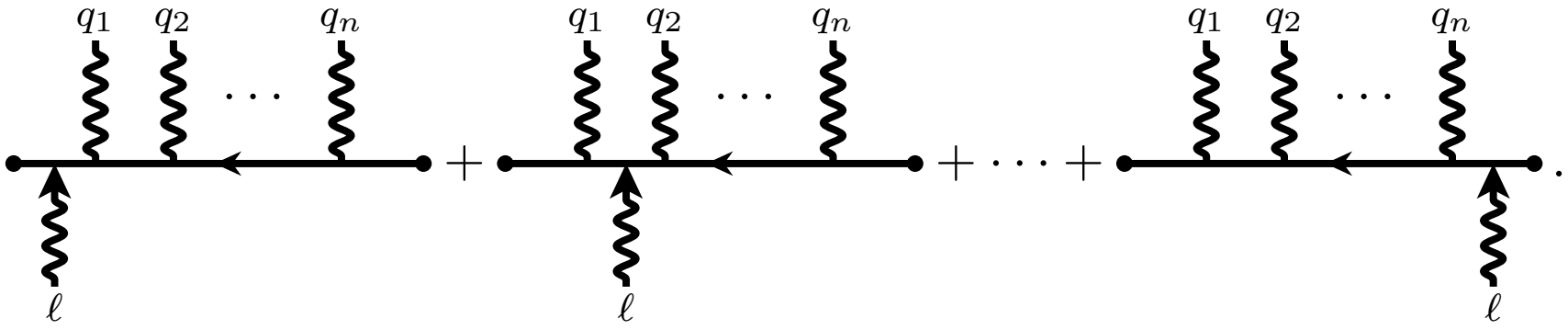
\begin{equation}\label{eq:telescopic}
    \cancellationChain\,.
\end{equation}
By the local Ward identities, the sum above simplifies algebraically to the two boundary terms
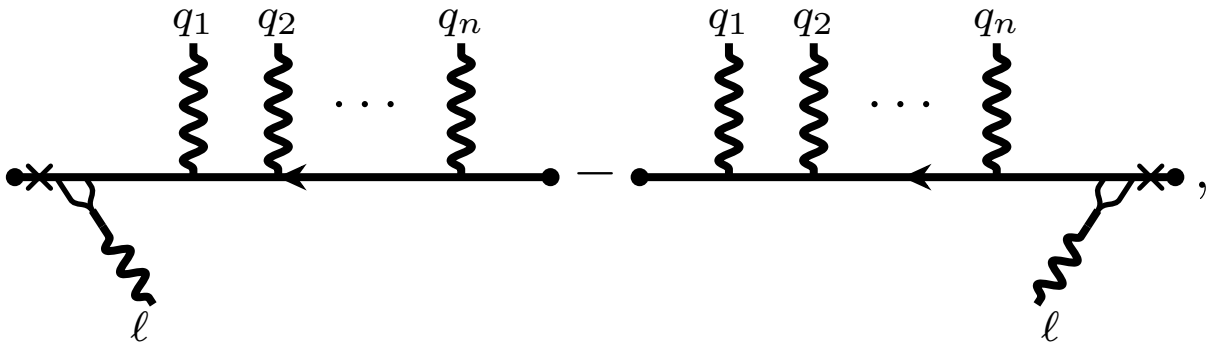
\begin{equation*}
    \cancellationResult\,,
\end{equation*}
where either term would vanish if the fermion on which the photon momentum $\ell$ is injected is on-shell. This can be understood as a generalisation of \cref{eq:ward_tree,eq:ward_tree_OS}.

\subsection{Canonical routings}
\label{sec:canonical_routings}
Let us now look at a simple example to illustrate how the combination of longitudinal polarisations and local Ward identities is crucial for the factorisation of collinear singularities. We consider the one-loop amplitude for $e^+(p_1) e^-(p_2) \to \gamma(p_3) \gamma(p_4)$ where the final-state photons could be either on-shell or off-shell:
\begin{equation}
\begin{aligned}
    \mathcal{A}^{(1)}_{e^+e^-\to \gamma\gamma}(p_1,p_2,p_3,p_4; \ell) = &\;\; \stwoffaaBox + \stwoffaaVtop \\[12pt]
    &\;\; + \stwoffaaVbot + \stwoffaaSelf
    + (p_3 \leftrightarrow p_4)
\end{aligned}
\end{equation}
and focus on the collinear limit $\ell \parallel p_1$. In this limit only
the first two diagrams are divergent and, as discussed in the previous section, the collinear photons in those diagrams become longitudinally polarised. We can therefore use the graphical rules of \cref{eq:ward_tree,eq:ward_tree_OS} to show that the collinear limit is approximated by the sum of two locally factorised diagrams:
\begin{equation}
\begin{aligned}
   \left. \mathcal{A}^{(1)}_{e^+e^-\to \gamma\gamma}(p_1,\dots; \ell) \right|_{\ell \to x_\ell p_1} &\;\overset{}{\approx} \;
    \oneloopFFAAcollinear + (p_3 \leftrightarrow p_4) \\
    &= \oneloopFFAAcollinearFactorised + (p_3 \leftrightarrow p_4)  = 
    2Q_1^2\,\frac{1-1/x_\ell}{\ell^2 (p_1-\ell)^2} \times  \mathcal{A}^{(0)}_{e^+e^-\to \gamma\gamma}(p_1,\dots) 
\end{aligned}    
\end{equation}
where $Q_1$ is the charge of the fermion line of $p_1$, the coupling of the loop is absorbed in $\hat\alpha_0$, and the prefactor is the one-loop collinear scalar factor that we will meet again in \cref{eq:colldipole_bare}.
Local factorisation rests on three ingredients: the longitudinal polarisation of the photons, the tree-level Ward identity and the choice of loop-momentum routing $\ell$. We therefore take the opportunity to introduce a standard convention (and corresponding symmetrisation of the integrand) which generalises the loop momentum routing above to QED amplitudes of any loop order.

To introduce a canonical choice of loop momentum routings for QED amplitudes, we consider components of amplitudes with fixed fermion flows:\footnote{
When computing amplitudes with same-flavour external fermion pairs, the amplitude can be decomposed as a sum over gauge-invariant terms with a unique set of fermion flows. For instance, in the process $0 \to e^+(q_1)\, e^-(q_2)\, e^+(q_3)\, e^-(q_4)$ the possible fermion flows are $\bar{u}(q_2)\dots u(q_1) \cdot \bar{u}(q_4)\dots u(q_3)$ and $\bar{u}(q_4)\dots u(q_1) \cdot \bar{u}(q_2)\dots u(q_3)$. The canonical labelling defined here applies to each component independently. Each component can then be written in the form $\bar{u}(p_1)\dots u(\bar{p}_1) \cdot \bar{u}(p_2)\dots u(\bar{p}_2)$, with a mapping from the $p_i(\bar{p}_i)$ to the $q_i$ determined by the corresponding fermion flow.
} fermion line $i$ flows from fermion of momentum $p_i$ to antifermion of momentum $\bar{p}_i$. Then we label by $\lp{ij}{k}$ a generic photon connecting fermion lines $i$ and $j$, with $i\leq j$. Assuming lines $i$ and $j$ are connected by $n_{ij}$ photons, those photons are numbered by $k=1,\dots,n_{ij}$, where $\lp{ij}{1}$ is the closest to $p_i$ on line $i$, and the rest follow in order of insertion on that fermion line. A photon emitted and reabsorbed by the same line $i$ can be labelled equivalently $\lp{i}{k} \equiv \lp{ii}{k}$, and $k=1$ corresponds to the photon with an insertion closest to $p_i$. We also include closed fermion lines in the possible values of $i$ and $j$, and we do not need to associate any canonical labelling with the momentum flowing along them, only to the photons they attach to. We then define an integrand symmetrisation operator $\Sym$ which acts on a canonically labelled integrand by performing a symmetrisation over all permutations of the values of $k$ in the $\lp{ij}{k}$ at fixed $i$ and $j$. In practice:
\begin{equation}\label{eq:symoperato}
    \Sym(\A(\lp{ij}{k})) = \left(\prod_{(i,j)}\frac{1}{n_{ij}!} \right) 
    \sum_{\sigma \in S_\gamma } \A(\lp{ij}{\sigma(k)})
\end{equation}
with $S_\gamma  = \prod_{(i,j)} S_{n_{ij}}$ the set of simultaneous permutations of all photon momenta connecting any two fermion lines. Intuitively, this symmetrisation enforces the idea that if two or more photons are attached to the same fermion lines, then they should be treated as indistinguishable and their loop momentum labels should be symmetrised.
For the purposes of this paper the symmetrisation enforced by $\Sym$ is enough to ensure local IR \emph{factorisation} and, as we will see, local \emph{exponentiation} of soft limits.

As an example we can use the gauge-invariant set of two one-loop ladder diagrams
\begin{equation}
    \A_{\text{ladders}}^{(1)} = \oneloopLadders,
\end{equation}
where we have used the canonical labelling we just defined and chosen the top and bottom fermion lines to have respectively numbers 1 and 2. 
The symmetrisation operator acting on this set then produces the integrand
\begin{equation}\label{eq:oneloopLaddersSymm}
\begin{aligned}
    \Sym({\A}_{\text{ladders}}^{(1)}) =  \frac{1}{2!}\bigg( &
        \stwoLadder{1}{2} + \stwoLadderX{1}{2} \\
        & + \stwoLadder{2}{1} + \stwoLadderX{2}{1}
    \bigg) ,
\end{aligned}
\end{equation}
with the momentum conservation identification $\lp{12}{2} = p_1 + \bar{p}_1 - \lp{12}{1}$.
In $\A_{\text{ladders}}^{(1)}$ the collinear limits of $\lp{12}{i}$ becoming collinear to $p_1$ or $\bar{p}_1$ are locally suppressed due to the tree-level Ward-identity cancellation on the lower fermion line. These are therefore not divergences of the amplitude but only of the individual diagrams. However the same local cancellation does not hold for the symmetric limits of the photons becoming collinear to $p_2$ or $\bar{p}_2$. This is because the photon labellings in $\A_{\text{ladders}}^{(1)}$ make them distinguishable. By contrast, in the symmetrised amplitude $\Sym({\A}_{\text{ladders}}^{(1)})$ all collinear limits are locally suppressed. 

\subsection{Sewing amplitudes}
\begin{figure}[t]
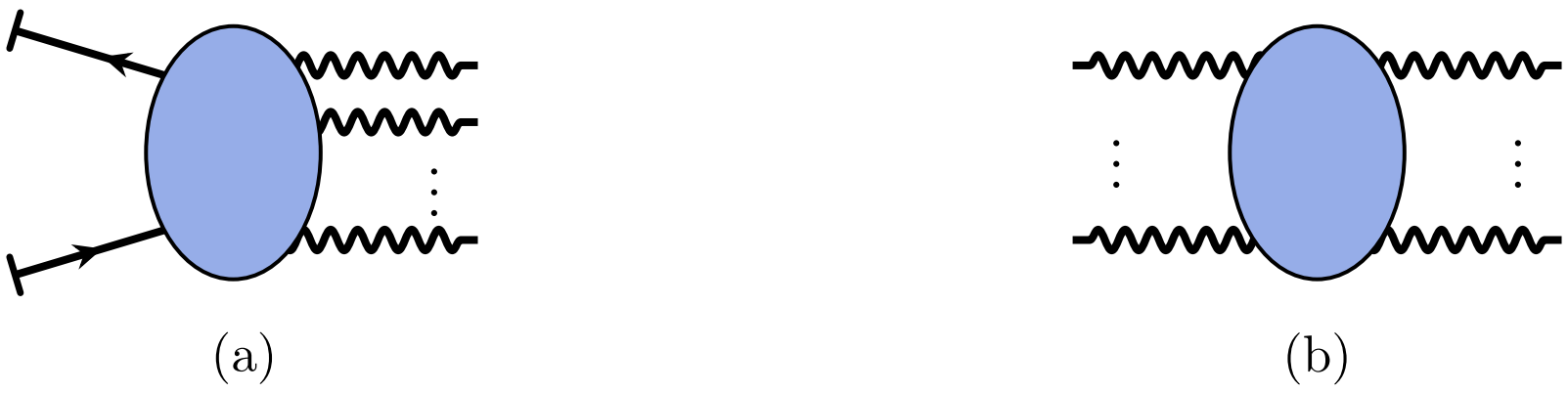

    \centering
    \begin{subfigure}[t]{0.4\textwidth}
        \centering
        \buildingBlockFermion
        \caption{\label{fig:building_block_fermion}}
    \end{subfigure}%
    ~ 
    \begin{subfigure}[t]{0.4\textwidth}
        \centering
        \buildingBlockPhoton
        \caption{\label{fig:building_block_photon}}
    \end{subfigure}
    \caption{The two kinds of building blocks: (a) $\A_{\bar{f} f (\gamma)^n}$, with a single external fermion line and $n$ photons; (b) $\A_{(\gamma)^n}$, with $n \geq 4$.
            The blob includes only photon-cut irreducible diagrams.
        \label{fig:building_blocks}
        }
\end{figure}

Motivated by the symmetrisation introduced in the previous section, we 
now make the following observation: every QED amplitude can be obtained by sewing certain gauge-invariant subamplitudes along photon propagators. We find that a minimal set of building-block subamplitudes $X$ are photon-cut irreducible with at least three external states and in one of two categories, shown in \cref{fig:building_blocks}:
\begin{itemize}
    \item amplitudes with a single external fermion line, $n$ emitted photons $\A_{\bar{f} f (\gamma)^n}$;
    \item amplitudes with an arbitrary number (greater than 3) of emitted photons $\A_{(\gamma)^n}$.
\end{itemize} 
By photon-cut irreducible we mean that the amplitude cannot be separated into two smaller connected amplitudes by cutting any set of photon propagators. As a result each building block amplitude has a single fermion line, either external or internal, except for those which contain photon propagator corrections.
This way, any QED amplitude (at any loop order) is proportional to a sum of terms of the type 
\begin{equation}\label{eq:sewing_term}
    \left(\prod_{1\leq i<j\leq N}\frac{1}{n_{ij}!} \right) \, \left(\prod_{\boldsymbol{\mu} \in \mathcal{E}_\gamma} \frac{-i g_{{\mu}_1 {\mu}_2 }}{q_{\boldsymbol{\mu}}^2}\right)\, X_1^{\boldsymbol{\nu}_1} X_2^{\boldsymbol{\nu}_2} \dots X_N^{\boldsymbol{\nu}_N}\, ,
\end{equation}
where $N$ counts the total number of fermion lines\footnote{Here we exclude the fermion lines in photon propagator corrections, as above.}, which also corresponds to the number of subamplitude building block $X_i$ needed. 
Each subamplitude $X_i$ belongs to either of the two types described above and carries a multi-index $\boldsymbol{\nu}_i = (\nu_{i,1}, \nu_{i,2}, \dots)$.
We use the bi-index $\boldsymbol{\mu} \equiv (\mu_1,\mu_2)$ to denote each pair of indices connected via sewing, running in the whole set of connections $\mathcal{E}_\gamma$. In particular the $\mu_{1(2)}$ can take values in the set of all $\nu_{i,j}$. Since the final amplitude might have external state photons, some of the $\nu_{i,j}$ can remain free. Finally, $q_{\boldsymbol{\mu}}$ is the momentum flowing through the photon connecting the indices in $\boldsymbol{\mu}$. The numerical prefactors $1/n_{ij}!$ account for diagram double counting when more than one photon is being sewn between the same two fermion lines (or $X_i$ here). 
If one uses the canonical labelling previously introduced, the terms of the form in \cref{eq:sewing_term} are \emph{automatically} fully invariant under any permutation of the exchanged photon momenta. Therefore in amplitudes constructed via sewing the only photons that still require symmetrisation are those inside the building blocks, \ie the ones emitted and reabsorbed by a single fermion line.
For instance, going back to the last example of the previous section, we can find the same ladder diagrams by sewing tree-level building blocks with two fermions and two photons, pictorially represented as follows: 
\begin{equation}\label{eq:sewing_example_1_fig}
   \frac{1}{2!}\; \sewingladders\,,
\end{equation}
where every way of connecting the same-momentum photons of each diagram above the cut to those below the cut has to be considered, yielding four diagrams. 
The gauge-invariant amplitude contribution is therefore
\begin{equation}\label{eq:sewing_example_1_eq}
\frac{i}{2!}\left(\frac{-ig_{\mu\nu}}{(\lp{12}{1})^2}\right) \left(\frac{-ig_{\rho\sigma}}{(\lp{12}{2})^2} \right)\mathcal{A}^{(0),\mu\rho}_{e^+ e^- \gamma\gamma}     \\
\,\mathcal{A}^{(0),\nu\sigma}_{\mu^+\mu^- \gamma\gamma}\,,
\end{equation}
which yields an identical expression to the one of the symmetrised ladders of \cref{eq:oneloopLaddersSymm}.
As a more complicated example, the two-loop amplitude for $e^+e^- \to \mu^+\mu^- \gamma$ is obtained by the following sewing:
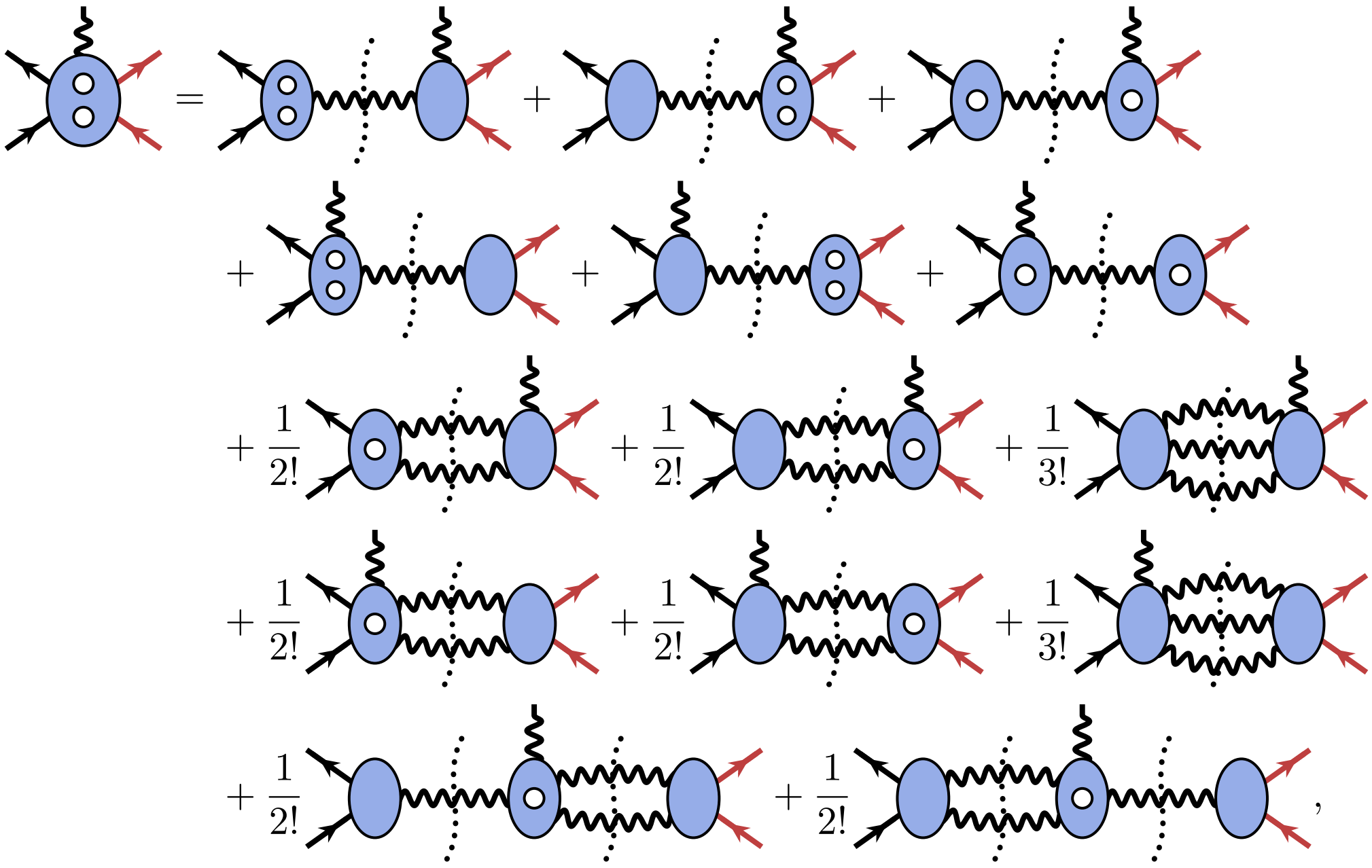
\begin{equation}\label{eq:sewing_example_main}
\begin{aligned}
    \sewnAmplitude
    = {} & \stwoSewTwo{2}{0}{1}{m} + \stwoSewTwo{0}{2}{1}{m} + \stwoSewTwo{1}{1}{1}{m} \\
    & + \stwoSewTwo{2}{0}{1}{e} + \stwoSewTwo{0}{2}{1}{e} + \stwoSewTwo{1}{1}{1}{e} \\
    & + \frac{1}{2!}\stwoSewTwo{1}{0}{2}{m} + \frac{1}{2!}\stwoSewTwo{0}{1}{2}{m} + \frac{1}{3!}\stwoSewTwo{0}{0}{3}{m} \\
    & + \frac{1}{2!}\stwoSewTwo{1}{0}{2}{e} + \frac{1}{2!}\stwoSewTwo{0}{1}{2}{e} + \frac{1}{3!}\stwoSewTwo{0}{0}{3}{e} \\
    & + \frac{1}{2!}\stwoSewThree{1}{2} + \frac{1}{2!}\stwoSewThree{2}{1}
    ,
\end{aligned}
\end{equation}
where each term is of the form of \cref{eq:sewing_term} and the white holes stand for the number of loops inside the subamplitudes. The electron line is drawn in black and the muon line in red. The last line collects the terms with three building blocks: the external photon is emitted by the photon-only building block $\A_{(\gamma)^4}$ in the middle, a closed fermion loop which is sewn to the electron and muon blocks by three photons (its three-photon counterpart vanishes by Furry's theorem~\cite{Furry:1937zz}).  

Sewing amplitudes greatly simplifies our task because it allows us to focus on the UV and collinear factorisation properties of the subamplitudes only, on which we can perform integrand renormalisation through $\delta_{UV}\A$ and local modifications via \bdry{} counterterms $\BCT$. 
In the UV sector, one can check explicitly that sewing amplitudes introduces no new divergent limits. Regarding the collinear limits instead, for now we can safely assume (we prove this in detail in \cref{sec:factorisation}) that after the local modifications enforced by the \bdry{} counterterms $\BCT$ we have that:
\begin{enumerate}[label=(\roman*)]
    \item the integrand has no collinear singularity in any limit collinear to an external photon, so collinear singularities are due only to the external fermions of the subamplitudes $\A_{f\bar{f}(\gamma)^n}$, 
    \item every internal photon that becomes collinear to an external fermion, including a sewn one, is longitudinally polarised. 
\end{enumerate}
Then if any of the sewn photons become collinear to an external fermion, call its index in the subamplitude where the singularity arises $\mu$ and its momentum $q$, its subamplitude becomes proportional to $q^\mu$. Since this is incident onto some other subamplitude via sewing, one finds $q_\mu \A_X^{\mu,\dots}(q,\dots)$, which vanishes due to gauge invariance. If the subamplitude onto which $q^\mu$ is contracted is a tree-level amplitude, then the symmetrisation induced by the sewing (or by $\Sym$) ensures together with the tree-level Ward identity that the cancellation is locally manifest. Diagrammatically, an example of this is 
\begin{equation}\label{eq:spurious_limits_vs_ward_example}
    \sewnWard = 0 \, ,
\end{equation}
a contribution to \cref{eq:sewing_example_main} where we have taken the top sewn photon collinear to either of the left subamplitude fermions. However we are also interested in cases where the subamplitude receiving the longitudinal polarisation is not tree-level. Then the simplest way to make gauge invariance locally manifest regardless of the details of the subamplitudes is to modify the sewing propagators via
\begin{equation}\label{eq:GYprop}
    \frac{-ig_{\mu\nu}}{q^2} 
    \to 
    \frac{-iP^{\chi}_{\mu\nu}(q)}{q^2} 
    \equiv  
    \frac{-i}{q^2}\left( g_{\mu\nu} - 2\frac{q_\mu \chi_\nu + \chi_\mu q_\nu}{(q+\chi)^2 - \chi^2} \right),
\end{equation}
with an arbitrary vector $\chi$. Because of the gauge invariance of the subamplitudes ($\int q_\mu \A_{X}^{\mu \dots} = 0$), this modification does not alter the value of the  amplitude, but it does enforce gauge invariance locally through the property $q^\mu P^{\chi}_{\mu\nu}(q) \to 0$ for $q^2 \to 0$. This construction is reminiscent of~\citere{Grammer:1973db}. 

To preserve Ward identities under the symmetrisations of \cref{eq:symoperato}, we assign a direction for each vector $\chi$ in the denominator for each $\lp{ij}{k}$.  This determines whether the new denominator is $(\lp{ij}{k} \pm \chi)^2-\chi^2$ for each such line.  It should be the same in each set of symmetrisations in \cref{eq:symoperato} to ensure the cancellation of these terms in the sum over all the diagrams.   For time-like $\chi$, we can check for pinches by asking that the Landau equations~\cite{Landau:1960jol} are satisfied with positive $\chi^0$ flowing forward in time.  This has the potential to lead to unconventional pinch surfaces, because in the Coleman--Norton picture~\cite{Coleman:1965xm}, on-shell ``$\chi$-photon'' denominators connect vertices at time-like separations, while in normal pinch surfaces in purely massless theories, all vertices are separated by light-like distances.
One can gain insight on this problem by taking the limit $\chi^0 \to \infty$ with $\vec \chi=0$. Then on-shell lines with vanishing denominator, $(\lp{ij}{k}\pm\chi)^2 = \chi^2$, travel asymptotically slowly compared to on-shell light-like lines. We find by explicit analysis that for the fixed-angle scattering amplitudes treated here, at two loops for sufficiently large $\chi^0$, no new pinch surfaces arise.

Moreover, since in UV limits in which $q^\mu \sim \rho^{-1}$ (with $\rho \to 0$) one has
\begin{equation}
    2\frac{q^\mu \chi^\nu + \chi^\mu q^\nu}{(q+\chi)^2 - \chi^2} \sim \rho,
\end{equation}
no new UV limits can be introduced by this factor. 

In our presentation the $\chi$-modified propagators are applied regardless of the building blocks they attach to, in order to guarantee the local suppression of spurious collinear limits. As pointed out above, they are not needed when either of the sewn subamplitudes is a tree, where the Ward-identity cancellation chains suffice. The same Ward identities also simplify the $\chi$-dependent terms, which are proportional to $q^\mu$ or $q^\nu$ and hence exact longitudinal polarisations. One can therefore build sewn amplitudes with $\chi$-modified propagators, and then algebraically simplify the resulting expression telescopically cancelling the $\chi$-dependent terms via Ward identities. For instance, in the example of \cref{eq:sewing_example_1_fig,eq:sewing_example_1_eq}, the dependence fully cancels at the integrand level: 
\begin{equation}
    P^\chi_{\mu\nu}\,P^\chi_{\rho\sigma}\, \mathcal{A}^{(0),\mu\rho}_{e^+ e^- \gamma\gamma}     \\
\,\mathcal{A}^{(0),\nu\sigma}_{\mu^+\mu^- \gamma\gamma}\, \equiv 
    g_{\mu\nu}\,g_{\rho\sigma}\,
    \mathcal{A}^{(0),\mu\rho}_{e^+ e^- \gamma\gamma}     \\
\,\mathcal{A}^{(0),\nu\sigma}_{\mu^+\mu^- \gamma\gamma}\,.
\end{equation}
As a result the only non-cancelling $\chi$-dependent terms correspond to a version of the diagrams in the subamplitudes which break the local Ward-identity cancellation chain, with one fermion propagator pinched. These leftover terms do not change the value of the amplitude after integration and they are precisely the terms which account for the non-factorised part of the original amplitude in the collinear limits of the sewn photons.
In \cref{sec:gluing_ct} we discuss how the leftover terms arising from the $\chi$-modified propagators can be recast as additional vertex \bdry{} counterterms.

\def\qsection{04_uv}\section{Local renormalisation}
\label{sec:uv}

In this section we introduce local counterterms which implement renormalisation at the
integrand level. The UV divergences of QED amplitudes originate in four one-particle-irreducible (1PI)
subgraphs: the fermion self-energy $\slashed\Sigma(p)$\footnote{Here and in the following, we keep the flavour index $i$ of the fermion self-energy, the vertex and their renormalisation constants implicit, writing \eg $\slashed\Sigma$ and $\delta_1$ for $\slashed\Sigma_i$ and $\delta_{1,i}$. The charge then enters only through $Q$, defined in \cref{sec:notation}, and the index is restored in \cref{sec:uv_constants}.} with incoming momentum $p$, the
photon--fermion vertex ${\slashed\Gamma}^{\mu}(p,k)$ with an outgoing photon of momentum $k$,
normalised so that its lowest-order term is $\gamma^\mu$, the photon self-energy
$\Pi^{\mu\nu}(p)$, again with incoming momentum $p$, and the light-by-light subgraphs $\Pi^{\mu\nu\rho\sigma}(k_1,k_2,k_3)$ with
four external photons.
We omit subgraphs with an odd number of external photons and no external fermions, since they vanish by Furry's theorem~\cite{Furry:1937zz}.

The first two, of a fermion of species $i$, carry powers of its charge $Q_i$, the tree-level factor $-iQ_i$ of the vertex being factored out.  The last two contain the sum over the species of their fermion loop and carry the factors $\nf{k}$. We treat them as integrands in the loop momenta
$\ell_1,\dots,\ell_L$, whose dependence we leave implicit. At $L$ loops, the bare subgraphs define the integrands
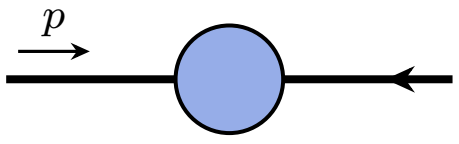
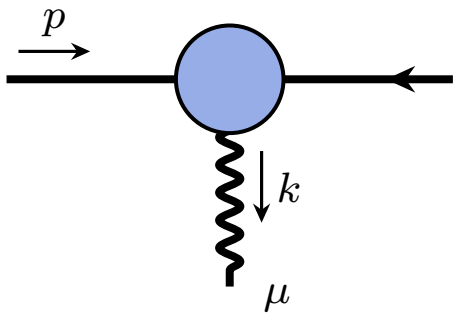
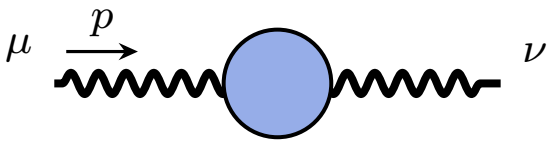
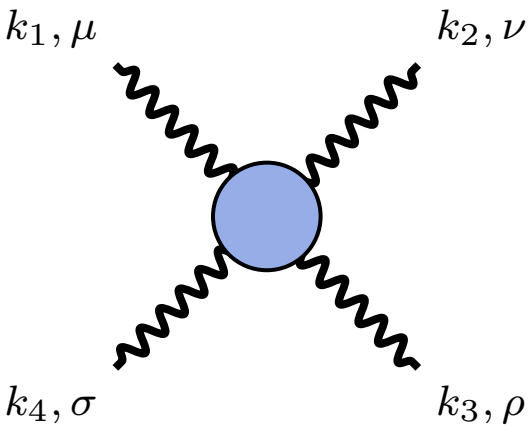
\begin{equation}
    \label{eq:blockDefs}
    \begin{aligned}
    \uvSigmaBlob\;&=\;-i\,\slashed\Sigma^{(L)}(p)\,,
    &\qquad
    \uvGammaBlob\;&=\;-iQ\,\slashed\Gamma^{(L)\mu}(p,k)\,,
    \\[6pt]
    \uvPiBlob\;&=\;i\,\Pi^{(L)\mu\nu}(p)\,,
    &\qquad
    \uvBoxBlob\;&=\;\Pi^{(L)\mu\nu\rho\sigma}(k_i)\,,
    \end{aligned}
\end{equation}
where each blue blob stands for the sum of all $L$-loop 1PI diagrams, and signs and $i$ factors are defined according to the integrand definition of \cref{sec:notation}.

By the LSZ formula~\cite{Lehmann:1954rq}, the all-order amplitude of a generic process is the
bare amputated amplitude multiplied by the square root of the residue of the bare two-point
function of each external state $\phi$,
\begin{equation}
    \label{eq:LSZ}
    \mathcal{A}=\mathcal{A}_{\rm amp}\prod_{\phi}\mathcal{R}_{\phi}^{1/2}\,.
\end{equation}
This product is invariant under renormalisation: the field rescalings introduced below
cancel between the amputated amplitude and the residues, and only the coupling is
re-expressed through its renormalised value. We expand both factors in the
renormalised modified coupling $\hat\alpha$ defined in \cref{sec:notation} as $\mathcal{A}_{\rm amp}=\hat\alpha^{n_{\rm LO}}\sum_{L\ge0}\hat\alpha^{L}\mathcal{A}^{(L)}$
and $\mathcal{R}_{\phi}=1+\sum_{L\ge1}\hat\alpha^L\mathcal{R}_{\phi}^{(L)}$, with $n_{\rm LO}$ the
tree-level power of the coupling. In massless QED the loop corrections to the bare residues vanish since the
integrals involved are scaleless. 

The bare fields and coupling of massless QED are related to the renormalised ones by
\begin{equation}
    \label{eq:Zdefs}
    \psi_{0,i}=\sqrt{Z_{2,i}}\,\psi_{i},
    \qquad
    A_0^\mu=\sqrt{Z_3}\,A^\mu,
    \qquad
    e_0=Z_e\,e,
    \qquad
    Z_e=\frac{Z_{1,i}}{Z_{2,i}\sqrt{Z_3}}\,,
\end{equation}
with $i$ the fermion species, and the Lagrangian splits into a renormalised part and counterterm vertices proportional
to $\delta_{1,i}=Z_{1,i}-1$, $\delta_{2,i}=Z_{2,i}-1$ and $\delta_3=Z_3-1$, inserted diagrammatically like any other vertex. The
renormalised amputated amplitude and residues are $\prod_\phi Z_\phi^{1/2}\,\mathcal{A}_{\rm amp}$
and $Z_\phi^{-1}\mathcal{R}_\phi$, with $Z_\phi=Z_{2,i}$ for an external fermion and $Z_3$ for an
external photon. The Ward--Takahashi identity~\cite{Ward:1950xp,Takahashi:1957xn}
holds to all orders and gives
\begin{equation}
    \label{eq:Z1eqZ2}
    Z_{1,i}=Z_{2,i}
    \qquad\Longrightarrow\qquad
    Z_e=Z_3^{-1/2}\,,
\end{equation}
so that the renormalisation of the coupling is entirely provided by that of the photon
field, for all species alike. \Cref{eq:Z1eqZ2} is the all-order statement our local counterterms must preserve.

\subsection{Defining local UV counterterms at arbitrary loop orders}
\label{sec:uv_blocks}

The superficial degrees of divergence of the 1PI subgraphs of \cref{eq:blockDefs} in four dimensions follow from
$\omega_{\rm UV}=4-\tfrac32n_\psi-n_\gamma$, with $n_\psi$ and $n_\gamma$ the numbers of
external fermions and photons. This gives
\begin{equation}
    \label{eq:omegaBlocks}
    \omega_{\rm UV}\big(\slashed\Sigma^{(L)}\big)=1,
    \qquad
    \omega_{\rm UV}\big(\slashed\Gamma^{(L)\mu}\big)=0,
    \qquad
    \omega_{\rm UV}\big(\Pi^{(L)\mu\nu}\big)=2,
    \qquad
    \omega_{\rm UV}\big(\Pi^{(L)\mu\nu\rho\sigma}\big)=0,
\end{equation}
independently of the loop order.

In renormalised perturbation theory the order-$L$ term of each block contains, besides
the bare $L$-loop graphs, all the graphs in which a proper subgraph is replaced by a
lower-order counterterm. We denote this combination by $\Rop X^{(L)}$: the subgraph
renormalised up to $L-1$ loops and therefore free of UV subdivergences, so that only its overall
$L$-loop UV limit is left. 
In the spirit of the BPHZ construction~\cite{Bogoliubov:1957gp, Hepp:1966eg, Zimmermann:1969jj} we associate with each
block a local counterterm $\UVb{X^{(L)}}$ which subtracts precisely this global limit, in
which all $L$ loop momenta become large simultaneously,
\begin{equation}
    \label{eq:blockRen}
    X^{(L)}\;\longrightarrow\;\Rop X^{(L)}-\UVb{X^{(L)}}\,,
\end{equation}
and which in turn enters $\Rop X^{(L')}$, $L'>L$, wherever $X^{(L)}$ appears as a
subgraph. We draw $\UVb{X^{(L)}}$ as a purple crossed blob,
and construct it for each block in the following subsections. Its explicit operator form
is given later in this section. 

Regarding their integral values, the light-by-light subgraphs are logarithmically divergent graph by graph, but gauge
invariance makes their sum UV finite upon integration, and no four-photon counterterm
appears in the Lagrangian. Their UV singularity is thus purely local, and we choose its
counterterm such that
\begin{equation}
    \label{eq:lblZero}
    \int_{\ell_1\ldots\ell_L}\UVb{\Pi^{(L)\mu\nu\rho\sigma}}=0\,.
\end{equation}
The other three counterterms define the renormalisation constants upon integration. Expanding
$\delta_{1},\delta_{2}$ and $\delta_3$ as $\delta=\sum_{L\ge1}\hat\alpha^L\delta^{(L)}$, we find
\begin{equation}
    \label{eq:deltaDefs}
    \begin{gathered}
    \int_{\ell_1\ldots\ell_L}\UVb{\slashed\Sigma^{(L)}(p)}=-\slashed p\;\delta_{2}^{(L)}\,,
    \qquad\qquad
    \int_{\ell_1\ldots\ell_L}\UVb{\slashed\Gamma^{(L)\mu}}=-\gamma^\mu\,\delta_{1}^{(L)}\,,
    \\
    \int_{\ell_1\ldots\ell_L}\UVb{\Pi^{(L)\mu\nu}(p)}=g^{\mu\nu}p^2\,\delta_3^{(L)}\,.
    \end{gathered}
\end{equation}

\subsubsection{Fermion self-energy and vertex}
\label{sec:uv_fermion}

We now define $\UVb{\slashed\Sigma^{(L)}}$ and $\UVb{\slashed\Gamma^{(L)\mu}}$ such that
$\delta_{1}^{(L)}=\delta_{2}^{(L)}$ holds by construction. Since $\omega_{\rm UV}(\slashed\Sigma^{(L)})=1$,
the global UV limit of the self-energy is removed by the first two terms of its Taylor expansion around vanishing external momentum
\begin{equation}
    \label{eq:TaylorUV}
    \Rop\slashed\Sigma^{(L)}(p)
    \xrightarrow{\mathrm{UV}}
    \Rop\slashed\Sigma^{(L)}(0)
    +p_\mu\left[\frac{\partial}{\partial p_\mu}\Rop\slashed\Sigma^{(L)}(p)\right]_{p=0}
    .
\end{equation}
This is because, in the absence of other scales, the soft momentum expansion corresponds to an expansion in the global UV limit as a consequence of homogeneity:
the integrand satisfies
\begin{equation}
    \label{eq:homogeneity}
    \Rop\slashed\Sigma^{(L)}(t p;t\ell_1,\dots,t\ell_L)
    =t^{\,\omega_{\rm UV}}\;
    \Rop\slashed\Sigma^{(L)}(p;\ell_1,\dots,\ell_L)
\end{equation}
once the loop measure is included, so that sending $\ell_i\to\rho^{-1}\ell_i$ at fixed $p$
is equivalent to sending $p\to\rho\,p$ at fixed $\ell_i$. Since $\omega_{\rm UV}\big(\slashed\Sigma^{(L)}\big)=1$, the first two terms in the small $p$ expansion are exactly the non-integrable ones at every order.
However, the expansion above is not a suitable UV counterterm for our purposes: at $p=0$ its
propagator denominators introduce infrared divergences. We remove them by
\emph{massifying} the diagrams with a common auxiliary mass $M$, which in general breaks the homogeneity property in \cref{eq:homogeneity}. Due to this the right-hand side of \cref{eq:TaylorUV} might cease to be a valid global UV approximation of $\Rop\Sigma^{(L)}$. Below we introduce a massification procedure that avoids this problem.

The choice of massification is guided by one identity: a photon of vanishing momentum attached
to a fermion line acts as a derivative with respect to the momentum flowing along it. For any
fermion propagator of the form $S(q)=i(\slashed q-m)^{-1}=i(\slashed q+m)/(q^2-m^2)$, with $m$
constant,
\begin{equation}
    \label{eq:derivativeIsPhoton}
    \frac{\partial}{\partial q_\mu}S(q)=-S(q)\,(-i\gamma^\mu)\,S(q)\,,
\end{equation}
with $-i\gamma^\mu$ the photon--fermion vertex stripped of its coupling and $q$ flowing along the fermion arrow. The identity holds for massless propagators, $m=0$, and for massive ones only if the mass is included in both the numerator and the denominator. This has two important consequences. First, the vertex counterterm can be obtained from the self-energy counterterm by a momentum derivative. Second, as we will discuss in~\cref{sec:uv_lbl}, we construct the UV counterterm for the four-photon 1PI graph in the massless theory by approximating its local UV singularity with a massive light-by-light amplitude. By using fully massive propagators for light-by-light subgraphs, as well as for closed fermion loops to which the photon of a vertex subgraph attaches, we ensure that the corresponding UV counterterms integrate to zero, since the sum over photon attachments can be written as a total derivative.

The massive light-by-light amplitude counterpart must reproduce the singular behaviour of the massless graph, while any internal subgraph singularities introduced by the massive propagators, but absent in the massless theory, must be properly removed. For this reason, we introduce numerator masses only on closed fermion loops, whose fermion lines therefore carry a massive propagator, and denote the corresponding 1PI subgraphs by a tilde, $\widetilde{\slashed{\Sigma}}^{(L)}(p,M)$ and $\widetilde{\slashed\Gamma}{}^\mu(p,k,M)$, for which we provide appropriate UV counterterms below. On open fermion lines, massive $S(q)$ propagators are neither required nor desirable, as they would generate a logarithmically divergent mass term proportional to $M/\DM[2]{\ell}$, which has no counterpart in the massless self-energy.

We define the massification $\mathcal{M}$ by two rules:
\begin{itemize}
    \item every propagator denominator, of fermions and photons alike, becomes $\DM{q}$;
    \item the numerator of a fermion propagator becomes $\slashed q+M$ if the propagator lies on a
    closed fermion loop, and is left unchanged on the open fermion line.
\end{itemize}
Explicitly,
\begin{equation}\label{eq:massification_rule}
    \frac{-ig^{\mu\nu}}{q^2}\;\to\;\frac{-ig^{\mu\nu}}{\DM{q}}\,,
    \qquad\qquad
    \frac{i\slashed q}{q^2}\;\to\;
    \begin{cases}
        \dfrac{i\slashed q}{\DM{q}} & \text{on the open fermion line,}\\[10pt]
        S_M(q)\equiv i\,\dfrac{\slashed q+M}{\DM{q}} & \text{on a closed fermion loop,}
    \end{cases}
\end{equation}
so that $S_M$ obeys \cref{eq:derivativeIsPhoton} with $m=M$.
We indicate a massified integrand by an additional argument, $X(p,M)\equiv\mathcal{M}X(p)$, so that
$X(p)=X(p,0)$. In $\Rop X(p,M)$ the massified diagrams are subtracted by the counterterms of
their massified subgraphs, built with the same rules. A self-energy or vertex block can also sit
on a closed fermion loop of a larger diagram, as in the light-by-light subgraphs, for which we consider $\widetilde{\slashed{\Sigma}}^{(L)}(p,M)$ and $\widetilde{\slashed\Gamma}{}^\mu(p,k,M)$. We now discuss the UV subtraction of such massless and massive 1PI subgraphs.

The $L$-loop self-energy counterterm for massless fermion lines reads
\begin{equation}
    \label{eq:SigmaTaylorIntro}
    \UVb{\slashed\Sigma^{(L)}(p,M)}
    =\Rop\slashed\Sigma^{(L)}(0,M)
    +p_\mu\left[\frac{\partial}{\partial p_\mu}\Rop\slashed\Sigma^{(L)}(p,M)\right]_{p=0}
    \;=\;i\;\uvSigmaCTL\,.
\end{equation}
On the other hand, the self-energy on a closed fermion loop is subtracted, inside any massified block, by the following counterterm
\begin{align}\label{eq:SigmatildeTaylorIntro}
    \UVb{\widetilde{\slashed \Sigma}^{(L)}(p,M)}=\UVb{\slashed\Sigma^{(L)}(p,M)}+\delta_M \widetilde{\slashed \Sigma}^{(L)}\,,
\end{align}
where
\begin{align}\label{eq:deltaMSigma}
    \delta_M \widetilde{\slashed \Sigma}^{(L)}=\frac{1}{2}\left[\Rop \widetilde{\slashed\Sigma}^{(L)}(0,M)-\Rop \widetilde{\slashed\Sigma}^{(L)}(0,-M)\right]\,,
\end{align}
which corresponds to the sum of the counterterms of the massless theory and the zeroth-order term in the small-$p$ expansion of the odd component of the massive self-energy, which is logarithmically divergent.

The full first-order Taylor expansion in small $p$ of the entire $\Rop \widetilde{\slashed\Sigma}$, analogous to~\cref{eq:SigmaTaylorIntro}, does not in general define an allowed local counterterm. The difference between the two prescriptions is a term linear in $p$, vanishing upon integration by parity in the internal loop momenta. At low orders, when inserted into a closed fermion loop, this additional contribution gives rise to traces with an odd number of gamma matrices and hence vanishes locally. This is no longer guaranteed when two or more counterterm insertions associated with internal loop corrections occur within the same fermion loop. Such configurations first arise in light-by-light massive topologies at three loops\footnote{The prescription of~\cref{eq:SigmatildeTaylorIntro} first becomes relevant in the massive counterpart of $\Rop \Pi^{(3)\mu\nu\rho\sigma}$, when at least two UV counterterms of $\widetilde{\slashed\Sigma}^{(1)}(p,M)$ are inserted and the large-$p$ limit is taken while the remaining inner-loop momenta are kept hard.}, where we find that the additional contribution produces an integrand singularity in sub-limits with a large momentum $p$. Therefore, although the two prescriptions are equivalent at the integrated level, only the restricted expansion of~\cref{eq:SigmatildeTaylorIntro} avoids these spurious local singularities. The term $\delta_M\widetilde{\slashed\Sigma}^{(L)}$ thus isolates the pure logarithmic divergence of the massive self-energy, while preserving the required local UV finiteness.

Moving to the vertex counterterm, we split $\slashed\Gamma = \slashed\Gamma_{\Sigma} + \slashed\Gamma_{f}$, where $\slashed\Gamma_{\Sigma}$ 
collects all diagrams where the external photon attaches to the external fermion lines, and $\slashed\Gamma_{f}$ 
contains those where it attaches to internal fermion loops. Up to two loops $\slashed\Gamma = \slashed\Gamma_{\Sigma}$, 
while the first non-vanishing contribution to $\slashed\Gamma_f$ appears at three loops, 
with a closed fermion loop connected to the open line by three photons.\footnote{At two loops all contributions to $\slashed\Gamma_{f}$ vanish due to Furry's theorem.}

We define the counterterm of $\slashed\Gamma_\Sigma$ as the momentum derivative of the self-energy
counterterm, \ie as the coefficient of $p_\mu$ in \cref{eq:SigmaTaylorIntro},
\begin{equation}
    \label{eq:GammaFromSigmaIntro}
    \UVb{\slashed\Gamma_{\Sigma}^{(L)\mu}}
    =\frac{\partial}{\partial p_\mu}\UVb{\slashed\Sigma^{(L)}(p)}
    =\left[\frac{\partial}{\partial p_\mu}\Rop\slashed\Sigma^{(L)}(p,M)\right]_{p=0}
    \;=\;\frac{1}{-iQ}\;\uvGammaCTL\,.
\end{equation}
The local Ward identity holds by construction, at
every order and for every massification, and it is what guarantees $\delta_1=\delta_2$ below. In the massive case with closed fermion loops, we define $\UVb{\widetilde{\slashed\Gamma}{}_{\Sigma}^{(L)\mu}}$ to be identical to its massless counterpart. The differential Ward identity still holds in the massive case, since the additional term $\delta_M \widetilde{\slashed\Sigma}^{(L)}$ in~\cref{eq:deltaMSigma} is independent of the momentum $p$.

\begin{figure}[t]
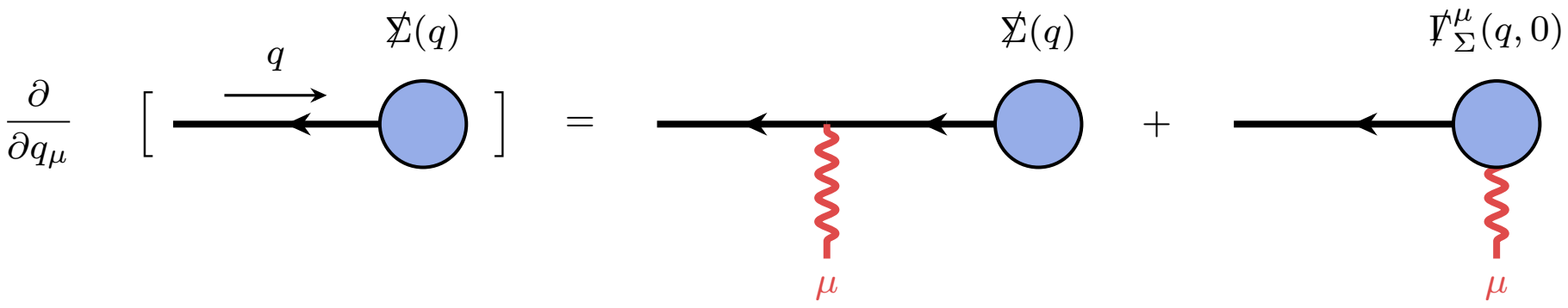

    \centering
    \uvProductRulePic
    \caption{Product rule for the derivative of a fermion propagator followed by a
    self-energy subgraph: the derivative acting on the propagator inserts a
    zero-momentum photon (red), that acting on the subgraph gives the corresponding
    zero-momentum vertex subgraph. It holds for massless lines and on closed fermion
    loops, where all lines carry $S_M$, and also for the UV counterterm of the subgraph,
    by \cref{eq:GammaFromSigmaIntro}.}
    \label{fig:w_id_massive}
\end{figure}

By
\cref{eq:derivativeIsPhoton}, the derivative of the fermion line carrying $p$ inserts a
zero-momentum photon on each of its propagators, including those inside subgraphs, while
the counterterms of the subgraphs follow by the product rule of \cref{fig:w_id_massive} and by
\cref{eq:GammaFromSigmaIntro} one order down. This gives, with $p$ routed along the fermion line, the exact integrand identity
\begin{equation}
    \label{eq:SigmaGammaIdentity}
    \frac{\partial}{\partial p_\mu}\Rop\slashed\Sigma^{(L)}(p)
    =\Rop\slashed\Gamma_{\Sigma}^{(L)\mu}(p,0)\,,
\end{equation}
which guarantees the Ward-identity cancellation for both open and closed fermion strings.

\begin{figure}[!th]
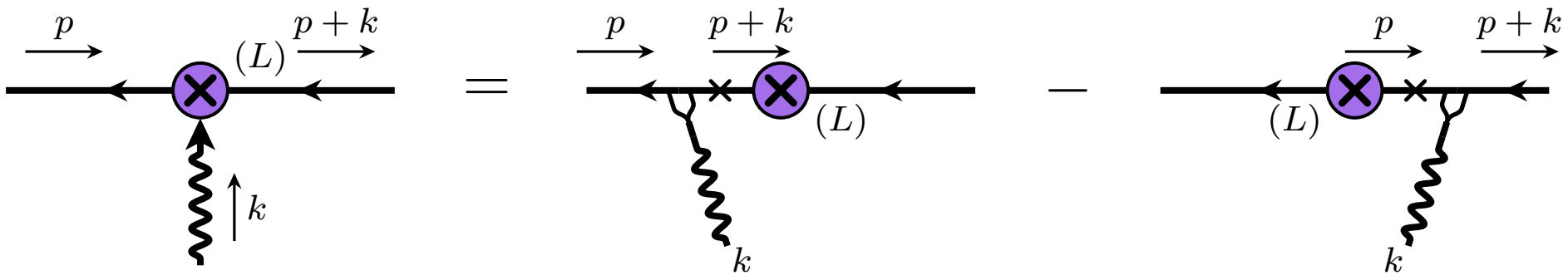

    \centering
    \newcommand{\wfSign}[1]{\quad\raisebox{\dimexpr 0.5ex-0.5\height+0.5\depth\relax}{\Large$#1$}\quad}
    \uvWardAPic
    \wfSign{=}
    \uvWardBPic
    \wfSign{-}
    \uvWardCPic
        \caption[Ward identity of the UV counterterms.]{Diagrammatic representation of the Ward identity in \cref{eq:UVWardFinite}.}
    \label{fig:UVWard}
\end{figure}

Since $\UVb{\slashed \Sigma^{(L)}(p)}$ is linear in $p$, the differential identity of~\cref{eq:GammaFromSigmaIntro} leads to a finite Ward-identity property. For any photon momentum $k$,
\begin{align}
    \label{eq:UVWardFinite}
    k_\mu \UVb{\slashed\Gamma_{\Sigma}^{(L)\mu}}
    =\UVb{\slashed\Sigma^{(L)}(p+k)}-\UVb{\slashed\Sigma^{(L)}(p)}\,.
\end{align}
Therefore, the Ward identity obeyed by the bare diagrams is also satisfied by their UV counterterms with no remainder, as pictorially represented in~\cref{fig:UVWard}. This non-trivial property is guaranteed by the construction of the vertex counterterm and by the linearity condition. The telescoping cancellation of a longitudinally polarised photon along a fermion line therefore survives UV renormalisation. 

\begin{figure}[t]
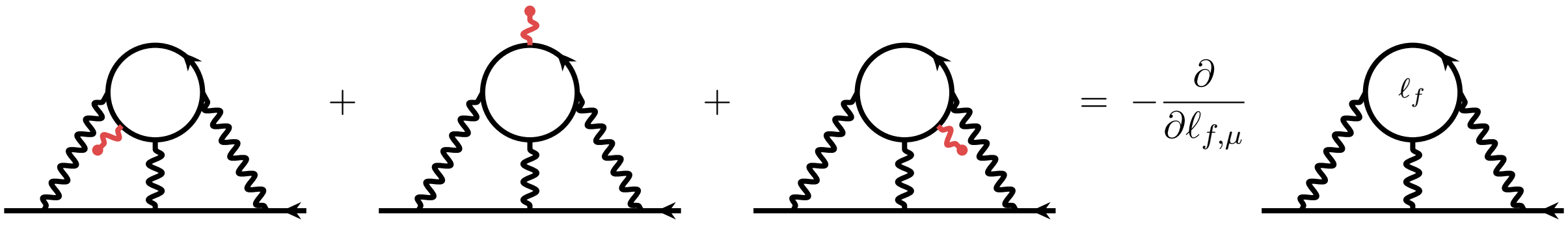

    \centering
    \[
    \uvclVertexL \;+\; \uvclVertexTop \;+\; \uvclVertexR
    \;=\; -\frac{\partial}{\partial \ell_{f,\mu}}\;\uvclParent
    \]
    \caption{Attachments of the zero-momentum photon (red) to a closed fermion loop
    connected to the open fermion line by three photons, the first topology of this kind
    in the vertex, at three loops. The loop momentum $\ell_f$ is routed along the fermion
    arrow.}
    \label{fig:closedLoopAttachments}
\end{figure}

The zero-momentum photon of $\slashed\Gamma_f$ instead attaches to closed fermion loops, whose massified
lines carry $S_M$. Routing the loop momentum $\ell_f$ of such a loop along its fermion arrow and
holding all other loop momenta fixed, \cref{eq:derivativeIsPhoton} turns the sum of its
attachments into minus the derivative of the loop with respect to $\ell_f$
(\cref{fig:closedLoopAttachments}). The product rule of \cref{fig:w_id_massive}, with  \cref{eq:SigmaGammaIdentity}, extends this to the self-energy and vertex subgraphs on
the loop and to their counterterms. We therefore subtract the overall UV divergence of $\slashed\Gamma_f$
by massifying it and setting the external momenta to zero,
\begin{equation}
    \label{eq:UVGammaf}
    \UVb{\slashed\Gamma_{f}^{(L)\mu}}=\Rop\slashed\Gamma_{f}^{(L)\mu}(0,0,M)\,.
\end{equation}
This counterterm integrates to zero since it is a sum of total derivatives, up to terms in which the photon is an external leg of
a lower-order light-by-light counterterm, which vanish upon integration by \cref{eq:lblZero}.
A similar construction gives the local renormalisation of the
light-by-light subgraphs, discussed in \cref{sec:uv_lbl}.

Both renormalisation constants now follow from the same object. The momentum-independent
coefficient of \cref{eq:SigmaTaylorIntro} integrates to zero: with no numerator mass on the open
line, it contains an odd number of Dirac matrices along that line, and at $p=0$ there is no external
vector to build such a structure, so its integral vanishes by Lorentz invariance. So does
$\UVb{\slashed\Gamma_f^{(L)\mu}}$. \Cref{eq:deltaDefs} then gives
\begin{align}
    \label{eq:deltaFromSigma}
    \gamma^\mu\,\delta_{1}^{(L)}
    &=-\int_{\ell_1\ldots\ell_L}
        \left[\frac{\partial}{\partial p_\mu}\Rop\slashed\Sigma^{(L)}(p,M)\right]_{p=0},
    \\
    \delta_{2}^{(L)}
    &=-\int_{\ell_1\ldots\ell_L}\slashed p^{-1}p_\mu\,
        \left[\frac{\partial}{\partial p_\mu}\Rop\slashed\Sigma^{(L)}(p,M)\right]_{p=0}.
\end{align}
Commuting in the second line the $\slashed{p}^{-1}p_\mu$ factor with the integration, one finds
\begin{equation}
    \label{eq:deltaOneEqTwo}
    \delta_{2}^{(L)}
    =\slashed p^{-1}p_\mu\gamma^\mu\,\delta_{1}^{(L)}
    =\delta_{1}^{(L)}\,,
\end{equation}
which is \cref{eq:Z1eqZ2} at every loop order.

Different massification prescriptions for the UV counterterms are possible and lead to different integrand representations. However, the integrated amplitude in~\cref{eq:LSZ} is independent of this choice, provided that the vertex counterterm is defined consistently and the external-leg corrections are properly accounted for.

\subsubsection{Photon self-energy}
\label{sec:uv_photon}

Gauge invariance makes the integrated photon self-energy transverse,
\begin{equation}
    \label{eq:PiTransverse}
    \int_{\ell_1\ldots\ell_L}\Rop\Pi^{(L)\mu\nu}(p)
    =\left(p^2g^{\mu\nu}-p^\mu p^\nu\right)\Pi^{(L)}(p^2)\,,
\end{equation}
with $p$ the incoming photon momentum. Since the $p^\mu p^\nu$ term does not contribute to
QED amplitudes~\cite{Anastasiou:2020sdt}, we replace the block by its tensor-reduced form
\begin{equation}
    \label{eq:PiTRdef}
    \Pi^{(L)\mu\nu}_{\rm TR}(p;\ell_1,\dots,\ell_L)=g^{\mu\nu}p^2\,\Pi^{(L)}(p;\ell_1,\dots,\ell_L)\,,
\end{equation}
with $\Pi^{(L)}$ a scalar integrand integrating to $\Pi^{(L)}(p^2)$. The bare $p^2$
cancels one of the two photon propagators surrounding the insertion, which removes the
doubled propagator that would otherwise turn the logarithmic collinear singularity into a
power-like one (\cref{sec:limits_and_obstacles}).

The scalar integrand is not unique, and constructing it is where the difficulty lies. The
obvious projection $g_{\mu\nu}\Rop\Pi^{(L)\mu\nu}/[(d-1)p^2]$ has the right integral, but its
numerator does not vanish pointwise at $p^2=0$, so that it reintroduces precisely the
$1/p^2$ the reduction is meant to remove. In general the scalar has to be obtained with
integration-by-parts (IBP) identities~\cite{Tkachov:1981wb,Chetyrkin:1981qh,Laporta:2000dsw}, which are themselves not unique, and we require the
resulting decomposition to satisfy two conditions: its coefficients must be free of inverse
powers of $p^2$, so that the doubled propagator is genuinely removed, and free of poles
$1/(d-4)$, which would call for the ${\cal O}(\epsilon)$ parts of the integrands and
prevent their integration in four dimensions. At one loop the reduction amounts to dropping
scaleless tadpoles, while at two loops it requires genuine IBP identities
(\cref{sec:uv_oneloop,sec:uv_twoloop}).

The first condition also fixes the form of the counterterm. With coefficients polynomial in
$p^2$, each term $(p^2)^n f_n$ of $\Pi^{(L)}$ has $f_n$ homogeneous of degree $-2n$ in the
momenta, and by homogeneity the scalar is at most
logarithmically divergent: on top of removing the doubled propagator, the reduction lowers
the degree of divergence from the $\omega_{\rm UV}=2$ of \cref{eq:omegaBlocks} to
$\omega_{\rm UV}=0$. The prefactor $g^{\mu\nu}p^2$ is not expanded by the UV operation, and only
the massified zeroth Taylor coefficient of the scalar is needed,
\begin{equation}
    \label{eq:UVPiGeneral}
    \UVb{\Pi^{(L)\mu\nu}_{\rm TR}}=g^{\mu\nu}p^2\,\UVb{\Pi^{(L)}}\,,
    \qquad
    \UVb{\Pi^{(L)}}=\,\Rop\Pi^{(L)}(0;\ell_1,\dots,\ell_L,M )\,,
\end{equation}
from which $\delta_3^{(L)}$ is read off \cref{eq:deltaDefs} as
$\int\UVb{\Pi^{(L)\mu\nu}_{\rm TR}}=g^{\mu\nu}p^2\,\delta_3^{(L)}$.

The tensor reduction can equivalently be implemented locally by introducing the vanishing counterterm $\delta\Pi^{(L)\mu\nu}_{}=\Pi_{\rm TR}^{(L)\mu\nu}-\Pi_{}^{(L)\mu\nu}$, which effectively performs the reduction at the integrand level. Here, however, we work directly with the tensor-reduced representation. The UV approximation $\UV_\ell[\delta\Pi^{(L)\mu\nu}_{}]$ does not integrate to zero, so that the choice of tensor-reduced representation fixes the corresponding local UV counterterm and therefore the coupling-renormalisation scheme. This motivates performing the tensor reduction of the bosonic propagator \emph{a priori}.

\subsubsection{Light-by-light}
\label{sec:uv_lbl}

The overall light-by-light divergence is logarithmic: terms involving external
momenta or masses are suppressed by additional powers of the hard loop momenta.
We can therefore set the external momenta to zero and massify the diagrams with
\cref{eq:massification_rule}, which regulates the resulting infrared singularities
without changing the overall UV divergence. The fermion lines all belong to closed
loops and therefore carry $S_M$. The overall counterterm is then
\begin{equation}
    \label{eq:UVBoxDef}
    \UVb{\Pi^{(L)\mu\nu\rho\sigma}}
    =\left.\Rop \Pi^{(L)\mu\nu\rho\sigma}(M)
      \right|_{p_1=p_2=p_3=p_4=0}
    \;=\;\uvBoxCTL\,,
\end{equation}
where, as for any massified block, $\Rop$ subtracts the UV subdivergences with the
counterterms of the massified subgraphs. In the discussion, we keep implicit the dependence on the loop momenta. The self-energy and vertex subgraphs lie on the
fermion loop, so these are the tilded counterterms of \cref{sec:uv_fermion}, obtained from
\cref{eq:SigmatildeTaylorIntro,eq:SigmaTaylorIntro}. The lower-order four-photon counterterms
in $\Rop$ are defined by the same prescription.

A local counterterm for the one-loop light-by-light subgraphs was already
constructed in~\citere{Anastasiou:2020sdt}, starting from the massless
integrand at zero external momenta and regulating its infrared behaviour with
a mass in the propagator denominators only. That counterterm removes the UV
singularity, but it does not integrate to zero: it leaves a finite remainder
that is compensated separately. The prescription of \cref{eq:UVBoxDef}
differs in keeping $M$ also in the numerators of the fermion propagators, as
\cref{eq:massification_rule} prescribes on closed loops, so that
\cref{eq:derivativeIsPhoton} holds exactly. As we now show, this is enough for the
counterterm to integrate to zero at every loop order, as required by \cref{eq:lblZero}.

Since all external momenta vanish, we single out one external photon, the
\emph{marked} photon with index $\sigma$, and sum over all places where it
attaches to the rest of the diagram. By \cref{eq:derivativeIsPhoton}, attaching it
to a fermion propagator gives minus the derivative of that propagator with
respect to its momentum. We show that the sum of attachments is always a total
derivative in a loop momentum, or vanishes on its own.

\begin{figure}[t!]
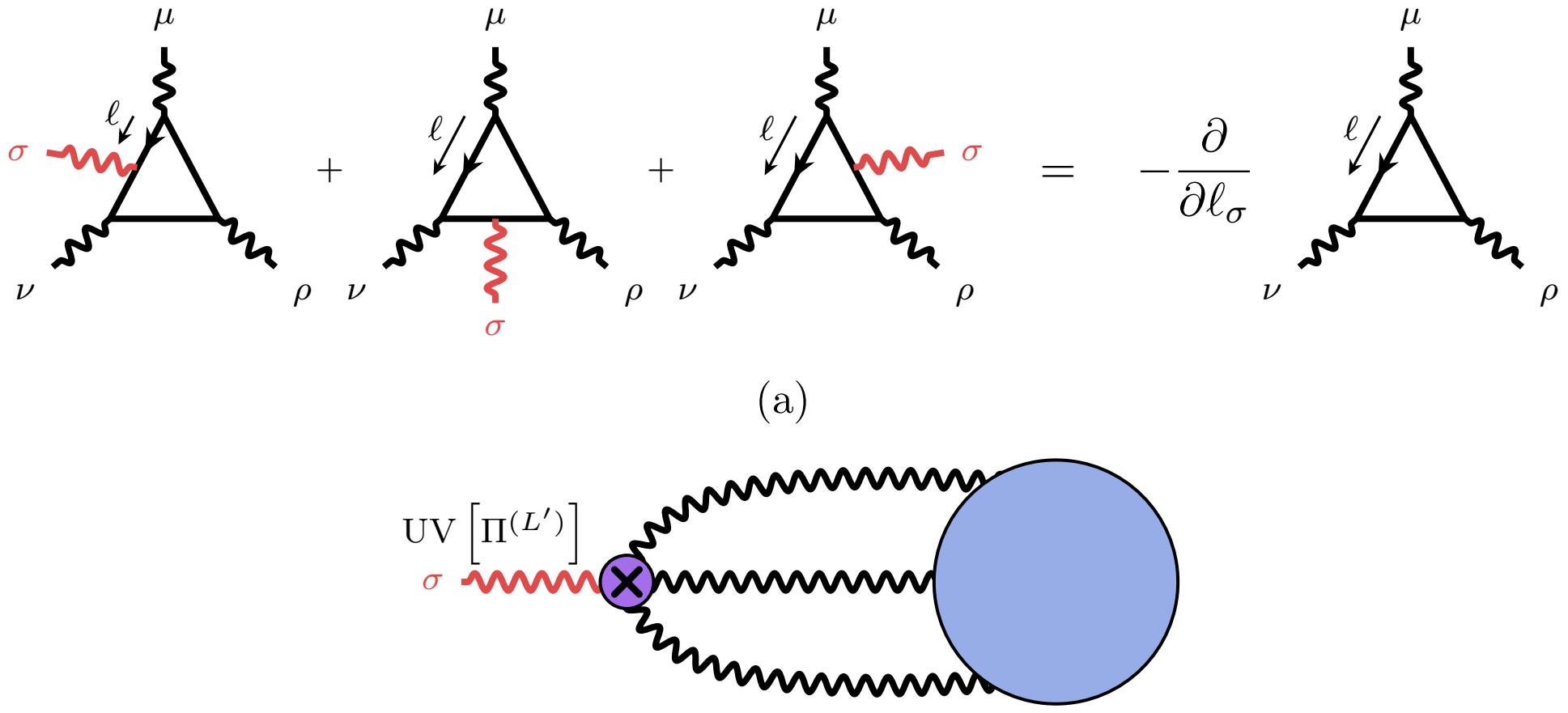

    \centering
    \captionsetup[subfigure]{hypcap=true}
    \begin{subfigure}{\linewidth}
    \centering
    \uvLblMarkedLoopPic
    \caption{}\label{fig:lbl_marked_loop}
    \end{subfigure}
    \par\medskip
    \begin{subfigure}{\linewidth}
    \centering
    \uvLblMarkedCTPic
    \caption{}\label{fig:lbl_marked_counterterm}
    \end{subfigure}
    \caption{In red, the marked external photon with zero momentum.
    (\subref{fig:lbl_marked_loop}) At one loop, the sum over all attachments of the
    marked photon is a total derivative.
    (\subref{fig:lbl_marked_counterterm}) A proper $L'$-loop four-photon counterterm attached
    to the rest of the diagram, represented by the blue blob, integrates to zero by the lower-order result.}
    \label{fig:lbl_marked_attachments}
\end{figure}

For a fixed ordering of the three unmarked photons, the three
boxes in \cref{fig:lbl_marked_loop} are the attachments of the marked photon to
the three propagators of a triangle. By \cref{eq:derivativeIsPhoton} their sum is
minus the derivative of the triangle with respect to its loop momentum~$\ell$.
The other ordering gives the remaining three boxes, so the one-loop counterterm
is a total derivative and integrates to zero (see \cref{eq:UVBoxOne} for its
explicit form).

Beyond one loop, the marked photon can also attach to a self-energy or vertex
correction, or to its UV counterterm, as well as to the adjoining propagators.
As for the closed loops of $\slashed\Gamma_f$ in \cref{sec:uv_fermion}, the product rule of
\cref{fig:w_id_massive}, the identity \cref{eq:SigmaGammaIdentity} and the
local Ward identity \cref{eq:GammaFromSigmaIntro} for the tilded counterterms combine
these attachments, including repeated and nested ones, into the derivative of the whole
loop. The sum over all attachments to a given fermion loop is therefore a total
derivative in its loop momentum~$\ell$,\footnote{Here we assume that one of the fermion propagators along that fermion loop has momentum $\ell$.} with the photon momenta and the other loop
momenta held fixed. This holds for every fermion loop to which the marked photon can attach.

The marked photon may instead be an external
leg of a lower-order four-photon counterterm subtracted in $\Rop$
(\cref{fig:lbl_marked_counterterm}). That counterterm does not depend on its
external momenta, so it integrates to zero on its own by the lower-order result.
Finally, the marked photon cannot belong to a three-photon fermion-loop subgraph, since these have already been discarded by Furry's theorem. Every attachment is therefore
either a total derivative or zero, and by induction from the one-loop result
\cref{eq:lblZero} holds at all orders. Our all-order construction thus yields a four-photon counterterm with vanishing integral.

\begin{figure}[t!]
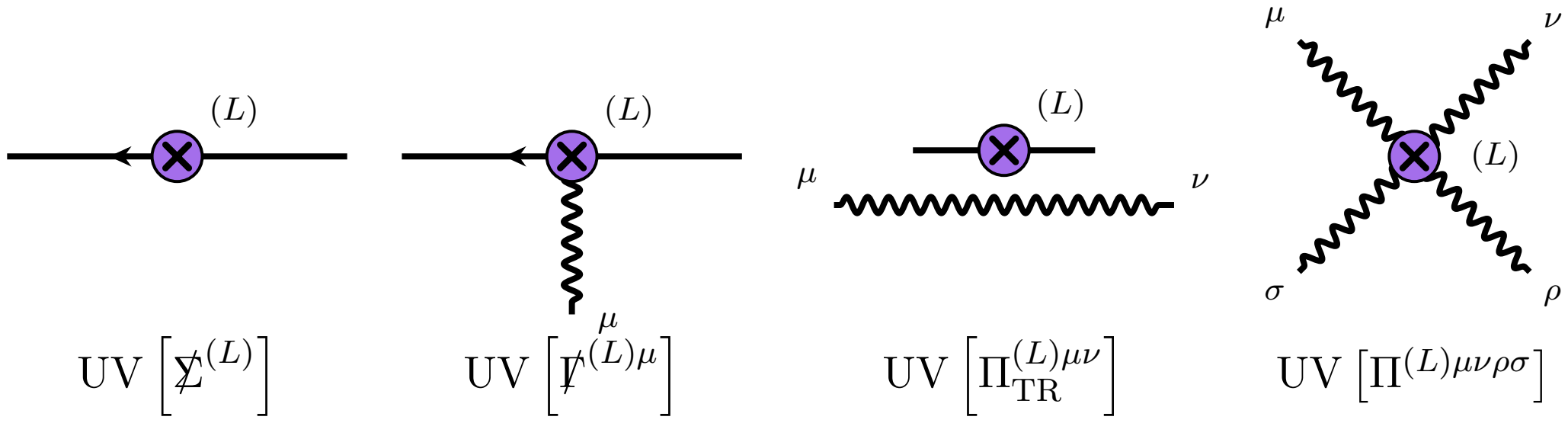

    \centering
    \begin{tabular}{cccc}
    \uvSigmaCTL & \uvGammaCTL & \uvTRphotL & \uvBoxCTL \\[4pt]
    $\UVb{\slashed\Sigma^{(L)}}$ & $\UVb{\slashed\Gamma^{(L)\mu}}$ & $\UVb{\Pi^{(L)\mu\nu}_{\rm TR}}$ & $\UVb{\Pi^{(L)\mu\nu\rho\sigma}}$
    \end{tabular}
    \caption{The local counterterms, at generic loop order $L$, of the four 1PI building
    blocks of \cref{eq:blockDefs}, which carry the UV divergences of QED amplitudes.
    A crossed purple blob is a UV counterterm and
    the photon self-energy counterterm is that of the tensor-reduced block, in
    which the scalar bubble multiplies the tree-level photon propagator.}
    \label{fig:uv_blocks}
\end{figure}

We summarise all necessary local UV counterterms in \cref{fig:uv_blocks}.

\subsection{One-loop counterterms}
\label{sec:uv_oneloop}

At one loop there are no subdivergences so $\Rop X^{(1)}=X^{(1)}$. Below we discuss each counterterm in order.

\paragraph{Fermion self-energy and vertex.}
For the fermion self-energy and the vertex,
\cref{eq:SigmaTaylorIntro,eq:GammaFromSigmaIntro} give
\begin{align}
    \label{eq:SigmaOne}
    -i\,\slashed\Sigma^{(1)}(p;\ell)\;&=\uvSigmaBare=\;i\,Q^2(2-d)\,
        \frac{\slashed p-\slashed\ell}{\ell^2(p-\ell)^2}\,,
    \\[6pt]
    \label{eq:GammaOne}
    -iQ\,\slashed\Gamma^{(1)\mu}(p,k;\ell)\;&=\;\;\uvGammaBare
    =\;-iQ^3
        \frac{\gamma^\alpha(\slashed p-\slashed\ell)\,\gamma^\mu\,(\slashed p-\slashed\ell-\slashed k)\gamma_\alpha}
             {\ell^2(p-\ell)^2(p-\ell-k)^2}\,,
    \\[6pt]
    \label{eq:UVSigmaOne}
    -i\,\UVb{\slashed\Sigma^{(1)}(p;\ell)}\;&=\uvSigmaCT{1}=\;i\,Q^2(2-d)\left[
        \frac{\slashed p-\slashed\ell}{\DM[2]{\ell}}-\frac{2(p\cdot\ell)\,\slashed\ell}{\DM[3]{\ell}}\right],
    \\[6pt]
    \label{eq:UVGammaOne}
    -iQ\,\UVb{\slashed\Gamma^{(1)\mu}(\ell)}\;&=\;\uvGammaCT{1}=iQ^3\,(2-d)\left[
        \frac{\gamma^\mu}{\DM[2]{\ell}}-\frac{2\ell^\mu\slashed\ell}{\DM[3]{\ell}}\right],
\end{align}
the vertex counterterm being the $p_\mu$ coefficient of the self-energy one. Since the
open line carries no numerator mass, neither counterterm depends on $M$ except through
$\DM{\ell}$. The vertex counterterm differs from the massified vertex diagram
$\slashed\Gamma^{(1)\mu}(0,0,M;\ell)=-Q^2(2-d)\big[\ell^2\gamma^\mu-2\ell^\mu\slashed\ell\big]/\DM[3]{\ell}$
by the UV-finite term $Q^2(2-d)M^2\gamma^\mu/\DM[3]{\ell}$.

\paragraph{Photon self-energy.}
No IBP identity is needed at one loop: contracted with $g_{\mu\nu}/(d-1)$ the fermion
bubble gives $p^2$ times a scalar bubble plus two scaleless tadpoles, which we drop, so that
\begin{align}
    \label{eq:PiOne}
    i\,\Pi^{(1)\mu\nu}(p;\ell) \;&=\uvPiBare =\;
        i\,\nf{2}\frac{\Tr\left[\gamma^\mu\slashed\ell\,\gamma^\nu(\slashed p-\slashed\ell)\right]}
             {\ell^2(p-\ell)^2}\,,
    \\[6pt]
    \label{eq:PiTROne}
    \Pi^{(1)\mu\nu}_{\rm TR}(p;\ell) \;&=\; g^{\mu\nu}p^2\,\Pi^{(1)}(p;\ell)\,,
    \\[6pt]
    \label{eq:PiScalarOne}
    \Pi^{(1)}(p;\ell) \;&=\; \nf{2}\,\frac{2(2-d)}{d-1}\,\frac{1}{\ell^2(p-\ell)^2}\,,
\end{align}
and \cref{eq:UVPiGeneral} gives
\begin{align}
    \label{eq:UVPiTROne}
    \UVb{\Pi^{(1)\mu\nu}_{\rm TR}(p;\ell)} \;&=\; g^{\mu\nu}p^2\,\UVb{\Pi^{(1)}(p;\ell)}\,,
    \\[6pt]
    \label{eq:UVPiScalarOne}
    \UVb{\Pi^{(1)}(p;\ell)} \;&=\; \mathcal{M} \left[\Pi^{(1)}(p;\ell)\Big|_{p=0}\right] =\; \nf{2}\,\frac{2(2-d)}{d-1}\,\frac{1}{\DM[2]{\ell}}\,.
\end{align}
In diagrams, the tensor-reduced self-energy inserted in a photon propagator and its UV
counterterm are drawn as
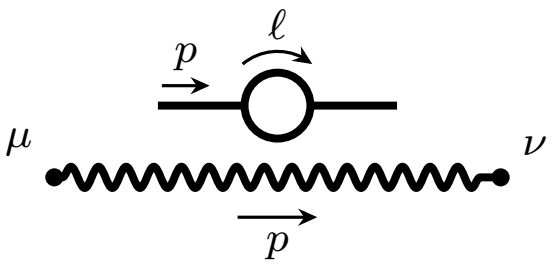
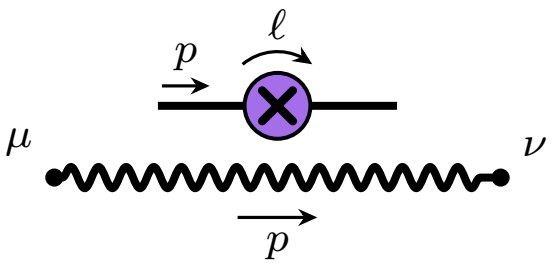
\begin{equation}
\begin{aligned}
    \uvTRphotDot{1}{0}\;&=\;\frac{-ig^{\mu\nu}}{p^2}\,\Pi^{(1)}(p;\ell)\,, \\[8pt]
    \uvTRphotDot{1}{1}\;&=\;\frac{-ig^{\mu\nu}}{p^2}\,\UVb{\Pi^{(1)}(p;\ell)}\,,
\end{aligned}
\end{equation}
where the notation highlights that the tree-level propagator is multiplied by a scalar integral.

\paragraph{Light-by-light.}
The one-loop four-photon block is the sum of the six box orderings,
\begin{equation}
    \label{eq:BoxOne}
    \Pi^{(1)\mu\nu\rho\sigma}(k_i;\ell)\;=\;\uvBoxBare\;+\;\text{permutations}\,.
\end{equation}
The prescription in \cref{eq:UVBoxDef} replaces each
fermion propagator by $S_M$ of \cref{eq:massification_rule} and sets all external
momenta to zero. One finds
\begin{equation}
\begin{aligned}
    \label{eq:UVBoxOne}
    &\UVb{\Pi^{(1)\mu\nu\rho\sigma}(\ell)}\;=\; \uvBoxCT{1}
        =\;-i\,\nf{4}\,\Tr\left[\gamma^\mu S_M\,\gamma^\nu S_M\,
            \gamma^\rho S_M\,\gamma^\sigma S_M\right]
        \;+\;\text{perms.} \\
        &=\; 4i\,\nf{4}\Bigg\{
        -\frac{2}{\DM[2]{\ell}}
        \left(
            g^{\mu\nu}g^{\rho\sigma}
            +g^{\mu\rho}g^{\nu\sigma}
            +g^{\mu\sigma}g^{\nu\rho}
        \right)
        +\frac{8}{\DM[3]{\ell}}
        \Big(
            g^{\mu\nu}\ell^\rho\ell^\sigma
            +g^{\mu\rho}\ell^\nu\ell^\sigma
        \\
        &\hphantom{{}=\;4i\,\nf{4}\Bigg\{}  
        +g^{\mu\sigma}\ell^\nu\ell^\rho
        +g^{\nu\rho}\ell^\mu\ell^\sigma
        +g^{\nu\sigma}\ell^\mu\ell^\rho
        +g^{\rho\sigma}\ell^\mu\ell^\nu
        \Big)-\frac{48\,\ell^\mu\ell^\nu\ell^\rho\ell^\sigma}{\DM[4]{\ell}}
        \Bigg\}\,,
\end{aligned}
\end{equation}
where we left implicit that $S_M \equiv S_M(\ell)$ and which indeed can be re-written as the total derivative
\begin{equation*}
    \UVb{\Pi^{(1)\mu\nu\rho\sigma}(\ell)}
    =4 i\,\nf{4}\frac{\partial}{\partial\ell_\sigma}
    \left[
        -\frac{2\left(g^{\mu\nu}\ell^\rho+g^{\mu\rho}\ell^\nu
            +g^{\nu\rho}\ell^\mu\right)}{\DM[2]{\ell}}
        +\frac{8\ell^\mu\ell^\nu\ell^\rho}{\DM[3]{\ell}}
    \right],
\end{equation*}
and therefore integrates to zero. It differs from the counterterm
of~\citere{Anastasiou:2020sdt} only by UV-finite terms.

\subsection{Two-loop counterterms}
\label{sec:uv_twoloop}
\paragraph{Fermion self-energy and vertex.}
At two loops, the fermion self-energy, with its proper one-loop subdivergences subtracted, reads
{\small\uvTwoScale{0.43pt}%
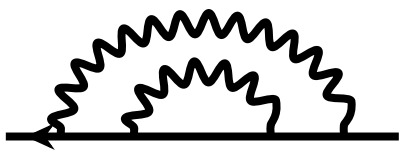
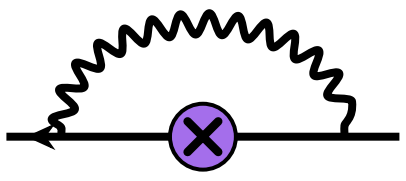
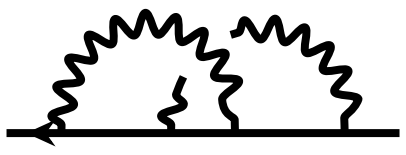
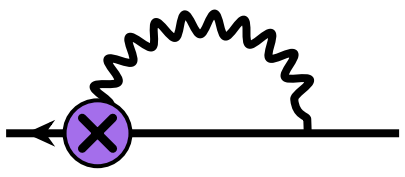
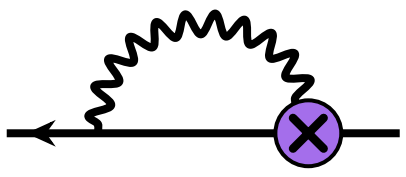
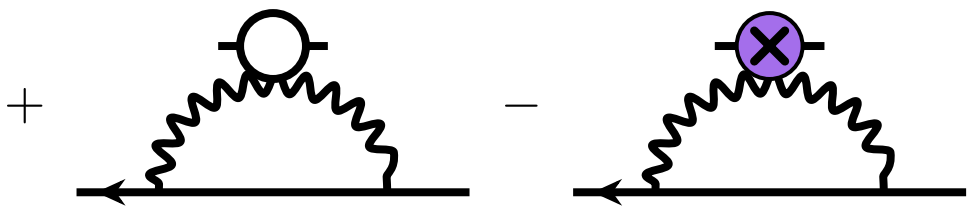
\begin{align}\label{eq:RSigmaTwo}
    -i\,\Rop\slashed\Sigma^{(2)}
    ={}& \uvSigmaTwoRb \;-\; \uvSigmaTwoRbCT
    \nonumber\\
    &+\; \uvSigmaTwoCr \;-\; \uvSigmaTwoCrCTa \;-\; \uvSigmaTwoCrCTb
    \nonumber\\
    &+\; \uvSigmaTwoNf \;-\; \uvSigmaTwoNfCT
\end{align}}%
The first line is the nested rainbow with the counterterm of its one-loop
subdivergence, the second the crossed topology with the counterterms of its two one-loop
vertex subdivergences, and the third the vacuum-polarisation insertion with the
counterterm of the fermion loop, the first two lines carrying $Q^4$ and the third $Q^2\nf{2}$, and
{\small\uvTwoScale{0.43pt}%
\begin{align}\label{eq:RGammaTwo}
    -iQ\,\Rop\slashed\Gamma^{(2)\mu}
    ={}& \uvGamTwoRbA \;+\; \uvGamTwoRbB \;+\; \uvGamTwoRbC
    \nonumber\\
    &-\; \uvGamTwoRbCTa \;-\; \uvGamTwoRbCTc \;-\; \uvGamTwoRbCTb
    \nonumber\\
    &+\; \uvGamTwoCrA \;+\; \uvGamTwoCrC \;+\; \uvGamTwoCrB
    \nonumber\\
    &-\; \uvGamTwoCrCTb \;-\; \uvGamTwoCrCTa
    \nonumber\\
    &+\; \uvGamTwoNf \;-\; \uvGamTwoNfCT
\end{align}}%
The first two lines are the nested rainbow with the external photon on each of its three
internal propagators, followed by the counterterms of the self-energy and vertex
subdivergences. The third line is the crossed skeleton, whose middle attachment has no
subdivergence at all, since with the external photon between the two crossings both
one-loop subgraphs become four-point and hence convergent. The fourth line contains the
counterterms of the vertex subdivergences of the crossed skeleton, and the last one the
vacuum-polarisation insertion and its counterterm, with the same charge factors as for the self-energy. The new two-loop counterterms for 
the fermion propagator and the vertex are therefore obtained by applying
\cref{eq:SigmaTaylorIntro,eq:GammaFromSigmaIntro} to $\Rop\slashed\Sigma^{(2)}$ and 
$\Rop\slashed\Gamma^{(2)\mu}$ above:
\begin{align}
    \label{eq:UVSigmaGammaTwo}
    -i\,\UVb{\slashed\Sigma^{(2)}(p)}\;&=\;\uvSigmaCT{2}\,,
    &
    -iQ\,\UVb{\slashed\Gamma^{(2)\mu}}\;&=\;\uvGammaCT{2}\,.
\end{align}
As we have proven above, $\delta_{1}^{(2)}=\delta_{2}^{(2)}$ follows from
\cref{eq:deltaOneEqTwo} with no further work.

\paragraph{Photon self-energy.}
The subtracted photon self-energy is
{\small\uvTwoScale{0.48pt}%
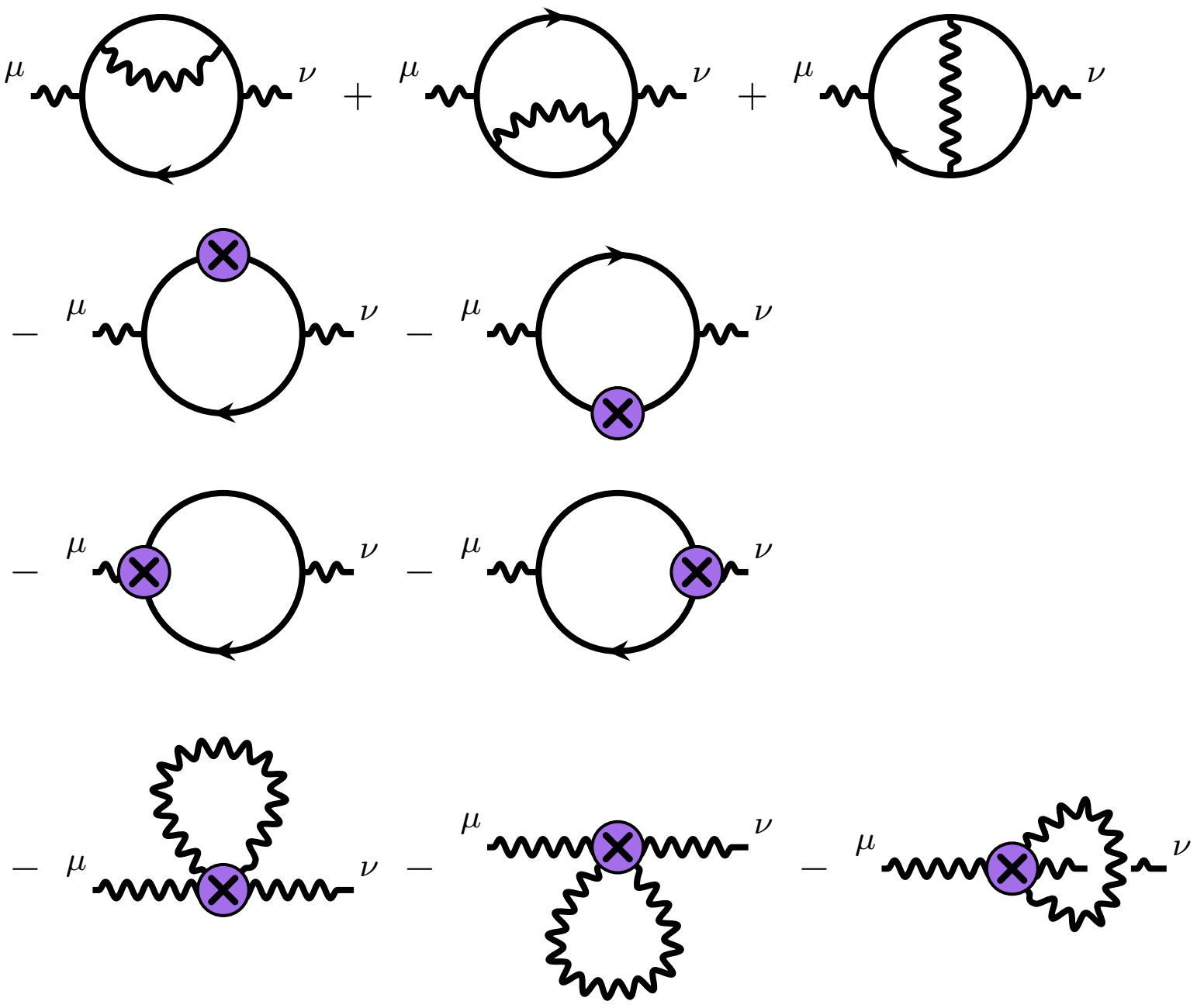
\begin{align}\label{eq:RPiTwo}
    i\,\Rop\Pi^{(2)\mu\nu}
    ={}& \uvPiTwoSEa \;+\; \uvPiTwoSEb \;+\; \uvPiTwoVx
    \nonumber\\*
    &-\; \uvPiTwoSEaCT \;-\; \uvPiTwoSEbCT
    \nonumber\\*
    &-\; \uvPiTwoVxCTa \;-\; \uvPiTwoVxCTb
    \nonumber\\*
    &-\; \uvPiTwoLblCTa \;-\; \uvPiTwoLblCTb \;-\; \uvPiTwoLblCTc
\end{align}}%
The first two panels carry a self-energy insertion on either arc of the fermion loop and
are subtracted by the corresponding $\UVb{\slashed\Sigma_{f}^{(1)}}$, the self-energy counterterm of the species $f$ running in the loop, the two panels of the
second line; in the third the internal photon runs across the loop and dresses both
external vertices, so it carries two vertex subdivergences, removed by the two panels
of the third line. In addition, at fixed
internal-photon momentum the fermion loop of each bare diagram is a light-by-light subgraph, logarithmically
divergent as the momentum circulating in the loop becomes large. Its subdivergence is removed in the last line by the
counterterm of \cref{sec:uv_lbl}, with two of its legs joined by the internal photon: emitted
and reabsorbed on the same side for the first two diagrams, and emitted on one side and
reabsorbed on the other, jumping over an external photon, for the third.

The sum of the counterterm panels provides no contribution to the amplitude. 
Those of the last line vanish
upon integration over $\ell_1$ by \cref{eq:lblZero}. Each panel of the second and third lines is
instead the one-loop bubble with an insertion whose own loop integrates to a one-loop
renormalisation constant, and the two vertex panels enter with the sign opposite to the two
self-energy ones, so that
\begin{equation}
    \label{eq:PiTwoCTvanish}
    \int_{\ell_2}\Big[\,\text{second and third lines of \cref{eq:RPiTwo}}\,\Big]
    \;=\;
    2i\sum_f\left(\delta_{1,f}^{(1)}-\delta_{2,f}^{(1)}\right)\Pi^{(1)\mu\nu}_{f}(p;\ell_1)
    \;=\;0\,,
\end{equation}
by the one-loop Ward identity \cref{eq:deltaOneEqTwo}, where $\Pi^{(1)\mu\nu}_{f}$ is the one-loop bubble of species $f$, so that $\Pi^{(1)\mu\nu}=\sum_f\Pi^{(1)\mu\nu}_f$. All counterterm panels can therefore
be dropped before the reduction, and only the three bare topologies have to be reduced.

Unlike at one loop, contracting these with $g_{\mu\nu}/(d-1)$ does not expose an overall
$p^2$ up to scaleless terms, and IBP identities are needed. A decomposition satisfying the
two conditions of \cref{sec:uv_photon} exists, and the three bare diagrams collapse onto two scalar
integrals: 
\begin{align}
    \label{eq:PiTRTwoResult}
    \Pi^{(2)\mu\nu}_{\rm TR}(p;\ell_1,\ell_2)
    &=g^{\mu\nu}p^2\,\Pi^{(2)}(p;\ell_1,\ell_2)\,,
    \nonumber\\[4pt]
    \Pi^{(2)}(p;\ell_1,\ell_2)
    &=
    \nf{4}
    \frac{2(d-2)}{(d-1)(3d-8)} \Bigg[ (62 - 37d + 5d^{2}) \frac{2 \ell_{1} \cdot  \ell_2}{D_1 D_2 D_3 D_4 D_5}
    \nonumber\\
    &\hphantom{{}=\frac{2(2-d)}{(d-1)(3d-8)}\Bigg[}
      -\,{\left(d^2 -11d +20\right)}\,
      \frac{p^2}{D_1D_2D_3D_4D_5}
      \Bigg],
\end{align}
with the massless propagator denominators
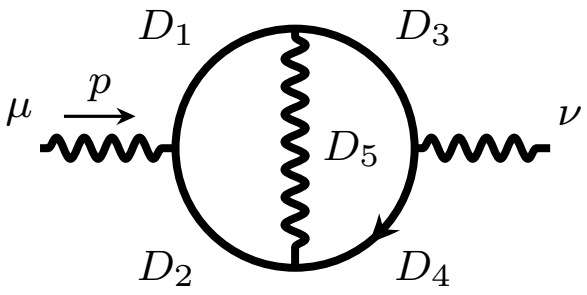
\begin{equation}
    \label{eq:PiTwoProps}
    \begin{gathered}
    \uvPiTwoProps
    \\[4pt]
    D_1=\ell_1^2\,,\quad
    D_2=(\ell_1-p)^2\,,\quad
    D_3=\ell_2^2\,,\quad
    D_4=(\ell_2-p)^2\,,\quad
    D_5=(\ell_1-\ell_2)^2\,.
    \end{gathered}
\end{equation}
The second term in \cref{eq:PiTRTwoResult} is finite and can be integrated directly in four
dimensions. The first term has an overall logarithmic UV divergence when both loop momenta become large, whereas its proper UV regions are convergent. Writing $\Delta_i\equiv D_i-M^2$ for the $p$-independent denominators, $i=1,3,5$, the divergence is removed by 
\begin{equation}
    \label{eq:RUVPiTwo}
    \UVb{\Pi^{(2)}}
    =
    \nf{4}
    \frac{4(d-2)(62-37d+5d^2)}{(d-1)(3d-8)} \frac{\ell_1 \cdot \ell_2}{\Delta_1 ^2 \Delta_3^2 \Delta_5} \, . 
\end{equation}
The difference $\Pi^{(2)} - \UVb{\Pi^{(2)}}$ is UV convergent. 

\paragraph{Light-by-light.}
At two loops, the massive light-by-light diagrams contain an internal photon 
exchanged around the fermion loop. Its proper subdivergences
are removed by the one-loop counterterms of the self-energy and vertex subgraphs on the
fermion loop,
with representative topologies
\begin{align}\label{eq:RBoxTwo}
    \Rop \Pi^{(2)\mu\nu\rho\sigma}(k_1,k_2,k_3,M)
    ={}& \uvBoxTwoA + \uvBoxTwoB + \uvBoxTwoSE
    \nonumber\\
    &- \uvBoxTwoCT - \uvBoxTwoSECT + \quad \text{permutations}\,.
\end{align}
All propagators in these diagrams carry the common mass $M$, the fermion ones with the
numerator mass of $S_M$. Applying \cref{eq:SigmatildeTaylorIntro,eq:deltaMSigma,eq:GammaFromSigmaIntro} to the
self-energy subgraph $\widetilde{\slashed\Sigma}{}^{(1)}(p,M;\ell)=-Q^2\,
[(2-d)(\slashed p-\slashed\ell)-dM]/[\DM[1]{\ell}\,\DM[1]{(p-\ell)}]$, the numerator mass modifies
\cref{eq:UVSigmaOne,eq:UVGammaOne} as follows
\begin{align}
    \label{eq:UVSigmaMassiveOne}
    \UVb{\widetilde{\slashed\Sigma}{}^{(1)}(p;\ell)}
    &=\UVb{\slashed\Sigma^{(1)}(p;\ell)}
      +Q^2\frac{Md}{\DM[2]{\ell}},
    \\[6pt]
    \label{eq:UVGammaMassiveOne}
    \UVb{\widetilde{\slashed\Gamma}{}^{(1)\mu}(\ell)}
    &=\UVb{\slashed\Gamma^{(1)\mu}(\ell)}\,.
\end{align}
Both counterterms satisfy the local Ward identity \cref{eq:GammaFromSigmaIntro}, so
the marked-photon attachment rule in \cref{fig:w_id_massive} applies also to the
subtraction terms. The argument of \cref{sec:uv_lbl} therefore gives
\begin{equation*}
    \int_{\ell_1\ell_2}\UVb{\Pi^{(2)\mu\nu\rho\sigma}}=0\,.
\end{equation*}

\subsection{Renormalisation constants at one and two loops}
\label{sec:uv_constants}

The renormalisation constants depend on the fermion species, and in this subsection we restore the explicit index $i$ of \cref{eq:Zdefs}. By \cref{eq:deltaOneEqTwo}, only $\delta_{2,i}$ and $\delta_3$ are independent quantities. We integrate the 
counterterms of \cref{sec:uv_oneloop,sec:uv_twoloop} according to \cref{eq:deltaDefs} using the loop measure as in \cref{sec:notation}. We
find at one loop
\begin{align}
    \label{eq:deltaOneLoop}
    \delta_{1,i}^{(1)}=\delta_{2,i}^{(1)}
    &{}=-Q_i^2(1-\epsilon)\,e^{\epsilon\gamma_E}\Gamma(\epsilon)\Big(\frac{\mu^2}{M^2}\Big)^{\epsilon}
    \nonumber\\
    &{}=-Q_i^2\bigg[\frac1\epsilon+L_M-1
      +\epsilon\Big(\frac{L_M^2}{2}-L_M+\frac{\pi^2}{12}\Big)
    \nonumber\\
    &\hphantom{{}=-\bigg[}
      +\epsilon^2\Big(\frac{L_M^3}{6}-\frac{L_M^2}{2}+\frac{\pi^2}{12}L_M-\frac{\pi^2}{12}-\frac{\zeta_3}{3}\Big)
      +{\cal O}(\epsilon^3)\bigg]\,,
    \\
    \label{eq:deltaThreeOneLoop}
    \delta_3^{(1)}
    &{}=-4\,\nf{2}\,\frac{1-\epsilon}{3-2\epsilon}\,e^{\epsilon\gamma_E}\Gamma(\epsilon)\Big(\frac{\mu^2}{M^2}\Big)^{\epsilon}
    \nonumber\\
    &{}=-\frac43\,\nf{2}\bigg[\frac1\epsilon+L_M-\frac13
      +\epsilon\Big(\frac{L_M^2}{2}-\frac{L_M}{3}+\frac{\pi^2}{12}-\frac29\Big)
    \nonumber\\
    &\hphantom{{}=-\frac43\bigg[}
      +\epsilon^2\Big(\frac{L_M^3}{6}-\frac{L_M^2}{6}+\Big(\frac{\pi^2}{12}-\frac29\Big)L_M
      -\frac{\pi^2}{36}-\frac{\zeta_3}{3}-\frac{4}{27}\Big)
      +{\cal O}(\epsilon^3)\bigg]\,,
\end{align}
where $L_M$ is the logarithm defined in~\cref{eq:LMdef}. We expand to $\mathcal{O}(\epsilon^2)$ because these terms are needed to match
our subtraction scheme to $\MSb$ at two loops in \cref{sec:subtraction}. 
At two loops,
\begin{align}
    \label{eq:deltaTwoLoop}
    \delta_{1,i}^{(2)}&=\delta_{2,i}^{(2)}
    {}=Q_i^4\Big[\frac{1}{2\epsilon^2}
      +\frac{1}{\epsilon}\Big(L_M-\frac14\Big)
      +\Big(L_M^2-\frac{L_M}{2}-\frac{65}{72}-\frac{29\pi^2}{324}+\frac{7}{27}\,\psi'\!\big(\tfrac13\big)\Big)\Big]
    \nonumber\\
    &\hphantom{{}=}
      +Q_i^2\nf{2}\Big[-\frac{2}{3\epsilon^2}+\frac{1}{\epsilon}\Big(\frac{17}{9}-\frac43L_M\Big)
      -\frac43L_M^2+\frac{34}{9}L_M-\frac{13}{54}+\frac{31\pi^2}{81}-\frac{20}{27}\,\psi'\!\big(\tfrac13\big)\Big]
      +{\cal O}(\epsilon)\,,
    \\
    \label{eq:deltaThreeTwoLoop}
    \delta_3^{(2)}&{}=
    \nf{4}\Big[- \frac{2}{\epsilon}  - 4L_M  - \frac{19}{3} - \frac{32 \pi^2}{27} + \frac{16}{9} \psi'\!\big(\tfrac13\big)\Big] + {\cal O}(\epsilon) \,,
\end{align}
where $\psi'$ is the trigamma function ($\psi'(1/3)\approx 10.0956$) which appears in the $\epsilon$ expansion of the two-loop tadpole with three propagators of equal mass~\cite{vanderBij:1983bw} and the $Q_i^2\nf{2}$ terms
are computed with the tensor-reduced $\Pi^{(1)}_{\rm TR}$ inserted in $\slashed\Sigma_i^{(2)}$.
By \cref{eq:Z1eqZ2} the coupling is renormalised by $\delta_3$ alone,
\begin{equation}
    \label{eq:alphaRen}
    \hat \alpha_0=Z_3^{-1}\,\hat \alpha
    =\hat \alpha\Big[1-\hat\alpha\,\delta_3^{(1)}
      +\hat\alpha^2\Big(\big(\delta_3^{(1)}\big)^2-\delta_3^{(2)}\Big)+{\cal O}\big(\hat\alpha^3\big)\Big],
\end{equation}
and the relation between our $M$-dependent scheme and $\MSb$ is
fixed by the common bare coupling, $Z_3^{-1}\hat \alpha=Z_{3,\MSb}^{-1}\,\hat \alpha_{\MSb}(\mu)$, with
$Z_{3,\MSb}=1-\frac43\nf{2}\,\hat\alpha_{\MSb}/\epsilon-2\,\nf{4}\,\hat\alpha_{\MSb}^2/\epsilon+{\cal O}(\hat\alpha^3)$~\cite{Kallen:1955fb,DeRafael:1974iv}.
Solving order by order, we have
\begin{equation} \label{eq:MSbarConversion}
    \begin{aligned}
    \hat\alpha
    =\hat\alpha_{\MSb}(\mu)\bigg[1&+\Big(\delta_3^{(1)}+\frac{4\nf{2}}{3\epsilon}\Big)\hat\alpha_{\MSb}(\mu)
    \\
    &+\bigg(\Big(\delta_3^{(1)}+\frac{4\nf{2}}{3\epsilon}\Big)^2+\delta_3^{(2)}+\frac{2\nf{4}}{\epsilon}\bigg)\hat\alpha_{\MSb}^2(\mu)
    +{\cal O}\big(\hat\alpha^3\big)\bigg],
    \end{aligned}
\end{equation}
whose coefficients are finite by \cref{eq:deltaThreeOneLoop,eq:deltaThreeTwoLoop}. 

\def\qsection{05_collinear}\section{\Bdry{} counterterms}
\label{sec:factorisation}
\label{sec:limits_and_obstacles}
Local counterterms which vanish upon integration and restore the integrand-level
factorisation of two-loop amplitudes were first introduced in~\citere{Anastasiou:2020sdt},
for the two-loop amplitudes of off-shell multi-photon production in $e^+e^-$ annihilation,
and subsequently extended to the two-loop QCD corrections to electroweak production in quark
annihilation~\cite{Anastasiou:2022eym} and gluon fusion~\cite{Anastasiou:2024xvk}, and to
photoproduction~\cite{Anastasiou:2025cvy,Anastasiou:2026jta}. The loop-polarisation
counterterm of \cref{sec:looppol} follows~\citeres{Anastasiou:2022eym,Anastasiou:2026kpm},
and the transient counterterm of \cref{sec:transient} the one
of~\citeres{Anastasiou:2025cvy,Anastasiou:2026jta}.
The tensor-reduction treatment of the fermion self-energy in \cref{sec:selfenergies} is
the one of~\citeres{Anastasiou:2020sdt,Anastasiou:2022eym}, while the triple-collinear
counterterm of \cref{sec:NFCperp} and the $\chi$-modified propagators of \cref{sec:brokenWI},
required for arbitrary numbers of external fermions and photons, are new to this work.
Here we collect all of them in a uniform notation, with the UV subtraction of each
counterterm included in its definition.

In \cref{sec:strategy} we saw that the collinear factorisation of Feynman-gauge
integrands rests on two ingredients: the longitudinal polarisation acquired by internal
photons in collinear limits, and the tree-level Ward identities which propagate this
polarisation across diagrams. Both are exact properties of the \emph{integrated}
amplitude, but beyond tree level they are in general not realised locally. We now come
to the obstacles which prevent the integrands from
factorising in the infrared limits of \cref{sec:strategy}.
They can be organised as follows:
\begin{enumerate}[label=(\roman*)]
    \item \emph{loop polarisations associated with virtual photons}: when the emission vertex adjacent to an
    external fermion receives loop corrections, the collinearly emitted photon fails to
    become longitudinally polarised at integrand level (\cref{sec:looppol});
    \item \emph{transient singularities associated with external photons}: collinear limits associated with external
    photons are spurious in amputated amplitudes,\footnote{The only source of collinear divergences associated with external photon fields are the LSZ residues. See~\cref{eq:LSZ} and~\cref{sec:polematch}.} but the local vanishing of the corresponding integrands is
    spoiled by loop corrections to the splitting vertex (\cref{sec:transient});
    \item \emph{power-like singularities}: fermion and photon self-energy
    corrections come with doubled propagators, which spuriously raise the degree of divergence of soft/collinear singularities to power-like (\cref{sec:selfenergies});
    \item \emph{non-scalar double-collinear limits}: in double-collinear limits (\ie triple-collinear
    configurations where two photons become simultaneously collinear to the same external (anti-)fermion)
    the Ward-identity cancellation chains leave behind a Dirac structure next to the external spinor (\cref{sec:NFCperp});
    \item \emph{broken Ward-identity chains}: in two-loop amplitudes involving an external fermion pair the factorisation of certain collinear limits is obstructed by the one-loop correction on the fermion line along which the tree-level Ward-identity cancellation chain runs (\cref{sec:brokenWI}). 
\end{enumerate}
\begin{figure}[t!]
    \centering
    \begin{tabular}{cccc}
    \fermionCounterterm[0] &
    \photonCounterterm[0] &
    \BubbleCT &
    \bornCTleg
    \\[12pt]
    ${\delta\slashed{\Gamma}}{}^{\,\mu}_{\mathrm{LP}}$: \eqref{eq:loopPol_ct_1}, \eqref{eq:looppolUV} &
    ${\delta\slashed{\Gamma}}{}^{\,\mu}_{T}$: \eqref{eq:transient_ct_1}, \eqref{eq:transientUV} &
    ${\delta\slashed{\Sigma}}$: \eqref{eq:CTdeltaSigma}, \eqref{eq:deltaSigmaUV} &
    {$\delta\mathcal{C}^\perp_i$: \eqref{eq:deltaCiperp}}\\[8pt]
    \end{tabular}
    \caption{The \bdry{} counterterms required for the local factorisation of QED
    amplitudes up to two loops. }
    \label{fig:counterterms_collected}
\end{figure}
Each of the following subsections isolates one of these obstacles on the smallest
diagram which exhibits it and derives the corresponding counterterm. The counterterms that remove these obstacles can themselves introduce spurious soft singularities, which we subtract in \cref{sec:spusoft}. In \cref{sec:gluing_ct} we show that the $\chi$-modified propagators can be recast as vertex counterterms. The vertex, self-energy and external-leg counterterms constructed in this section are collected in \cref{fig:counterterms_collected}; the $\chi$-modified propagators of \cref{sec:brokenWI} are not shown there. They share three defining properties:
\begin{itemize}
    \item they vanish upon integration, so that the integral value of the amplitude is unchanged;
    \item they restore the tree-level-like collinear behaviour locally;
    \item they are UV convergent.
\end{itemize}
The last property is enforced by including in the definition of every \bdry{} counterterm the
subtraction of its own UV limit. Concretely, for each bare counterterm $\delta X_b$ we
define
\begin{equation}\label{eq:UVfinite_boundary_def}
    {\delta X} \equiv \delta X_b- \UV\!\left[\delta X_b\right],
\end{equation}
where, following the additive conventions of \cref{sec:uv}, $\UV[\delta X_b]$
denotes the local UV counterterm of $\delta X_b$, regulated in the IR by an auxiliary mass $M$. As we will verify case by case, the UV counterterms $\UV[\delta X_b]$
integrate to zero on their own, so the UV-finite counterterms ${\delta X}$
still vanish upon integration. Moreover, they are constructed so as not to modify the
leading behaviour of $\delta X_b$ in the IR limits it is designed to cure. The introduction of these additional \bdry{} counterterms could require subtraction of the overall UV divergences of two-loop diagrams with $\delta X$ insertions as shown in \cref{sec:appUVBoundaryInsertions}.

All the vertex and self-energy objects of this section, the one-loop subgraphs as well as the \bdry{} counterterms built from them, are
of one-loop order. To lighten the notation we omit their loop-order label $(1)$ here and in
the rest of the paper, writing \eg $\delta\slashed\Gamma^\mu_{\mathrm{LP}}$ for the one-loop
loop-polarisation counterterm and $\delta\slashed\Sigma_b$ for the bare self-energy
counterterm.

\subsection{Loop polarisations in single-collinear limits}
\label{sec:looppol}

We return to the fermion collinear limits of \cref{sec:strategy}, where we saw in
\cref{eq:long_pol_tree} that a photon emitted collinearly from an external fermion
becomes longitudinally polarised at tree level, and ask what happens when the emission
vertex is corrected by a loop.
To this end we consider the general structure
\begin{equation}\label{eq:fermion_collinear}
    \bar{u}(p) \,(-iQ \slashed{\Gamma}^\mu(p,k))\, \frac{-i(\slashed{p}-\slashed{k})}{(p-k)^2} \; H(p-k,-k,\dots),
\end{equation}
where $\slashed{\Gamma}^\mu$ denotes the loop-corrected emission vertex and
$H$ collects the remainder of the diagram, see \cref{fig:fermion_collinear}. As explained in \cref{sec:strategy}, the longitudinal polarisation of the
emitted photon persists also at loop level, once the integral over the loop momenta in the emission vertex $\slashed{\Gamma}^\mu$ is accounted for.
However, when the integrand of the vertex correction is written using naive Feynman rules (in Feynman gauge for instance) this property is not realised locally at one loop.
As stated above, we solve this by performing a local modification $\delta\slashed{\Gamma}^\mu$ of the amplitude integrand which removes the loop polarisation without changing the value of the amplitude itself.
We can formulate this counterterm as an additional (non-local) Feynman rule of the form
\begin{equation}\label{eq:loop_pol_ct}
    \bar{u}(p) (-iQ \,\delta\slashed{\Gamma}_{\mathrm{LP}}^\mu(p,k))  = \fermionCounterterm\,.
\end{equation}
The conditions stated at the beginning of this section are not the only constraints on $\delta\slashed{\Gamma}_{\mathrm{LP}}^\mu$: we further ask that it should not introduce denominators linear in the loop momenta (\eg $1/p\cdot k$) and that it should not change the leading behaviour of the inner $\ell \parallel p$ limit of the original diagram
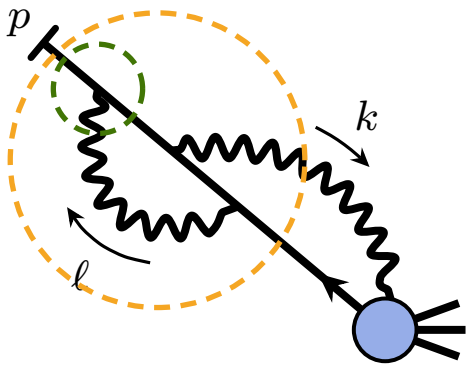
\begin{equation}\label{eq:nesting_example}
    \collinearNestingExample\,,
\end{equation}
which already factorises correctly and is free of loop polarisations since its emission vertex (small circle in green above) has no loop corrections.
So, with higher loop orders in mind, a general constraint one has to impose on the counterterms $\delta\slashed{\Gamma}^{\mu}$ is that they should be subleading in any of the inner-photon collinear limits. An all-orders solution which satisfies these constraints is not yet known, nor has its existence been proven. However, in this paper we restrict our attention to (up to) two-loop amplitudes which can contain at most a one-loop correction to the vertex $\slashed{\Gamma}^\mu$.\footnote{Two-loop corrections to the vertex do appear, but the emitted photon can never carry a loop momentum, so it cannot develop any IR singularity in the loop integration.}
Therefore we will only need to find a suitable expression for $\delta\slashed{\Gamma}_{\mathrm{LP}}^\mu$ and leave higher orders to future studies.
The only type of diagram we will have to consider is therefore the one of \cref{eq:nesting_example}:\footnote{Here we focus on diagrams with an external fermion, but all the results in this section hold for the charge-conjugated diagrams with an external on-shell antifermion.}
\begin{equation}\label{eq:fullTriangle}
    \oneLoopPolDiag \;=
    \bar{u}(p) (-iQ \slashed{\Gamma}^\mu(p,k;\ell)) \frac{-i(\slashed{p}-\slashed{k})}{(p-k)^2}  ,
\end{equation}
where $k$ carries the loop momentum of a larger graph and the one-loop vertex correction reads
\begin{equation}\label{eq:gamma_1}
    \slashed{\Gamma}^\mu(p,k;\ell) =
    i\,(-iQ\gamma^\alpha)
    \frac{-i(\slashed{p}-\slashed{\ell})}{(p-\ell)^2}
    \gamma^\mu
    \frac{-i(\slashed{p}-\slashed{\ell}-\slashed{k})}{(p-\ell-k)^2}
    (-iQ\gamma^\beta)
    \left( \frac{-ig_{\alpha \beta}}{\ell^2} \right) .
\end{equation}
Following~\citeres{Anastasiou:2022eym,Anastasiou:2026kpm}, a solution for the one-loop bare counterterm which satisfies the constraints defined above is the following (see \citere{Anastasiou:2026kpm} for a derivation of a similar formula):
\begin{equation}\label{eq:loopPol_ct_1_bare}
    \delta\slashed{\Gamma}_{b,\mathrm{LP}}^\mu(p,k;\ell) \equiv -Q^2 (2-d)\frac{\slashed{\vref}}{2 p \cdot \vref}\left[ \frac{(p-2\ell-k)^\mu}{\ell^2 (p-\ell-k)^2} - \frac{(2p-2\ell-k)^\mu }{(p-\ell)^2 (p-\ell-k)^2} \right].
\end{equation}
Both terms in the square brackets are finite in the inner collinear limit $\ell \parallel p$ and integrate to zero individually.\footnote{This can be seen by symmetrising the first under the shift $\ell \to p-\ell-k$ and the second under the shift $\ell \to 2p-\ell-k$.}
The bare counterterm of \cref{eq:loopPol_ct_1_bare} is
logarithmically UV divergent at the integrand level in the large-$\ell$ limit.
Following \cref{eq:UVfinite_boundary_def}, we subtract its UV approximation
\begin{equation}\label{eq:looppolUV}
    \begin{aligned}
    \UV\!\left[\delta\slashed\Gamma^\mu_{b,\mathrm{LP}}(p,k;\ell)\right] = -Q^{2} (2-d) \frac{\slashed{\vref}}{2 p \cdot \vref} \left[ \frac{4(p \cdot \ell) \ell^{\mu}}{(\ell^{2} - M^{2})^{3}} - \frac{p^{\mu}}{(\ell^{2} - M^{2})^{2}} \right] ,
\end{aligned}
\end{equation}
which itself integrates to zero.
The total loop-polarisation counterterm of \cref{eq:loop_pol_ct} is therefore defined as
\begin{equation}\label{eq:loopPol_ct_1}
    \delta\slashed{\Gamma}^{\mu}_{\mathrm{LP}} = \delta\slashed{\Gamma}^{\mu}_{b,\mathrm{LP}} - \UV\!\left[\delta\slashed\Gamma^\mu_{b,\mathrm{LP}}\right].
\end{equation}
With the addition of the \bdry{} counterterm we now have the desired property
\begin{equation}
    \bar{u}(p) \left( \slashed{\Gamma}^\mu(p,k;\ell) - \UV\!\left[\slashed{\Gamma}^\mu(\ell)\right] + \delta \slashed{\Gamma}_{\mathrm{LP}}^\mu(p,k;\ell)\right) \frac{-i(\slashed{p}-\slashed{k})}{(p-k)^2} \propto  k^\mu \, ,
\end{equation}
in the limit where $k$ becomes parallel to $p$ and $\ell$ remains hard.
We represent this graphically as:
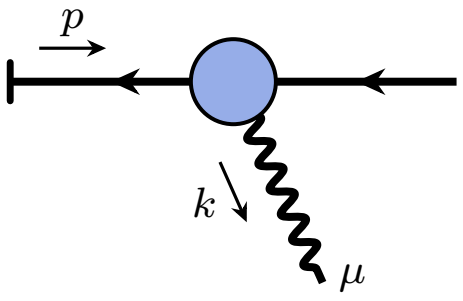
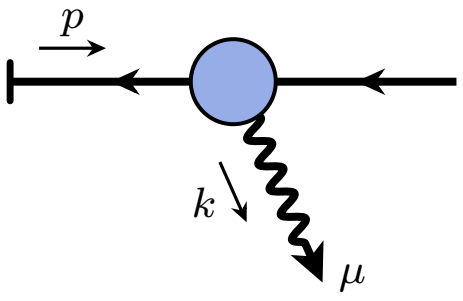
\begin{equation}
    \lim_{k\parallel p}
    \fermionSplittingPolarisedLHS
    =
    \fermionSplittingPolarised \,,
\end{equation}
where now the blue blob contains the local counterterm as well.

\subsection{Transient singularities from external photons}
\label{sec:transient}

We turn to the second obstacle, which arises when the collinear parton is an
external photon rather than a fermion. By power counting, the integrand is logarithmically singular in this limit. However, this singularity is spurious and disappears once the loop-corrected vertex at which the external photon attaches is integrated over its loop momentum, and only this artefact of the integrand has to be removed. 
The corresponding diagram, shown in~\cref{fig:photon_collinear}, reads
\begin{equation}  \label{eq:photon_collinear}
    \epsilon_\mu(p)
    \frac{i\slashed{k}}{k^2}
    (-iQ \slashed{\Gamma}^\mu(-k,-p))
    \frac{-i(\slashed{p}-\slashed{k})}{(p-k)^2}
    \, H(p-k,-k,\dots),
\end{equation}
where we have made explicit the two fermion propagators and the three-point subgraph $\slashed{\Gamma}^\mu$ (this is the same object as above with the photon and fermion momenta swapped in the arguments and reversed in sign), while $H$ collects the remainder of the diagram.

We already discussed the case of a tree-vertex, where \cref{eq:photon_collinear_tree} shows that the numerator vanishes in this type of limit and the integrand is regular. As explained in \cref{sec:strategy}, this remains true for higher-order corrections to $\slashed{\Gamma}^\mu$ only after 
integration over their loop momenta, not locally, and it therefore has to be enforced by a counterterm:
\begin{equation}
        \epsilon_\mu(p)
    (-iQ \delta\slashed{\Gamma}_{T}^\mu(-k,-p))
    =
    \photonCounterterm\,.
\end{equation}
As for the case of loop polarisations, when introducing such a counterterm, one has to be careful not to spoil the behaviour of the inner loop in other collinear limits due to diagrams such as
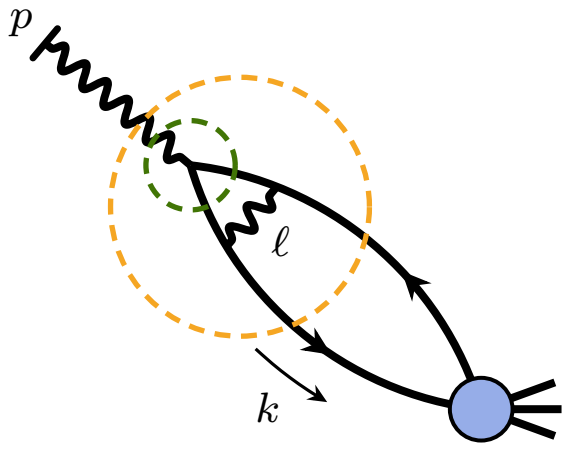
\begin{equation}\label{eq:nesting_example_photon}
    \collinearNestingExamplePhoton\,,
\end{equation}
where the non-singular behaviour of the inner (small circle in green above) collinear splitting should not be spoiled when adding a counterterm to cure the $k \parallel p$ limit.
Here too we are only interested in the one-loop counterterm and will not deal with higher-loop corrections to the vertex.
Therefore, the only relevant diagram for our purposes is
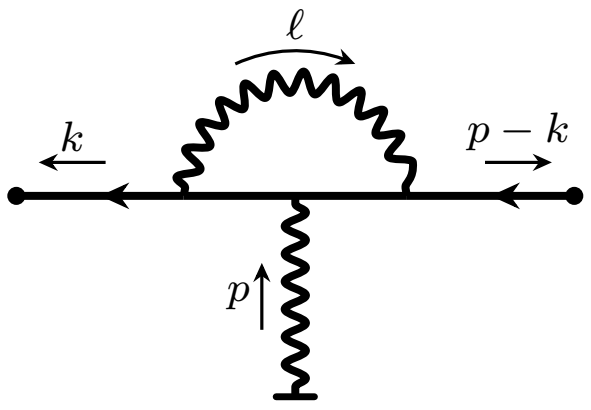
\begin{equation}\label{eq:transient_diagram}
    \oneLoopTransientDiag \;=
    \epsilon_\mu(p) \frac{i\slashed{k}}{k^2} (-iQ \slashed{\Gamma}^\mu(-k,-p;\ell)) \frac{-i(\slashed{p}-\slashed{k})}{(p-k)^2}  \,.
\end{equation}
As for the loop polarisation case, $k$ is a loop momentum and $\slashed{\Gamma}^\mu$ is defined by \cref{eq:gamma_1}. We define the corresponding bare \bdry{} counterterm as
\begin{equation}\label{eq:transient_ct_1}
    \delta\slashed{\Gamma}_{b,T}^\mu(-k,-p;\ell) = -Q^2(2-d)\left[ \frac{\slashed\vref_1}{2p\cdot \vref_1}T^\mu(0)- \frac{\slashed\vref_2}{2p\cdot \vref_2}T^\mu(p)\right] ,
\end{equation}
with
\begin{equation}
    T^\mu(q) = \frac{q^\mu-k^\mu-2\ell^\mu}{\ell^2 (q-k-\ell)^2}.
\end{equation}
For $\eta_1 = \eta_2 = \eta$, the above counterterm corresponds to the one in refs.~\cite{Anastasiou:2025cvy,Anastasiou:2026jta} and because of the denominator symmetry $\ell \to q-k-\ell$ each $T^\mu$ term in the above counterterm integrates to zero on its own. Its UV-finite version follows from \cref{eq:UVfinite_boundary_def},
\begin{equation}
    \delta\slashed{\Gamma}^{\mu}_{T} = \delta\slashed{\Gamma}^{\mu}_{b,T} - \UV\!\left[\delta\slashed\Gamma^\mu_{b,T}\right],
\end{equation}
with
\begin{align}\label{eq:transientUV}
     \UV\!\left[\delta\slashed\Gamma^\mu_{b,T}(-k,-p;\ell)\right] &= -Q^2(2-d)\left[ \frac{\slashed\vref_1}{2p\cdot \vref_1}\UV[T^\mu(0)]- \frac{\slashed\vref_2}{2p\cdot \vref_2}\UV[T^\mu(p)]\right] ,
\end{align}
and 
\begin{equation}
    \UV[T^\mu(q)] = \frac{q^\mu-k^\mu-2\ell^\mu}{\DM[1]{\ell}\,\DM[1]{(\ell+k)}} - \frac{4 \ell^\mu \, \ell \cdot q}{\DM[3]{\ell}}.
\end{equation}
Upon contraction with the external polarisation vector $\epsilon^\mu$, both terms above integrate to zero independently.  
Furthermore, one can check that the UV counterterm of the bare diagram \cref{eq:transient_diagram} $\UV[\slashed{\Gamma}^\mu]$ and the one of the transient counterterm $\UV[\delta\slashed{\Gamma}_{b,T}^\mu]$ cancel each other in the $k \parallel p$ limit, leaving behind no spurious transient singularity:
\begin{equation}
   \epsilon_\mu \,\slashed{k} \,\left(\UV[\slashed{\Gamma}^\mu] + \UV[\delta\slashed{\Gamma}_{b,T}^\mu] \right)\, (\slashed{p}-\slashed{k}) \xrightarrow{k \to x_k p} 0.
\end{equation}

\paragraph{Choice of $\eta_1$ and $\eta_2$.}
In the definition of $\delta\slashed{\Gamma}_{T}^\mu$ any choice of reference vectors $\vref_i$ with $p \cdot \vref_i \neq 0$ is allowed. We use this freedom to prevent the counterterm from introducing new spurious singularities in nested limits. In particular, suppose that a photon of momentum $\ell^\prime$ attaches between the counterterm insertion and
the left end $p_1$ of the fermion line, so that $k = -(p_1 + \ell^\prime)$. When $\ell^\prime$ becomes soft or collinear to $p_1$, the leg $k$ becomes light-like and
proportional to $p_1$, and the $T^\mu(0)$ term of \cref{eq:transient_ct_1} develops a collinear singularity for $\ell \parallel p_1$
which is absent in the original diagram. With $\vref_1 = p_1$, the adjacent propagator times this bubble gives
\begin{align}
    \slashed{k}\,\slashed\vref_1 = -(\slashed p_1 + \slashed \ell^\prime)\, \slashed p_1
    = - \slashed \ell^\prime \slashed p_1\,,
\end{align}
which vanishes in precisely these configurations of $\ell^\prime$, so the spurious
singularity does not arise. The $T^\mu(p)$ term requires no such suppression as it remains off shell in this limit. The same argument applies
to the second bubble with $\vref_2 = p_2$ when the leg $p-k$ goes on-shell. 
As a consequence we use the following choice of reference vectors $\eta_i$ for transient counterterms which sit on an open fermion line:
\begin{itemize}
    \item $\vref_1 = p_1$, with $p_1$ the momentum of the external (anti-)fermion at the end of the line that the leg $k$ points to; 
    \item $\vref_2 = p_2$, with $p_2$ the momentum of the external (anti-)fermion at the end of the line that the leg $p-k$ points to. 
\end{itemize}
On a closed fermion loop there is no external fermion and no risk of spurious singularities of this type, so a single generic $\vref$ is kept, $\vref_1 = \vref_2 = \vref $.

\subsection{Fermionic self-energy correction}
\label{sec:selfenergies}

We come to the fermionic self-energy corrections, which need to be modified to remove their doubled propagators: whereas the genuine three-point vertex
corrections have collinear singularities that scale only
logarithmically, the presence of repeated propagators at either side of the self-energy corrections introduces power-like singularities. In principle the leading-power term in the expansion (the power-like divergent one) carries no loop polarisations and appropriately factorises or vanishes. However the logarithmic remainder does not, and if left untouched it breaks local infrared factorisation. Diagrams such as
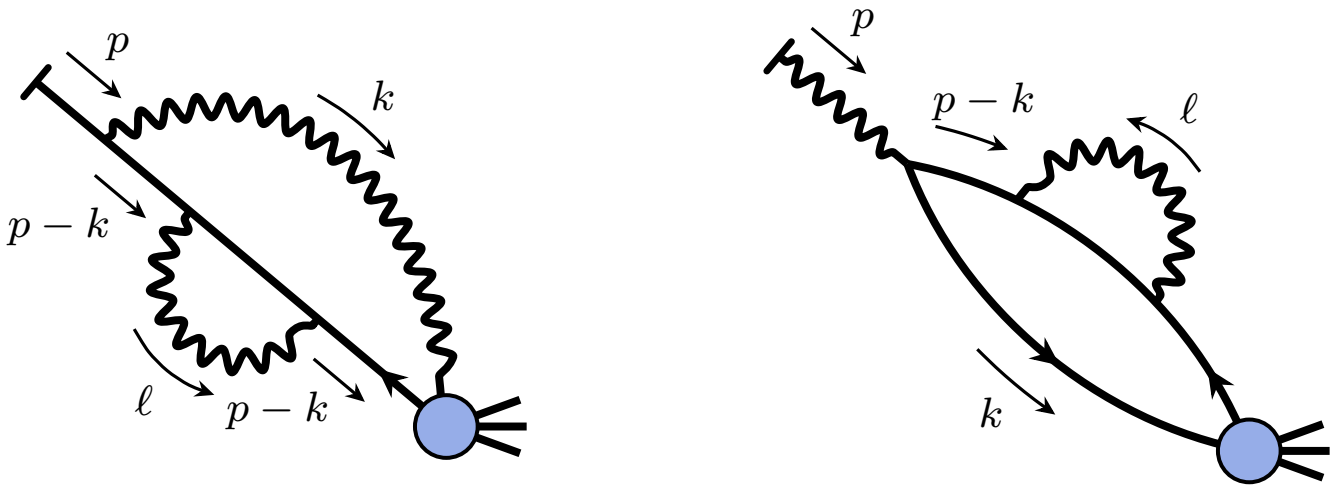
\begin{equation}
    \bubbleExtFermionLoop \qquad\qquad
    \BubbleTransient
\end{equation}
require special treatment due to the singularity in the $k \parallel p$ limit. The fermionic self-energy correction reads:
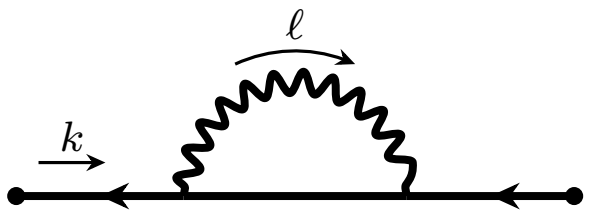
\begin{equation}\label{eq:bubble_example}
    \ExplicitBubble = \frac{-i\slashed k}{k^2}\,\big({-i}\slashed \Sigma(k;\ell)\big)\, \frac{-i\slashed k}{k^2},
\end{equation}
where
\begin{align}
    \slashed \Sigma(k;\ell)=-(-iQ\gamma^\alpha) \frac{-i(\slashed k-\slashed \ell )}{(k-\ell)^2}(-iQ\gamma^\beta)\left(\frac{-ig_{\alpha\beta}}{\ell^2}\right)\,.
\end{align}
A symmetrisation under $\ell \to k - \ell$ reveals that upon integration $\slashed \Sigma$ is equivalent to
\begin{equation}
    \slashed\Sigma_{\rm TR} = -Q^2\frac{2-d}{2} \frac{\slashed{k}}{\ell^2 (k-\ell)^2},
\end{equation}
whose $\slashed{k}$ numerator eliminates the doubled propagator of \cref{eq:bubble_example}. The subscript TR stands for tensor-reduced. We therefore replace everywhere in our amplitude integrands $\slashed \Sigma \to \slashed\Sigma_{\rm TR}$, but write this as the original propagator correction plus a counterterm
\begin{equation}
    \delta\slashed \Sigma_{b}(k;\ell)
    =Q^2(2-d)\frac{\frac{\slashed k}{2}-\slashed \ell}{(k-\ell)^2\ell^2}\,, \label{eq:CTdeltaSigma}
\end{equation}
which vanishes upon integration over the loop momentum $\ell$ and such that $\slashed\Sigma_{\rm TR} = \slashed \Sigma + \delta \slashed \Sigma_{b}$.
Its UV-finite version, \cref{eq:UVfinite_boundary_def}, is
\begin{equation}
    \BubbleCT=\frac{-i\slashed k}{k^2}\,\big({-i}\delta\slashed\Sigma(k;\ell)\big)\,\frac{-i\slashed k}{k^2}\,,
    \qquad
    \delta\slashed{\Sigma}  = \delta\slashed{\Sigma}_{b} - \UV\!\left[\delta\slashed\Sigma_{b}\right],
\end{equation}
with
\begin{equation} \label{eq:deltaSigmaUV}
    \UV\!\left[\delta \slashed{\Sigma}_{b}(k;\ell)\right] =
    Q^2(2-d) \left[ \frac{\frac{\slashed{k}}{2} - \slashed{\ell}}{(\ell^2-M^2)^2} - \frac{2 (k\cdot \ell)\slashed{\ell}}{(\ell^2-M^2)^3}\right] ,
\end{equation}
which we obtained by applying the same rules of \cref{sec:uv} to \cref{eq:CTdeltaSigma}. This way the tensor reduction and the UV approximation commute and we find that
\begin{equation}
   \UV\!\left[\slashed{\Sigma} \right]+\UV\!\left[\delta \slashed{\Sigma}_{b} \right] = -Q^2\frac{2-d}{2}\frac{\slashed k}{(\ell^2-M^2)^2}\,,
\end{equation}
which simply corresponds to the massified first-order Taylor coefficient of $\slashed\Sigma_{\rm TR}$.

\Cref{eq:deltaSigmaUV} integrates to zero so the Ward identity $Z_{1,i}=Z_{2,i}$ of \cref{eq:Z1eqZ2} remains preserved after tensor reduction when using the explicitly UV-renormalised counterterm
$\delta\slashed\Sigma$.

\subsection{Triple-collinear configuration}
\label{sec:NFCperp}

\begin{figure}[t]
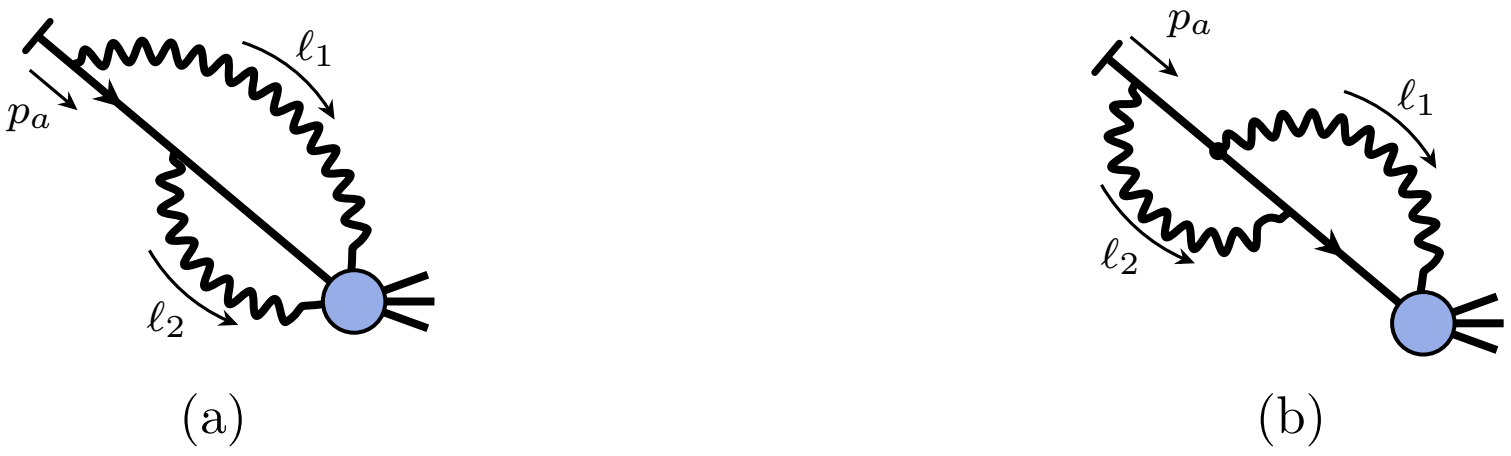

    \centering
    \begin{subfigure}[b]{0.4\textwidth}
        \centering
        \cfTripleColl
        \caption{}
        \label{fig:triplecoll_config}
    \end{subfigure}
    \begin{subfigure}[b]{0.4\textwidth}
        \centering
        \cfVertexTC
        \caption{}
        \label{fig:triplecoll_vertex}
    \end{subfigure}
    \caption{(a) The triple-collinear configuration: the loop momenta $\ell_1$ and
    $\ell_2$ become collinear to the external fermion $p_a$ at the same rate. (b) A one-loop correction (loop momentum $\ell_2$) to the vertex emitting
    $\ell_1$ on the line of the external fermion $p_a$.}
    \label{fig:triplecoll}
\end{figure}

The counterterms introduced so far guarantee that in every single-collinear limit
the integrand factorises onto a lower-order amplitude multiplied by a splitting factor
which is proportional to the identity in Dirac space. Here we consider the \emph{triple-collinear configuration}, corresponding to the \emph{double-collinear limit} with two loop momenta becoming collinear at the same rate to a single external state, see \cref{fig:triplecoll_config}.
In particular, we focus on diagrams involving one-loop vertex corrections on the line of the external fermion $p_a$, see \cref{fig:triplecoll_vertex}.
The numerator of these diagrams vanishes in this limit, but the denominator is power-like divergent so that their ratio retains a logarithmic singularity. Computing the logarithmic term of the triple-collinear configuration we find that the index carried by the photon emitted from the one-loop vertex acquires a longitudinal polarisation, which, summed over its insertion points in the rest of the amplitude, guarantees factorisation of the graph via the tree-level Ward identities. In particular, the sum of graphs in which the emitted photon attaches to a different fermion line is subleading.
The only genuinely divergent contributions therefore originate from graphs where the emitted photon attaches to the same fermion line. In this case, the Ward identities guarantee cancellation among graphs, but the remainder does not factorise in Dirac space. Instead, a Dirac structure depending on both loop momenta remains embedded in the tree-level spin chain. After performing a Sudakov decomposition of the two loop momenta, one encounters contributions of the form
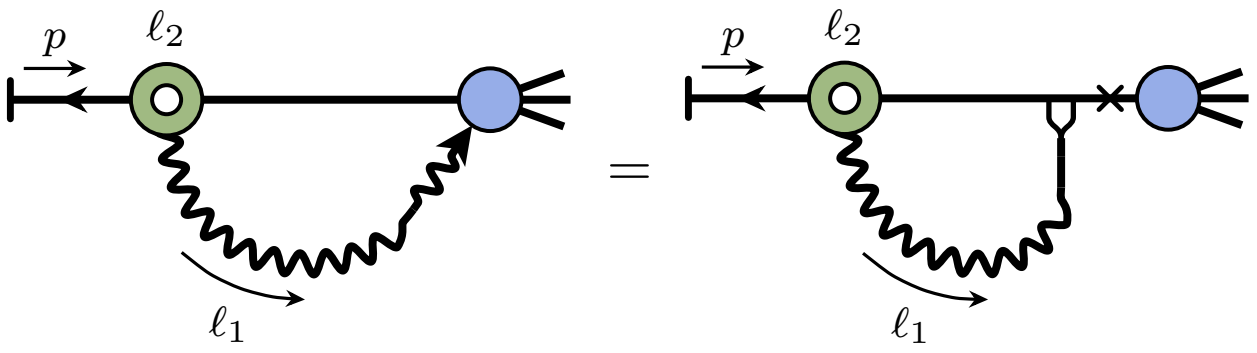
\begin{equation}
    \tcWardLHS\;=\;\tcWardRHS
    \;\supset\;\bar u(p)\,\slashed{\ell}_{1\perp} \, \slashed{\ell}_{2\perp} \dots u(\bar p)\,,
\end{equation}
where on the left the longitudinally polarised photon $\ell_1$ is summed over its
insertions in the rest of the amplitude, and on the right we used the graphical notation of \cref{sec:strategy} for pinched propagators and momentum insertions.
To isolate the non-scalar contribution, we decompose the transverse Dirac structure as
\begin{align}
    \slashed{\ell}_{1\perp} \, \slashed{\ell}_{2\perp}
    =
    \ell_{1\perp} \cdot \ell_{2\perp}
    +\frac{1}{2}
    \left[\slashed{\ell}_{1\perp},\slashed{\ell}_{2\perp}\right]\,.
\end{align}
The first term is scalar and can thus be absorbed into the factorised contribution. Consequently, the only genuinely \emph{non-factorising term} is proportional to the commutator of the two transverse loop momenta attached to the same fermion line. We find that it cancels among diagrams as a consequence of the Ward-identity cancellations along the entire fermion line, except for the term involving the transverse Dirac matrices associated with the two loop momenta adjacent to the spinor of the external leg becoming collinear. We have explicitly evaluated this leftover contribution in the triple-collinear configuration.
By replacing the denominator $x_q^{-1}=(p_i\cdot\vref)/(q\cdot\vref)$, which is linear in the loop momentum $q$, with a quadratic completion $2(p_i\cdot\vref)/(q+\vref)^2$, we find that the following counterterm exactly captures the non-factorising contribution in the limit,\footnote{A similar issue arises in the local treatment of real--virtual corrections. We acknowledge discussions and collaboration with Julia Karlen and Yao Ma on the parallel development of an analogous solution in~\citeres{Anastasiou:2026kpm,Karlen:2026}.}
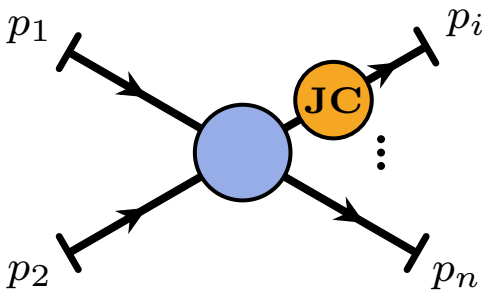
\begin{align}\label{eq:deltaCiperp}
    \delta \mathcal{C}^\perp_i&= \bornCTleg =
    \frac{Q_i^2 \,C(p_i,\vref_i,\ell_1,\ell_2)}{(\ell_2)^2(p_i-\ell_2)^2}\mathcal{A}^{(0)}_{\perp,i}(\ell_1,\ell_2) \,,
\end{align}
where
\begin{align}\label{eq:Cdefi}
    C(p,\vref,\ell_1,\ell_2)&=\frac{Q^2 (2p\cdot \vref)^2[(d-2)(x_{\ell_1}^2-x_{\ell_2}^2)-4(x_{\ell_1}-x_{\ell_2})]}{2\ell_1^2(p-\ell_1)^2(p-\ell_1-\ell_2)^2(\ell_1+\vref)^2(\ell_2+\vref)^2}\,.
\end{align}
Here, $\vref_i$ denotes the light-cone reference momentum entering the Sudakov decomposition for the collinear limit associated with $p_i$. Here $Q$ is the charge, in units of $e$, of the fermion line of momentum $p$, so that $Q=Q_i$ in \cref{eq:deltaCiperp} and $\delta\mathcal{C}^\perp_i$ is proportional to $Q_i^4$. We choose $\vref_i=\bar p_i$. In~\cref{eq:deltaCiperp},
\begin{align}
    \mathcal{A}^{(0)}_{\perp,i}(\ell_1,\ell_2)=\left.\mathcal{A}^{(0)}\right|_{ \bar u(p_i)\rightarrow \bar u(p_i) \left[\slashed{\ell}_{1\perp},\slashed{\ell}_{2\perp}\right] }\,
\end{align}
denotes the Born amplitude with the commutator of the Dirac matrices contracted with the loop momenta inserted into the spin chain immediately adjacent to the spinor of the external fermion leg $i$. We stress that the counterterm has already been constructed to be symmetric under the exchange of the two loop momenta $(\ell_1,\ell_2)$, \ie $\Sym[\delta \mathcal{C}^\perp_i]=\delta\mathcal{C}^\perp_i$. The Hermitian conjugate of this contribution corresponds to the analogous contribution in the triple-collinear configuration associated with an external antifermion.

The Dirac structure carried by $\delta\mathcal{C}^\perp_i$ does not signal a genuine
breakdown of factorisation in spin space. In the collinear limit associated with $p_i$
the transverse momenta live in the plane orthogonal to both $p_i$ and $\vref_i$, which in
four dimensions is two-dimensional; there the antisymmetric product of two transverse
Dirac matrices degenerates into a single element,
\begin{align}\label{eq:perp_commutator}
    \left[\gamma_\perp^\mu,\gamma_\perp^\nu\right]
    = 2\,\epsilon_\perp^{\mu\nu}\,\gamma_\perp^{1}\gamma_\perp^{2}\,,
    \qquad \epsilon_\perp^{12}=-\epsilon_\perp^{21}=1\,,
\end{align}
and $\tfrac{i}{2}\gamma_\perp^{1}\gamma_\perp^{2}$ is nothing but the generator of the
rotations of that plane, that is of the $SO(2)$ little group of the massless momentum
$p_i$. A massless spinor is an eigenstate of the little group. Indeed, with
$\gamma_5=i\gamma^0\gamma^1\gamma^2\gamma^3$ one may write
$\gamma_\perp^{1}\gamma_\perp^{2}
=-i\gamma_5\big(\slashed p_i\slashed\vref_i/(p_i\cdot\vref_i)-1\big)$, and using
$\bar u(p_i)\slashed p_i=0$ this collapses onto a number,
\begin{align}\label{eq:little_group_action}
    \bar u(p_i)\left[\slashed{\ell}_{1\perp},\slashed{\ell}_{2\perp}\right]
    &= 2i\lambda_i\,\epsilon_\perp\!\left(\ell_1,\ell_2\right)\bar u(p_i)\,,
    &
    \epsilon_\perp(q,r)&\equiv\epsilon_\perp^{\mu\nu}q_{\perp\mu}r_{\perp\nu}\,,
\end{align}
with $\lambda_i=\pm1$ fixed by the chirality of leg $i$. The commutator therefore
produces no new spin structure: the
triple-collinear limit does factorise onto the Born amplitude, with the little-group
phase $2i\lambda_i\epsilon_\perp(\ell_1,\ell_2)$ acting as a helicity-dependent
scalar prefactor.

What is left is a purely local obstruction.
\Cref{eq:little_group_action} is a statement about the four-dimensional transverse plane
and about on-shell helicity eigenstates, whereas the integrand has to factorise
pointwise, before any integration or helicity projection is performed.
This is precisely the mismatch our \bdry{} counterterms are built to absorb, and it is
why $\delta\mathcal{C}^\perp_i$ can be a local modification of the integrand rather than
a change of the amplitude:
$\epsilon_\perp(\ell_1,\ell_2)$ is odd under the reflections in the transverse plane.

We find a simple algebraic way to see the vanishing of the integral of $\delta\mathcal{C}_i^\perp$ in generic dimensions: we reflect the loop momentum $\ell_{2\perp}$ about the axis defined by $\ell_{1\perp}$,
\begin{align}\label{eq:reflection}
    (\ell_{2\perp})^\mu \rightarrow \frac{2 \ell_{1\perp}\cdot \ell_{2\perp}}{(\ell_{1\perp})^2}(\ell_{1\perp})^\mu-(\ell_{2\perp})^\mu\,.
\end{align}
The transformation above leaves all the propagators unchanged since their only dependence on the perpendicular components of the loop momenta is through $(\ell_{2\perp})^2$ and $\ell_{1\perp}\cdot \ell_{2\perp}$ which one can check are invariant under~\cref{eq:reflection}.
Moreover, the commutator $\left[\slashed{\ell}_{1\perp},\slashed{\ell}_{2\perp}\right]$ is odd under the same transformation, and the numerator of~\cref{eq:Cdefi} only depends on the light-cone components of the loop momenta. Since the reflection in \cref{eq:reflection} holds in a generic number of dimensions, the counterterm integrates to zero in any dimensional regularisation scheme.

Finally, three properties make $\delta\mathcal{C}^{\perp}_{i}$ a valid \bdry{}
counterterm. First, we have already shown that it integrates to zero, so
adding it does not change the value of the amplitude. Second, it is UV convergent in every UV
limit: by power counting, when either loop momentum (or both) becomes large the
integrand is convergent, so no UV subtraction is required and
the convention of \cref{eq:UVfinite_boundary_def} is trivially satisfied. Third, the
transverse commutator $[\slashed{\ell}_{1\perp},\slashed{\ell}_{2\perp}]$ vanishes at leading power in all
single-collinear limits, so the counterterm does not spoil the
factorisation established in the previous subsections: it contributes only in the
triple-collinear region, where it removes the transverse commutator term and makes
the factorisation scalar. Therefore, the amplitude in the two-loop triple-collinear configuration factorises onto
the tree-level amplitude times the scalar kernels of \cref{sec:collfact}.

We have introduced the local counterterm as a two-loop correction on external fermionic legs. We stress that no counterpart of $\delta\mathcal{C}^{\perp}_{i}$ arises when the external state is a
photon. In the corresponding triple-collinear configuration every momentum entering the
Dirac chain around the external polarisation becomes proportional to the photon momentum
$p$, so the chain collapses onto $\slashed p\,\slashed\epsilon(p)\,\slashed p$, that is
onto $p\cdot\epsilon(p)$, which vanishes for a physical on-shell photon. This is the same
suppression that makes the external-photon limits of \cref{sec:transient} spurious rather
than singular, and it is the essential difference with the fermionic case: there the
triple-collinear region is genuinely singular and the amplitude must factorise onto the
Born amplitude, so the leftover Dirac structure is an obstruction only for fermionic external states.

\subsection{Broken Ward identities and \texorpdfstring{$\chi$}{chi} propagators}
\label{sec:brokenWI}

The last obstacle appears in two-loop amplitudes
with an external fermion pair. In this subsection $p_1$ and $p_2$ denote the momenta of the two external fermions at the two ends of the same fermion line, so that $p_2$ plays the role of $\bar p_1$ of \cref{sec:NFCperp}. We consider a photon of momentum $\ell_{2}$ emitted and reabsorbed by this line, which also carries a one-loop correction. In the limit $\ell_2 \parallel p_1$ this photon becomes longitudinally polarised, as required, so the \bdry{} counterterms introduced so far don't play a role. The chain of tree-level Ward-identity cancellations of \cref{sec:ward}, which should propagate the longitudinal polarisation along the fermion line, is interrupted by the one-loop correction on that line. It is interrupted only on the end of the photon that is attached next to the loop correction. The analogous problem for sewn photons was solved in \cref{sec:strategy} by the $\chi$ propagators of \cref{eq:GYprop}, which act on both ends of the photon. Here, the same modification, applied to one end, is enough. The obstruction first appears at two loops, since at tree level and at
one loop there is no loop correction to interrupt the chain of Ward-identity cancellations. 

The first problematic set consists of the following diagrams of the two-loop
photon-production subamplitudes, in which the photon $\ell_2$ connects the $p_1$
boundary to the loop-corrected $p_2$ boundary of the fermion line, together with the
corresponding counterterm diagrams:
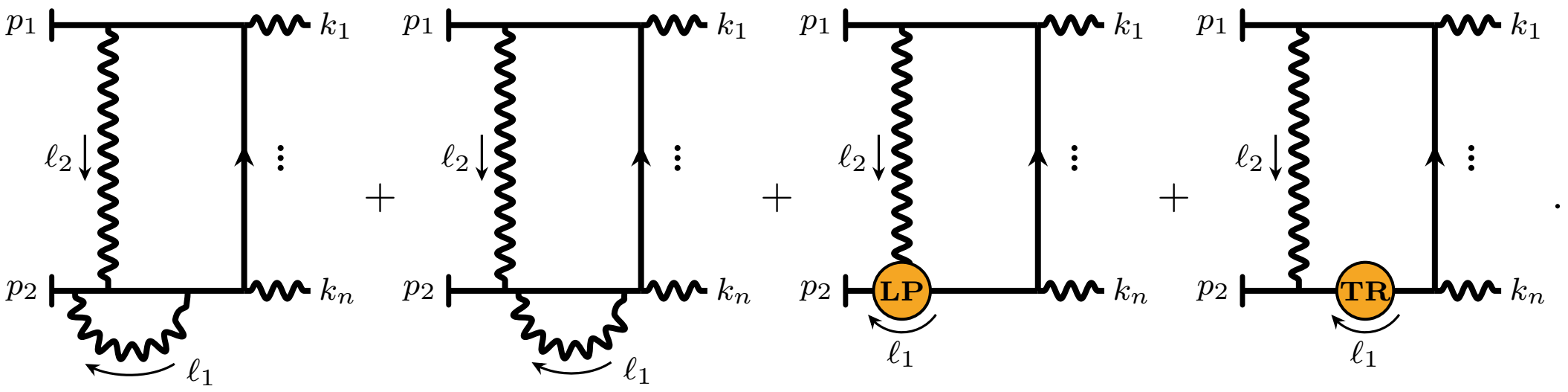
\begin{equation} \label{eq:single_set_3}
    \setThreeA
    \!+\!
    \setThreeB
    \!+\!
    \setThreeC
    \!+\!
    \setThreeD
    .
\end{equation}
Here no loop polarisations are present and the photon of momentum $\ell_2$ becomes longitudinally polarised without any counterterm, but the tree-level Ward identities are not enough to induce factorisation of the sum of these diagrams in the limit $\ell_2 \parallel p_1$.
We therefore modify the $\ell_2$ photon propagator in all diagrams as follows
\begin{equation}\label{eq:1loop_no_ward}
    \frac{-ig^{\mu\nu}}{\ell_2^2}
    \to
    \frac{-iG^{\mu\nu}(\ell_2)}{\ell_2^2}
    \equiv
    \frac{-i}{\ell_2^2}
    \left(
    g^{\mu\nu} - \frac{2\ell_2^\mu \chi^\nu}{(\ell_2+\chi)^2-\chi^2}
    \right),
\end{equation}
the index $\mu$ being the one on the $p_2$ side, so that the longitudinal polarisation of the emitted photon renders the limit of these diagrams (individually) finite.
One can check that
\begin{equation}
    \ell_{2,\nu} G^{\mu\nu}(\ell_2)  \xrightarrow{\ell_2^2\to 0} 0.\label{eq:longitudinal_vanishing_G}
\end{equation}
$G^{\mu\nu}$ is the sewing projector $P^{\chi}_{\mu\nu}$ of
\cref{eq:GYprop} restricted to a single index: since the Ward-identity chain is broken
in one direction only, it is enough to remove the longitudinal component incident from that side, and the same choice of a time-like $\chi$ introduces, as discussed in \cref{sec:strategy}, no spurious IR or UV limits.
This modification is allowed because it leaves the integrated amplitude unchanged. For the counterterm diagrams this holds because their integral over the internal loop momentum $\ell_1$, vanishes by definition. By contrast, had we used the full $P^\chi_{\mu\nu}$ instead of $G^{\mu\nu}$, the additional term would have yielded a non-vanishing contribution to the amplitude.
For the first two diagrams of \cref{eq:single_set_3}, the additional terms proportional to $\ell_2^\mu \chi^\nu$ simplify, by the tree-level Ward identities, to a diagram of the form
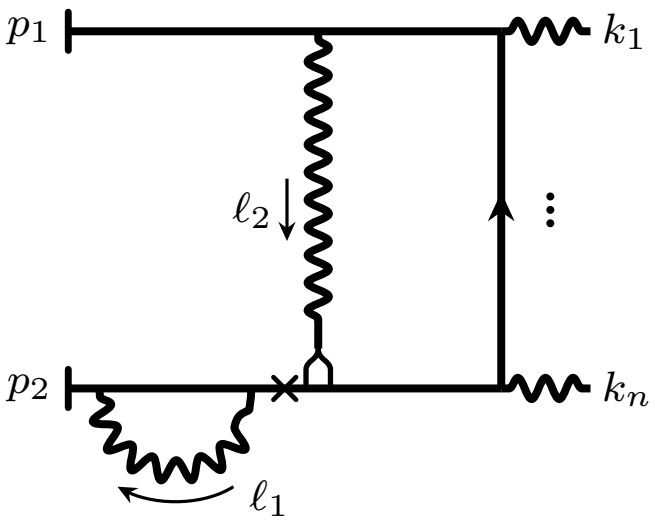
\begin{equation}
    \setThreeNonFactBare\,,
\end{equation}
which vanishes in dimensional regularisation due to the scalelessness of the $\ell_1$ integral.
With this modification the sum of the diagrams of \cref{eq:single_set_3}, drawn with
the modified $\ell_2$ propagator, is non-singular in the $\ell_2 \parallel p_1$ limit.
Exactly as for the $\chi$ propagators of \cref{sec:strategy}, this
modified propagator does not add or contribute to any UV limit in which its own
momentum becomes large: for $\ell_2 \sim \rho^{-1}$ (with $\rho \to 0$) the added term
is suppressed,
\begin{equation}
    \frac{2\ell_2^{\mu}\chi^{\nu}}{(\ell_2+\chi)^2-\chi^2} \sim \rho\,.
\end{equation}
Furthermore, this modification does not spoil the other limit of the diagrams of
\cref{eq:single_set_3}, $\ell_2 \parallel p_2$, by reintroducing loop polarisations. This follows from the property
\begin{equation} \label{eq:transparent_G}
    \ell_{2,\mu} G^{\mu\nu}(\ell_2)  \xrightarrow{\ell_2^2\to 0} \ell_{2}^{\nu},
\end{equation}
which makes it ``transparent'' to an (on-shell) longitudinal polarisation.

\paragraph[Broken Ward identities due to self-energy and transient counterterms.]{Broken Ward identities due to self-energy and transient counterterms.} The second problematic set consists of the counterterm diagrams in which a $\delta \slashed\Sigma$ or $\delta \slashed\Gamma^\mu_{T}$ insertion sits on the fermion line between the external photons, while at least one end of the photon $\ell_2$ is attached outside them, next to $p_1$ or $p_2$. For example, the following two diagrams are part of this set:
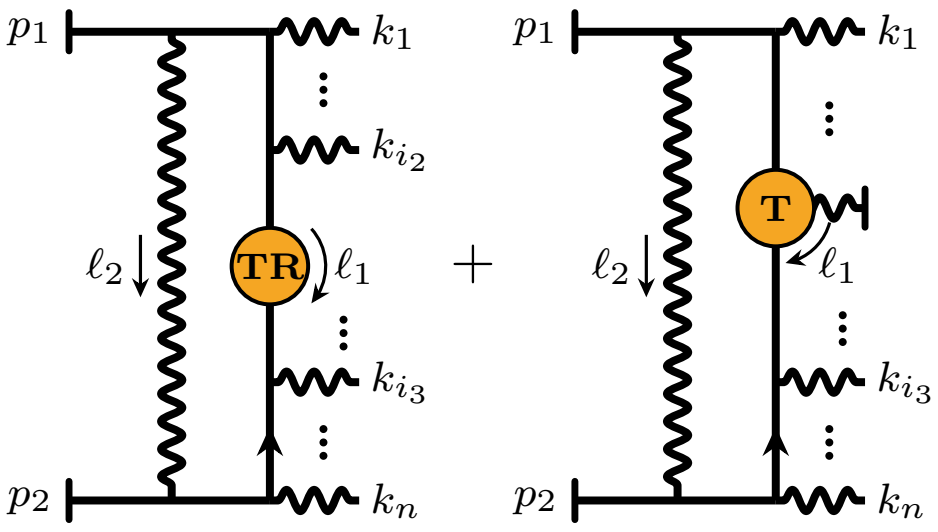
\begin{equation} \label{eq:single_set_4}
    \setFourA
    +
    \setFourB .
\end{equation}
Summing over the possible reabsorption points of the $\ell_2$ photon at fixed position
of the counterterm insertion reveals the following leftover in the chain of Ward
identity cancellations in the $\ell_2 \parallel p_1$ limit:
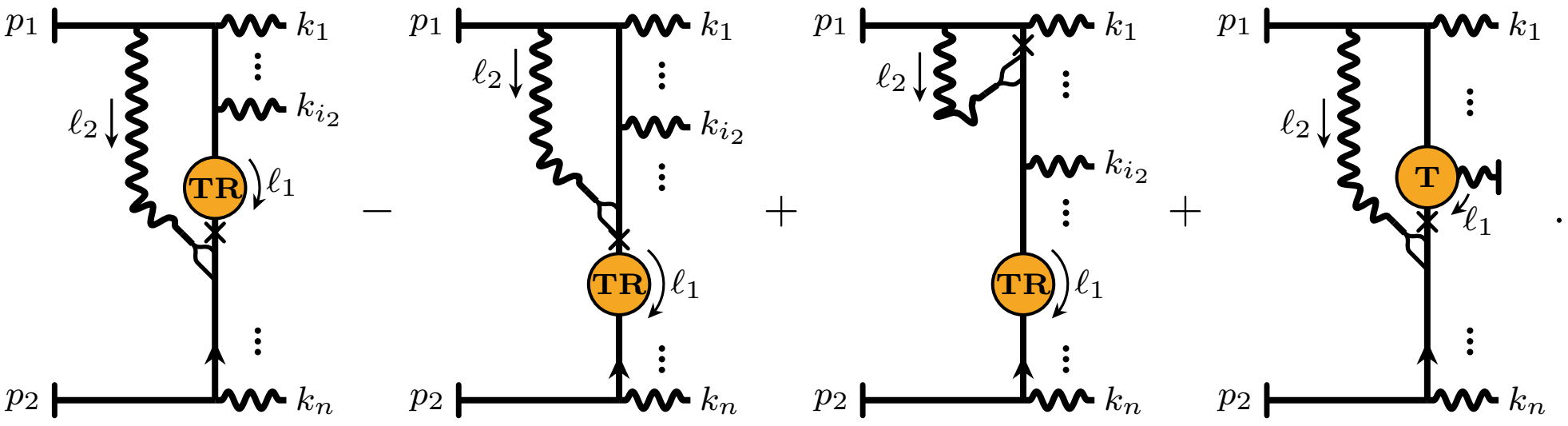
\begin{equation} \label{eq:leftover}
    \setFourFactA
    -
    \setFourFactC
    +
    \setFourFactD
    +
    \setFourFactB .
\end{equation}
The relative signs are those of \cref{eq:ward_tree}: the second diagram has the photon pinched on the other side of the counterterm insertion. Thus, the chain of cancellations is broken in the $\ell_2 \parallel p_{1}$ and $\ell_2 \parallel p_{2}$ limits.
We cure this by replacing the $\ell_2$ propagator in these diagrams with a $\chi$-modified propagator. If only one end of the
$\ell_2$ photon is attached outside the external photons, we modify the propagator as in \cref{eq:1loop_no_ward},
with the $\mu$ index at the end of $\ell_2$ that is attached between the external photons.
If both ends are, the projection acts on both the indices, which gives the sewing projector $P^{\chi}_{\mu\nu}$ of \cref{eq:GYprop}.
 In two of the leftover diagrams of \cref{eq:leftover} the counterterm sits outside the $\ell_2$ loop: since every fermion self-energy correction is tensor-reduced, $\delta\slashed\Sigma$ appears even where the external-photon collinear limits are non-singular.

\subsection{Spurious soft singularities} \label{sec:spusoft}

The \bdry{} counterterms introduced above cure collinear singularities, but the diagrams in which they are inserted can in turn develop a soft singularity. 
Consider a two-loop counterterm diagram $\diag$, with boundary counterterm insertions of loop momentum $\ell_1$ and the other photon of momentum $\ell_2$, attached to an external fermion $a$ at one end and $b$ at the other. As discussed above, in these diagrams the photon of momentum $\ell_2$ will always carry the modified propagator $P^{\chi}_{\mu \nu}$. In the soft limit $\ell_2 \to 0$, the two fermion propagators next to the photon go on-shell and the counterterm diagram $\diag$ factorises as follows, 
\begin{align}
    &\diag \overset{\ell_2 \to 0}{\simeq} \mathcal S_{ab}^{(1),\chi}(\ell_2)\hat{\diag}\,,
\end{align}
with the modified one-loop soft dipole
\begin{align}\label{eq:modifiedOneLoopEik}
    &\mathcal S_{ab}^{(1),\chi}(\ell) = Q_a Q_b \frac{(2p_{a}^{\mu}) P^{\chi}_{\mu \nu}(\ell)(2p_{b}^{\nu})}{\ell^{2} (p_a-\ell)^{2}(p_b + \ell)^{2}} \, . 
\end{align}
Here, $\hat{\diag}$ is the diagram $\diag$ with the photon removed and $\ell_2 = 0$ in the leftover. 

This soft singularity of such a diagram is, however, spurious. The integral over $\ell_{1}$ of the counterterm insertion vanishes, so this diagram integrates to zero and carries no physical IR divergence. Therefore we remove it with one more boundary counterterm: the leading soft approximation of the diagram itself, given by 
\begin{align} \label{eq:soft_ct_general}
    \delta_{S} \diag = - \mathcal S_{ab}^{(1),\chi}(\ell_2)\hat{\diag}\,, 
\end{align}
where $\hat{\diag}$ is guaranteed to integrate to zero for the same reason why $\diag$ does.

We now consider two examples of this type of \bdry{} counterterm.
First, consider the diagrams $\diag_1$ and $\diag_2$ in \cref{eq:single_set_4}, where the photon with momentum $\ell_{2}$ is a $\chi$-modified propagator attached to two ends of the same fermion line with momenta $p_{1}$ and $p_2$. These diagrams are singular in the soft limit $\ell_2 \to 0$ and the corresponding counterterm(s) that removes this spurious limit is
\begin{align} \label{eq:soft_ct_one_fline}
\delta_S(\diag_1+\diag_2) = -\mathcal S_{12}^{(1),\chi}(\ell_2) \left( \setFourASoft + \setFourBSoft \right) \,. 
\end{align}
Second, we look at the case where the soft photon is attached to two different fermion lines. 
In this case the counterterm of \cref{eq:soft_ct_general} is needed for diagrams containing $\delta\slashed\Gamma^\mu_{T}$ and $\delta\slashed\Sigma$, but also for those containing $\delta\slashed\Gamma^\mu_{\mathrm{LP}}$ insertions. For example
\begin{equation}
    \softTwoLineLP{1} \;+\; \softTwoLineT{1} \;+\; \softTwoLineTR{1}\,,
\end{equation}
whose soft limit is
\begin{equation}
    \mathcal{S}^{(1),\chi}_{ab}(\ell_2)\left(\,\softTwoLineLP{0} \;+\; \softTwoLineT{0} \;+\; \softTwoLineTR{0}\,\right).
\end{equation}
In \cref{sec:gluing_ct}, we show that the $\chi$ propagators introduced so far can alternatively be recast as \bdry{} vertex counterterms.

\subsection{\texorpdfstring{$\chi$}{chi} propagators as vertex counterterms}
\label{sec:gluing_ct}

The sewing projector of \cref{sec:strategy} makes the absence of an infinite class
of spurious collinear limits manifestly local. However, expanding out the three terms of
\begin{equation}
    P^{\chi}_{\mu\nu}(q) = g_{\mu\nu} - 2\frac{q_\mu \chi_\nu + \chi_\mu q_\nu}{(q+\chi)^2 - \chi^2}
\end{equation} 
on every sewn photon line multiplies the number of terms in the
integrand. In this section we show that most of these terms algebraically cancel, leaving behind a much smaller set of integrand terms. 
The main idea is that the terms of the projector proportional to $q^{\mu(\nu)}$ are exactly those that tree-level
Ward identities propagate along a fermion line. These then cancel in the sum over
diagrams, and the leftover terms are precisely those where the cancellation chain is broken. The sewing operation described in this work does not correspond to a different gauge
choice, but should rather be interpreted as a systematic procedure to generate the additional \bdry{} counterterms
that ensure the factorisation of the amplitude integrands.
This suggests an equivalent, dual formulation of the sewing: instead of sewing
the subamplitudes with the sewing projector, we keep the Feynman-gauge photon propagators
and add a finite set of local counterterms which reproduce, at the integrand level, what is
left of the projector once the Ward-identity cancellations have been carried out. We call
these \emph{dual counterterms}, and each of them is inserted only in the specific diagram
topologies given below.
We derive the dual counterterms by taking a gauge-invariant subset of amplitudes,
expanding the sewing projectors, carrying out the Ward-identity cancellations explicitly
and identifying the terms that survive. For the sewing of the tree-level
$e^+e^-\to\gamma^*\gamma^*$ subamplitude everything cancels and no counterterm is needed. 
The one-loop subamplitude gives rise to the counterterms associated with the loop
polarisations, and the subamplitudes $e^+e^-\gamma\to\gamma^*\gamma^*$,
$e^+e^-\gamma\gamma\to\gamma^*\gamma^*,\dots$ give rise to those associated with the
transient singularities of the external photons. Further external photons produce no new
structures, but only new topologies in which the same counterterms are inserted. The
full derivation is given in appendix~\ref{sec:appGluing}. Since the dual counterterms integrate to
zero and preserve the transversality of the locally modified integrands, they can be applied
directly to all other gauge-invariant sectors of the amplitude. In particular, they provide
a practical solution to the broken Ward identities discussed in \cref{sec:brokenWI}, as an
alternative to the $\chi$-modified propagators of \cref{eq:1loop_no_ward}. This requires
one further counterterm, the last one of the list below, which does not originate from the sewing of
photons connecting different fermion lines, but is the dual of the $\chi$-modified
propagator of \cref{sec:brokenWI}.

We draw the dual counterterms as yellow blobs labelled $D_1,\dots,D_9$ and group them by their origin: $D_1$--$D_3$ come from the loop polarisations, $D_4$ and $D_5$ from the transient insertions of external photons, $D_6$--$D_8$ from the tensor reduction of the self-energy corrections, and $D_9$ from the truncated Ward-identity chain of \cref{sec:brokenWI}. The orange blobs are the \bdry{} counterterms of
\cref{sec:limits_and_obstacles}, labelled by their type (LP, T, TR). A white blob at the end of a photon line, \gluingWhiteBlobExample, restricts
the counterterm to the topologies in which that photon is attached to an external
(anti-)fermion, while a black dot at the
end of a fermion line, \gluingBlackDotExample, restricts it to the topologies in which that fermion
is not an external state. The
latter restriction applies to $D_4$, $D_6$, $D_7$ and $D_9$. A line without end-point
decoration is not restricted. On an external fermion
line, the antifermion $p_1$ is drawn on the left and the fermion $p_2$ on the right: they are the momenta of the two ends of one fermion line, denoted $\bar\imath$ and $i$ in \cref{sec:subtraction} (the momenta $\bar p_i$ and $p_i$ of \cref{sec:canonical_routings}, where line $i$ runs from the fermion $p_i$ to the antifermion $\bar p_i$). The
further counterterms $D_{10}$--$D_{12}$ appear only in the derivation of
\cref{sec:appGluing}. Each $D_i$ has a mirror image attached to the other end of the fermion line, which we call $\tilde D_i$ ($D_5$ and $D_8$ are their own mirrors); it follows from $D_i$ by the fermion$\leftrightarrow$antifermion reflection given in \cref{sec:appGluing}.

Below each diagrammatic rule we also give the expression of the counterterm $D_i$, defined with the external spinor and the propagators of its legs amputated, in terms of the building blocks of \cref{sec:limits_and_obstacles}.

All momenta are incoming: $p_1$, or $q$ when the left leg is internal, enters from the left, opposite to the fermion-number flow as in \cref{eq:fullTriangle}, and the photon momenta $\ell_i$ enter as drawn. As everywhere in this paper, the couplings of the loops are absorbed in $\hat\alpha_0$,  and $Q$ denotes the charge of the fermion line on which $D_i$ sits.

The open end of every photon carries its Lorentz index, $\nu$ for $\ell_1$, $\sigma$ for $\ell_2$ and $\mu$ for an on-shell external photon. A sewn photon whose end at $D_i$ carries the solid arrowhead, \ie is contracted there with its own momentum, contributes the factor $2\chi^\alpha/[(\ell-\chi)^2-\chi^2]$, with $\alpha$ the index of its open end: this is the $\chi$-term of the sewing projector of \cref{eq:GYprop} that survives the Ward identity. Since $\ell$ is incoming, this is the projector $P^\chi(-\ell)$, and at the other end of the same photon $\chi$ changes sign, because $P^\chi(q)=P^{-\chi}(-q)$. Each four-point counterterm is inserted once per pair of photons, since its right-hand side already contains both orderings.

\paragraph{Counterterms from loop polarisations.} These arise from the
sewing of the one-loop $e^+e^-\to\gamma^*\gamma^*$ subamplitude.
After algebraic simplifications, we obtain the following counterterms:
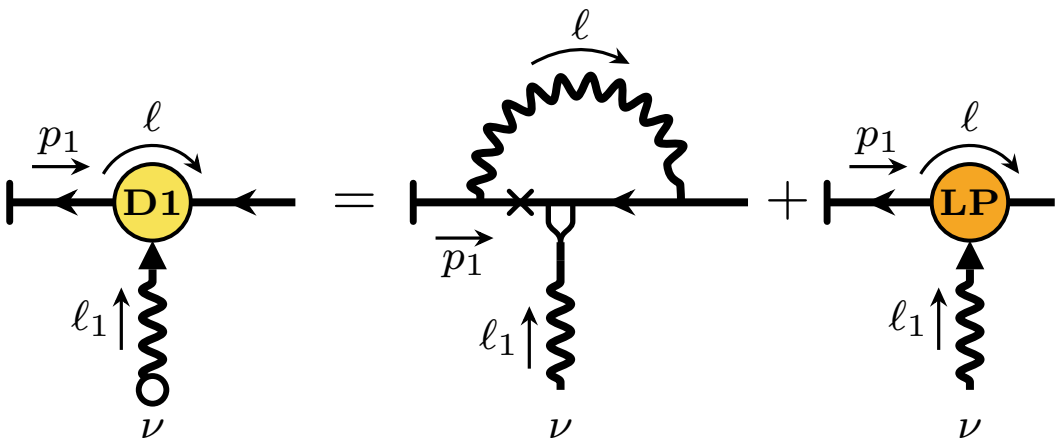
\begin{align}
    &\LHSdeltaGammaperp\;=\;\RHSdeltaGammaperpa + \RHSdeltaGammaperpb \nonumber\\
    &\qquad\;=\;\frac{2\chi^{\nu}}{(\ell_1-\chi)^2-\chi^2}iQ\Big[\slashed\Sigma(p_1;\ell)-\ell_{1,\rho}\,\delta\slashed\Gamma^\rho_{\mathrm{LP}}(p_1,-\ell_1;\ell)\Big]\,,\\
    &\LHSdeltaGammafourPT\;=\;\RHSdeltaGammafourPT
    \;=\;-iQ^2\,\frac{2\chi^{\sigma}}{(\ell_2-\chi)^2-\chi^2}\,\delta\slashed\Gamma^\nu_{\mathrm{LP}}(p_1,-\ell_1;\ell)\,,\\
    &\LHSdeltaGammaCC\;=\;\RHSdeltaGammaCCa + \RHSdeltaGammaCCb + \RHSdeltaGammaCCc \nonumber\\
    &\qquad\;=\;iQ^2\,\frac{4\chi^{\nu}\chi^{\sigma}}{[(\ell_1-\chi)^2-\chi^2][(\ell_2-\chi)^2-\chi^2]}\Big[\slashed\Sigma(p_1;\ell)-\sum_{i=1,2}\ell_{i,\rho}\,\delta\slashed\Gamma^\rho_{\mathrm{LP}}(p_1,-\ell_i;\ell)\Big]\,.
\end{align}
The three-point counterterm $D_1$ is a genuine correction to the one-loop three-point vertex which, together with the
tensor-reduced bubble insertion and $\delta\slashed\Gamma^\mu_{\mathrm{LP}}$, makes the total
vertex $\slashed\Gamma^\mu$ longitudinally oriented. The four-point rules $D_2$ and $D_3$ remove the singularities that the
three-point ones introduce in the complementary limit.

\paragraph{Counterterms from external-photon transient insertions.} From amplitudes with external photons, we obtain the following counterterms after algebraic simplifications:
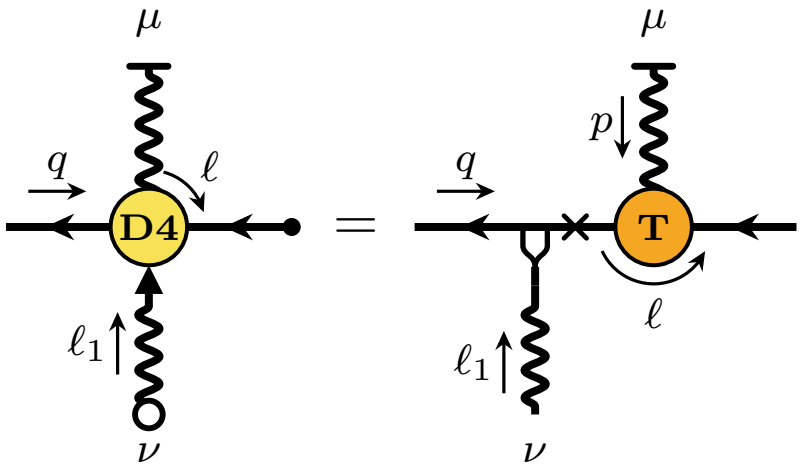
\begin{align}
    &\LHSdeltaGammaTCL\;=\;\RHSdeltaGammaTCL
    \;=\;iQ^2\,\frac{2\chi^{\nu}}{(\ell_1-\chi)^2-\chi^2}\,\delta\slashed\Gamma^\mu_{T}(q+\ell_1,-p;\ell)\,,\\
    &\LHSdeltaGammaTCC\;=\;\RHSdeltaGammaTCCa + \RHSdeltaGammaTCCb \nonumber\\
    &\qquad\;=\;iQ^3\,\frac{4\chi^{\nu}\chi^{\sigma}}{[(\ell_1-\chi)^2-\chi^2][(\ell_2-\chi)^2-\chi^2]}\sum_{i=1,2}\delta\slashed\Gamma^\mu_{T}(q+\ell_i,-p;\ell)\,.
\end{align}
Here $p$ is the momentum of the on-shell external photon of index $\mu$. The counterterms $D_4$ and $D_5$ appear once
an on-shell external photon is present, and are associated with the transient
singularities of \cref{sec:transient}. No such counterterm arises when the fermion line
is external, because there the one-loop triangle correction does not generate a transient
singularity of the external photon momentum. 

\paragraph{Counterterms from the tensor-reduction of self-energy corrections.} Because every fermionic
self-energy is tensor reduced, the bubble insertions of the two cases above can be
treated together, and the separate rules collapse into the unified set $D_{6}$--$D_{8}$:
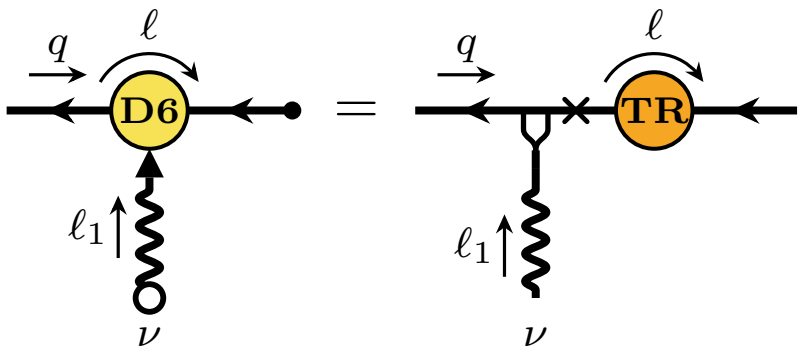
\begin{align}
    &\LHSfinaldeltaSigmaL\;=\;\RHSfinaldeltaSigmaL
    \;=\;iQ\,\frac{2\chi^{\nu}}{(\ell_1-\chi)^2-\chi^2}\,\delta\slashed\Sigma(q+\ell_1;\ell)\,,\\
    &\LHSdeltaSigmaTCCLL\;=\;\RHSdeltaSigmaTCCLL\nonumber\\
    &\qquad\;=\;-iQ^2\,\frac{4\chi^{\nu}\chi^{\sigma}}{[(\ell_1-\chi)^2-\chi^2][(\ell_2-\chi)^2-\chi^2]}\,\delta\slashed\Sigma(q+\ell_1+\ell_2;\ell)\,,\\
    &\newLHSdeltaSigmaCC\;=\;\newRHSdeltaSigmaCCa + \newRHSdeltaSigmaCCb \nonumber\\
    &\qquad\;=\;iQ^2\,\frac{4\chi^{\nu}\chi^{\sigma}}{[(\ell_1-\chi)^2-\chi^2][(\ell_2-\chi)^2-\chi^2]}\sum_{i=1,2}\delta\slashed\Sigma(q+\ell_i;\ell)\,.
\end{align}

\paragraph{Counterterms from the truncated Ward-identity chain.} One leftover of \cref{sec:brokenWI} has no counterpart in the sewing of photons connecting different fermion lines: the third diagram of \cref{eq:leftover}, where the Ward-identity chain of $\ell_2$ stops at the photon $k_1$ closest to $p_1$, because one step further $\ell_2$ would become a self-energy correction of the external leg, which is absent from the amputated amplitude. Its dual is
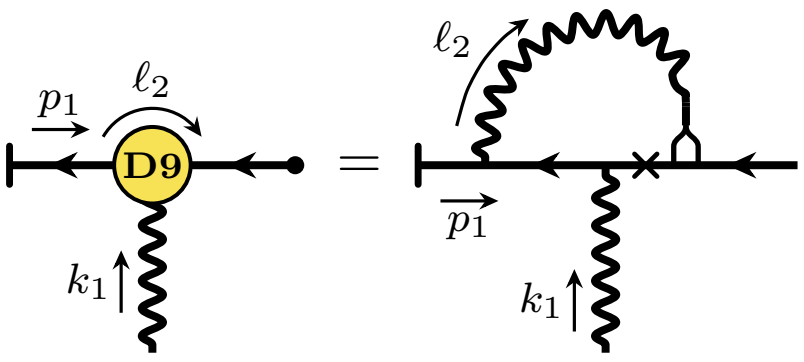
\begin{equation}\label{eq:dualBdyL}
    \LHSdeltaSigmaBdyL\;=\;\RHSdeltaSigmaBdyL
    \;=\;-2iQ^3\,\frac{\slashed\chi\,(\slashed p_1-\slashed\ell_2)\,\gamma^\nu}{\ell_2^2\,(p_1-\ell_2)^2\left[(\ell_2+\chi)^2-\chi^2\right]}\,,
\end{equation}
where $k_1$ is the photon of the fermion line adjacent to $p_1$, external or exchanged with another line, $\nu$ is its index, and the momentum $\ell_2$ is injected back into the line at its vertex. Here $\chi$ is the auxiliary vector of \cref{eq:1loop_no_ward}, with $\ell_2$ oriented as drawn and the rest of the diagram is the Feynman-gauge one. The counterterms $D_9$ and $\tilde D_9$ are inserted only in diagrams in which a TR insertion sits on the same fermion line between two of its photons, $k_i$ and $k_{i+1}$ with $1\le i\le n-1$, and they integrate to zero because the TR insertion does. 

We conclude by stressing that the counterterms identified above render the Feynman-gauge amplitude free of spurious collinear divergences associated with photons connecting different fermion lines, and, together with $D_9$ and $\tilde D_9$, of the broken Ward identities of \cref{sec:brokenWI}.

\def\qsection{06_local_factorisation}\section{Local factorisation of infrared limits}
\label{sec:localfact}
With the UV counterterms of \cref{sec:uv} and the \bdry{} counterterms of
\cref{sec:factorisation}, the integrand $\A_r$ of \cref{eq:ren_mod_amp} factorises
locally in every soft and collinear (logarithmically divergent) limit onto a lower-order integrand times a scalar
kernel. In this section we read off these kernels from the limits of $\A_r$ up to two
loops, soft before collinear and single before multiple limits
(\cref{sec:softfact,sec:collfact}); in \cref{sec:subtraction} they are assembled into a
local subtraction formula. The kernels are given as coefficients of $\hat\alpha^L$,
following \cref{eq:modCoupling,eq:alphaRen}. Here $Q_a$ is the charge of the fermion of leg $a$ in units
of $e$.

\subsection{Soft factorisation}
\label{sec:softfact}

Let a photon of momentum $\ell$ attached to the charged lines $a$ and $b$ become soft as
in \cref{eq:limit_parametrisation}. The photon propagator scales as $\rho^{-2}$, the two
adjacent fermion propagators as $\rho^{-1}$ each and the measure as
$\rho^{d-1}\mathrm{d}\rho$, so $\omega_{\rm IR}=0$: soft singularities are logarithmic.
A soft \emph{fermion} gives no divergence, because its numerator supplies the missing
power of $\rho$~\cite{Anastasiou:2018rib}. At leading power every emission off a charged
line reduces to the eikonal vertex,
\begin{equation}\label{eq:eikonal_rule}
    \bar{u}(p_a)\,(-iQ_a\gamma^\mu)\,\frac{-i(\slashed{p}_a-\slashed{\ell})}{(p_a-\ell)^2}
    \;\;\overset{\ell\to 0}{\simeq}\;\;
    -Q_a\,\frac{2 p_a^\mu}{(p_a-\ell)^2}\;\bar{u}(p_a),
\end{equation}
the dropped term $\bar u(p_a)\gamma^\mu\slashed{\ell}$ being suppressed by one power of
$\rho$. This makes soft limits much simpler than collinear ones: \cref{eq:eikonal_rule}
holds \emph{diagram by diagram}, with no Ward-identity cancellation among diagrams, and
its numerator is a scalar, so what is left is a lower-order integrand times a scalar
function of the soft momentum. What requires care is that the UV and \bdry{}
counterterms do not spoil this behaviour, and that the reduced integrand carries the
\emph{same} loop-momentum labels as the original one, which the canonical routing of
\cref{sec:canonical_routings} guarantees.

\subsubsection{One loop}

Applying \cref{eq:eikonal_rule} at both ends of the Feynman-gauge photon gives the
tree-level integrand times the scalar \emph{soft dipole}
\begin{equation}\label{eq:softdipole}
    \mathcal{S}^{(1)}_{ab}(\ell)
    \;=\; Q_a Q_b\,
    \frac{4 \, p_a\cdot p_b}
         {\ell^2\,(p_a-\ell)^2\,(p_b+\ell)^2}\,,
\end{equation}
which we draw by eikonalising the photon, shown dashed:
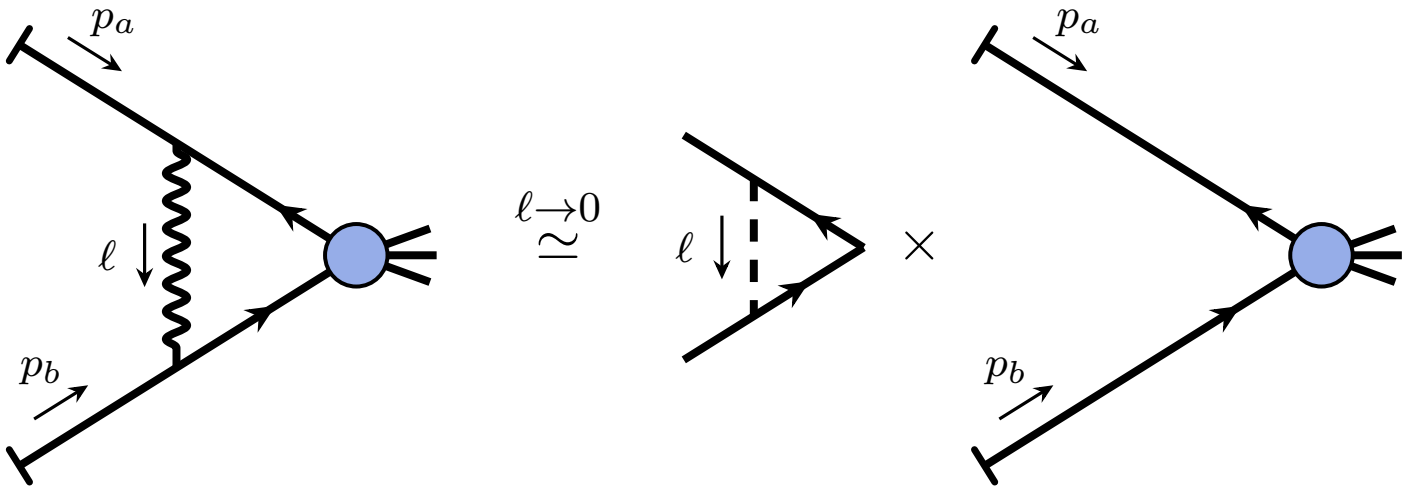
\begin{equation}\label{eq:soft_one_loop}
    \sfDipole
    \quad\overset{\ell\to0}{\simeq}\quad
    \sfCusp \;\times\; \sfAmp
    \;=\;
    \mathcal{S}^{(1)}_{ab}(\ell)\;\A^{(L-1)}_r .
\end{equation}
Here and below the blue blob is the entire lower-order amplitude evaluated at vanishing $\ell$. \Cref{eq:eikonal_rule} applies to a soft photon in an integrand of any loop order $L$, so we write the soft limits onto the lower-order integrand $\A^{(L-1)}_r$ (or $\A^{(L-2)}_r$ when two orders are removed). In the collinear limits of \cref{sec:collfact} we only need $L\le2$ and write the Born integrand $\A^{(0)}$ explicitly. Since
\cref{eq:eikonal_rule} holds diagram by diagram, summing over the diagrams in which the
photon $\ell_1$ connects $a$ and $b$ lifts \cref{eq:soft_one_loop} to the whole
integrand: $\A^{(L)}_r\simeq\mathcal{S}^{(1)}_{ab}(\ell_1)\,\A^{(L-1)}_r$ for
$\ell_1\to0$. The counterterms in $\A^{(1)}_r$ do not contribute at leading power:
the UV counterterms are regulated by the mass $M$ and are IR finite, and the \bdry{}
counterterms (here only $\delta\slashed{\Sigma}$) are subleading in their internal IR limits by construction. 

\subsubsection{Two loops}

Four logarithmically divergent soft configurations appear at two loops.

\paragraph{(i) Dipoles on different pairs of lines.} When the two soft photons connect
different pairs of lines, their eikonal factors decouple. This is immediate if the pairs
share no line. If they share one, say $(a,b)$ and $(a,c)$, the two orderings of the
attachments along $a$, labelled consistently by the canonical routing, combine through
the eikonal identity
\begin{equation}\label{eq:eikonal_identity}
    \frac{1}{(p_a-\ell)^2}\,\frac{1}{(p_a-\ell-k)^2}
    +
    \frac{1}{(p_a-k)^2}\,\frac{1}{(p_a-\ell-k)^2}
    \;\overset{\ell,k\to0}{\simeq}\;
    \frac{1}{(p_a-\ell)^2}\,\frac{1}{(p_a-k)^2}
\end{equation}
into a product of dipoles:
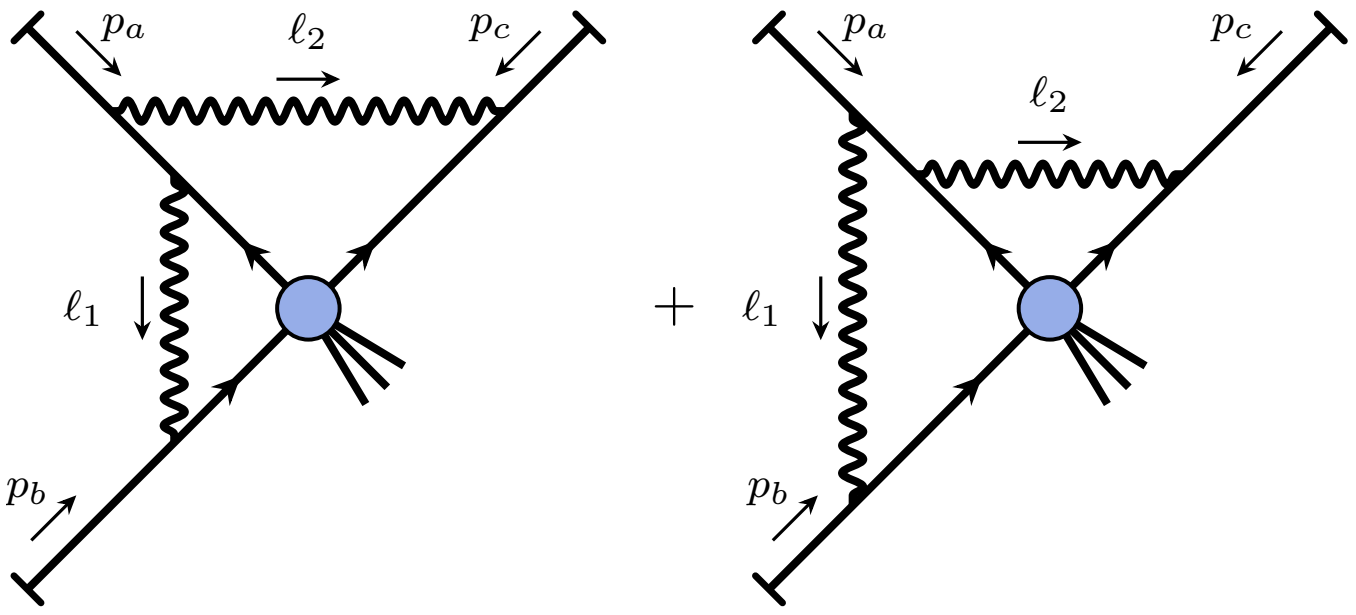
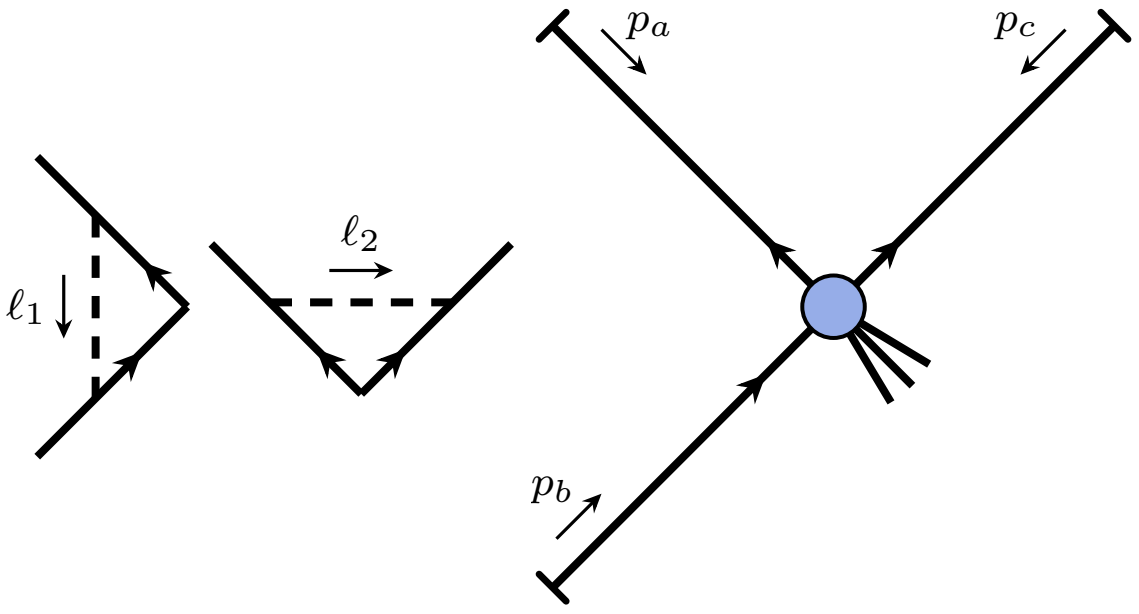
\begin{equation}\label{eq:soft_two_shared}
\begin{aligned}
    &\sfShareU \;\;+\;\; \sfShareX \\[4pt]
    &\qquad\simeq\quad
    \sfCuspSq{\ell_1}\;\sfCuspUp{\ell_2}\;\sfAmpAbc
    \;=\;
    \mathcal{S}^{(1)}_{ab}(\ell_1)\;\mathcal{S}^{(1)}_{ac}(\ell_2)\;\A^{(L-2)}_r .
\end{aligned}
\end{equation}
No symmetry factor arises, since the two photons carry different line labels. If only one
of them is soft, the other is a spectator and is reabsorbed into the reduced one-loop
integrand.

\paragraph{(ii) Iterated dipole on the same pair of lines.} When both photons connect $a$
and $b$, the ladder and the crossed ladder differ by the ordering of the emissions along
$b$, and their sum factorises again by \cref{eq:eikonal_identity}. The ordering along $a$
is symmetrised by the operator $\Sym$ of \cref{eq:symoperato}, which exchanges
$\ell_1$ and $\ell_2$ with weight $1/2!$:
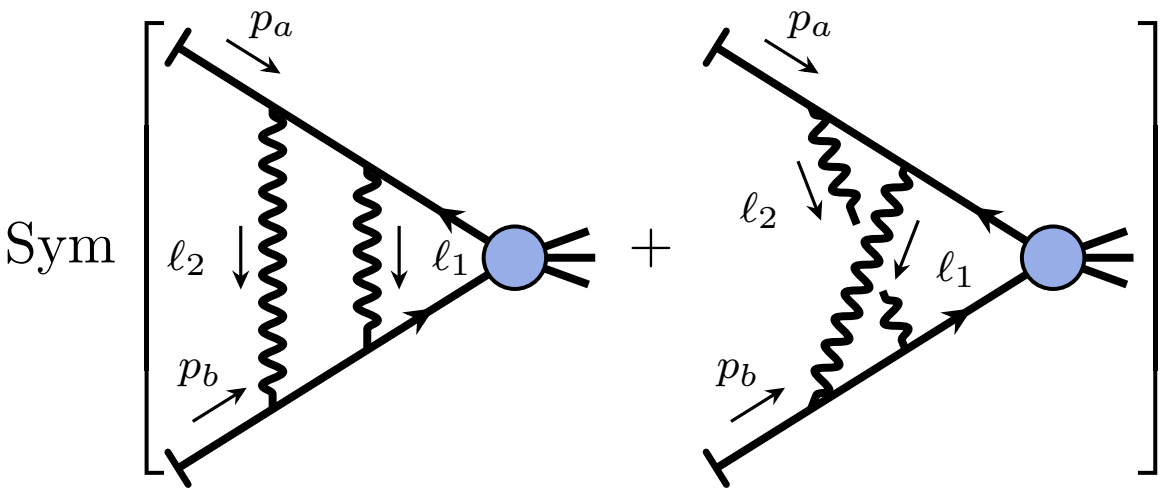
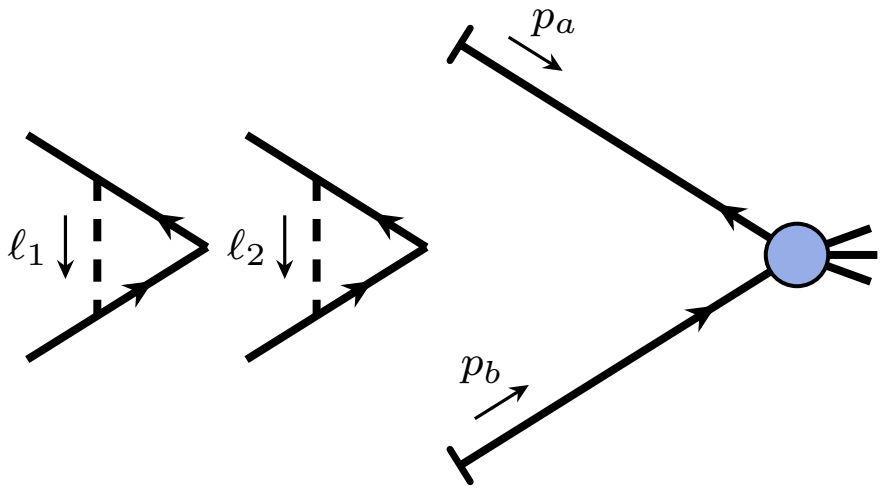
\begin{equation}\label{eq:soft_two_same}
\begin{aligned}
    &\Sym \left[\sfLadderU \;+\; \sfLadderX \right]
    \quad\simeq \\
    &\quad\quad\frac{1}{2!}\;\sfCuspL{\ell_1}\;\sfCuspL{\ell_2}\;\sfAmp
    \;=\;
    \frac{1}{2!}\,\mathcal{S}^{(1)}_{ab}(\ell_1)\,\mathcal{S}^{(1)}_{ab}(\ell_2)\,\A^{(L-2)}_r .
\end{aligned}
\end{equation}
This is the second-order term of the exponential of the one-loop dipole: abelian
exponentiation of soft photons holds \emph{at the integrand level}.

\paragraph{(iii) Radiative corrections to the dipole.} The second loop momentum may stay
hard and dress the emitting line, either at the soft vertex or on the propagator between
it and the rest of the amplitude (see the figures in the equation below). These diagrams come with the loop-polarisation
counterterm $\delta\slashed\Gamma^{\,\mu}_{\mathrm{LP}}$ of \cref{eq:loopPol_ct_1}, the
tensor-reduction counterterm $\delta\slashed\Sigma$ of \cref{eq:CTdeltaSigma} and
the UV counterterms of the vertex and self-energy corrections. At leading power they all cancel,
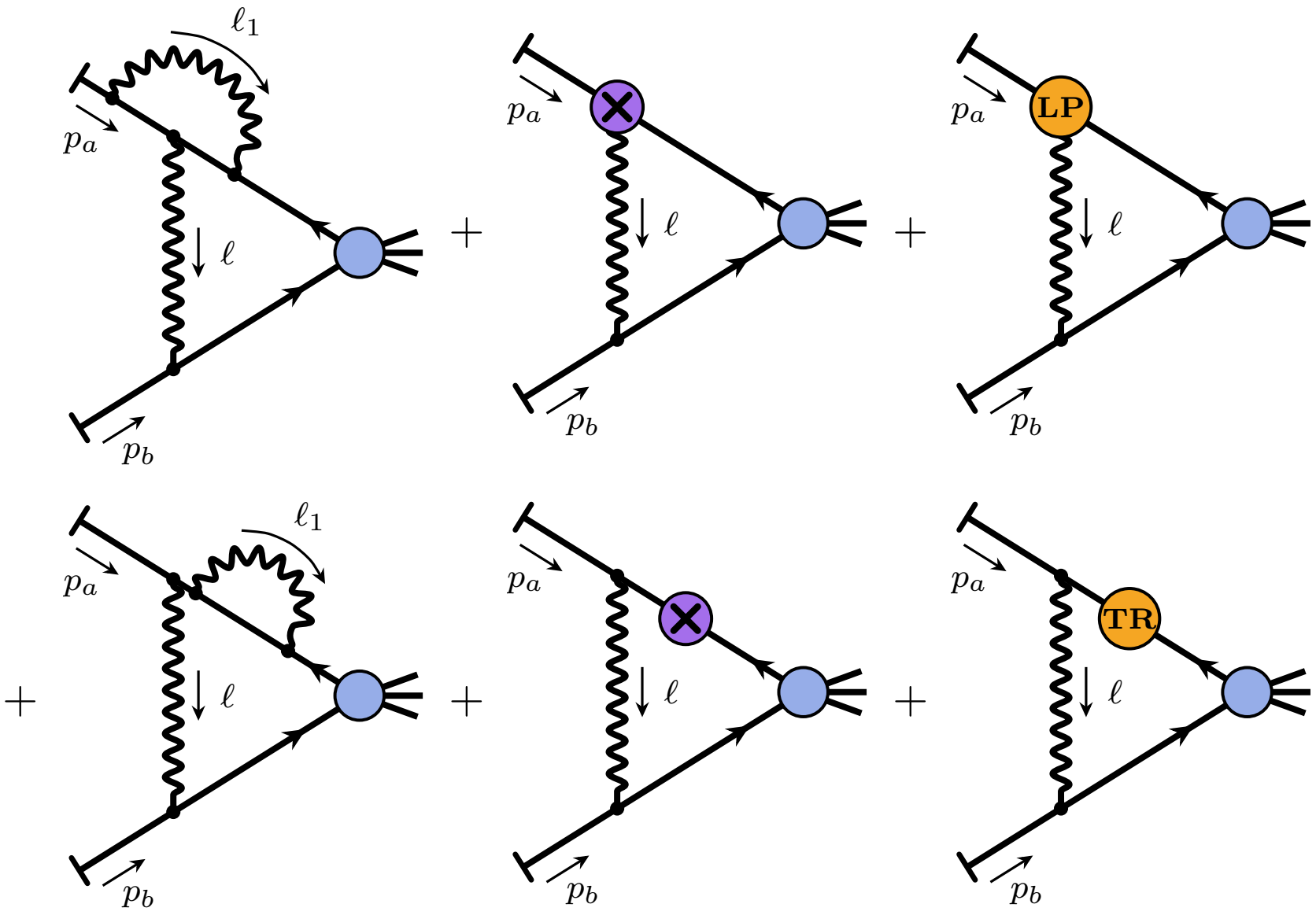
\begin{equation}\label{eq:soft_rad_cancel}
\begin{aligned}
    &\sfRadVertex \;+\; \sfRadVertexUV \;+\; \sfRadVertexLP \\[4pt]
    +\;\;&\sfRadSelf \;+\; \sfRadSelfUV \;+\; \sfRadSelfTR
    \quad\overset{\ell\to0}{\simeq}\;\;0\,.
\end{aligned}
\end{equation}
This cancellation relies on the exact form of the loop-polarisation counterterm and of the
tensor-reduced self-energy and we point out that it holds for the sum of the bare diagrams and for their UV counterparts\footnote{The UV counterparts comprise the UV counterterms of the vertex and self-energy corrections together with the UV parts of the loop-polarisation and tensor-reduction counterterms, as defined in \cref{eq:UVfinite_boundary_def}.} separately.
No new kernel is generated and the one-loop exactness of the soft function in QED holds
locally at two loops~\cite{Yennie:1961ad,Weinberg:1965nx}.

\paragraph{(iv) Renormalisation of the exchanged photon.} Finally, the soft photon may carry a fermion loop. Once the bubble is tensor reduced as in \cref{eq:PiTROne}, the insertion is
$\Pi^{(1)\mu\nu}_{\rm TR}(\ell;\ell_f)=g^{\mu\nu}\ell^2\,\Pi^{(1)}(\ell;\ell_f)$: its $\ell^2$ cancels one of the two photon propagators, so the insertion
multiplies the Feynman-gauge propagator by the scalar $\Pi^{(1)}$, and the soft limit gives
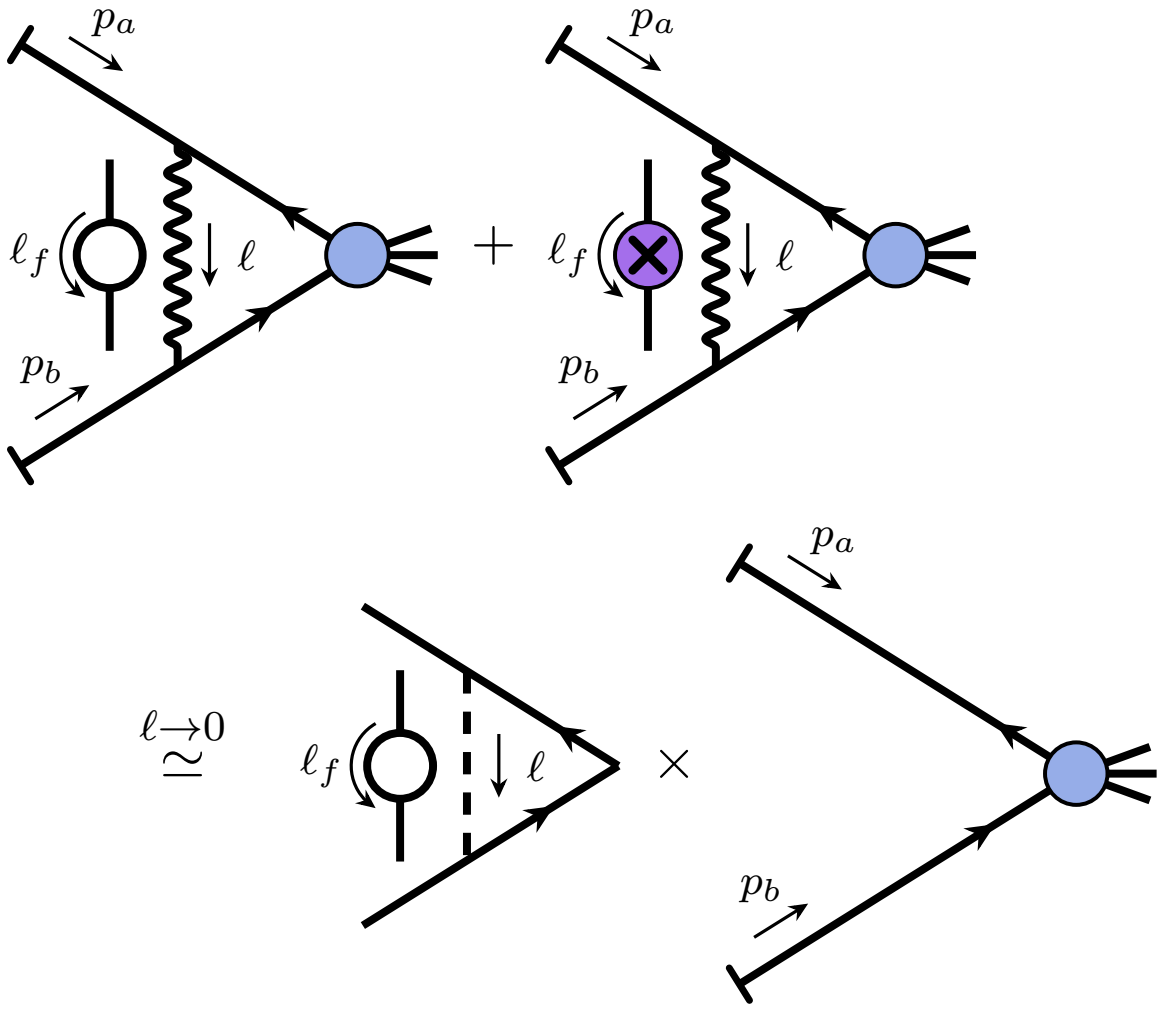
\begin{equation}\label{eq:soft_two_vacpol} 
\begin{aligned}
    &\sfVacPol \;+\; \sfVacPolUV \\[4pt]
    &\qquad\overset{\ell\to0}{\simeq}\quad
    \sfCuspVP \;\times\; \sfAmp
    \;=\;
    \mathcal{S}^{(2,f)}_{ab}(\ell,\ell_f)\;\A^{(L-2)}_r,
\end{aligned}
\end{equation}
where we defined the \emph{dressed} dipole
\begin{equation}\label{eq:softdipoleNf}
    \mathcal{S}^{(2,f)}_{ab}(\ell,\ell_f) = \Pi^{(1)}_r(\ell;\ell_f)\,\mathcal{S}^{(1)}_{ab}(\ell)\,,
\end{equation}
as the one-loop dipole $\mathcal{S}^{(1)}_{ab}$ with an insertion of the UV-finite tensor-reduced 1PI photon-propagator correction
\begin{equation}\label{eq:PiRenOne}
\begin{aligned}
    \Pi^{(1)}_r(\ell;\ell_f) &\equiv \Pi^{(1)}(\ell;\ell_f)-\UVb{\Pi^{(1)}(\ell;\ell_f)} \\
    &= -2\,\nf{2}\,\frac{d-2}{d-1}
    \left[\frac{1}{\ell_f^2\,(\ell_f-\ell)^2}-\frac{1}{(\ell_f^2-M^2)^2}\right].
\end{aligned}
\end{equation}
This is the renormalised scalar self-energy of \cref{eq:PiScalarOne,eq:UVPiScalarOne}, the
second term coming from the UV counterterm diagram. Here $\ell_f$ is the momentum of the
fermion loop, kept implicit in the arguments of the kernels, whose routing must match the
labelling of the corresponding contributions to the amplitude; summing over flavours gives
the factor $\nf{2}$ of \cref{eq:nfkdef}.

Up to two loops the soft kernels are therefore completely determined by the iterated one-loop dipole $\mathcal{S}^{(1)}_{ab}$ and its fermion-loop dressing $\mathcal{S}^{(2,f)}_{ab}$, which simply accounts for the running of the coupling inside the dipole.

\subsection{Collinear factorisation}
\label{sec:collfact}

Collinear limits are more delicate because, unlike for the soft case, the
integrand does \emph{not} factorise diagram by diagram. Only the sum over the attachments of the collinear photon along the fermion line collapses onto the lower-order integrand as a result of the tree-level Ward identities of \cref{eq:ward_tree}.
These cancellations are enforced locally by the integrand modifications of the previous section, which also ensure that only external fermions give
collinear singularities. Those of external photons are spurious, and the counterterms of
\cref{sec:transient} make their cancellation local.

\subsubsection{One loop}

A photon collinear to the external fermion $p_a$ leaves behind the tree-level splitting
factor of \cref{eq:long_pol_tree},
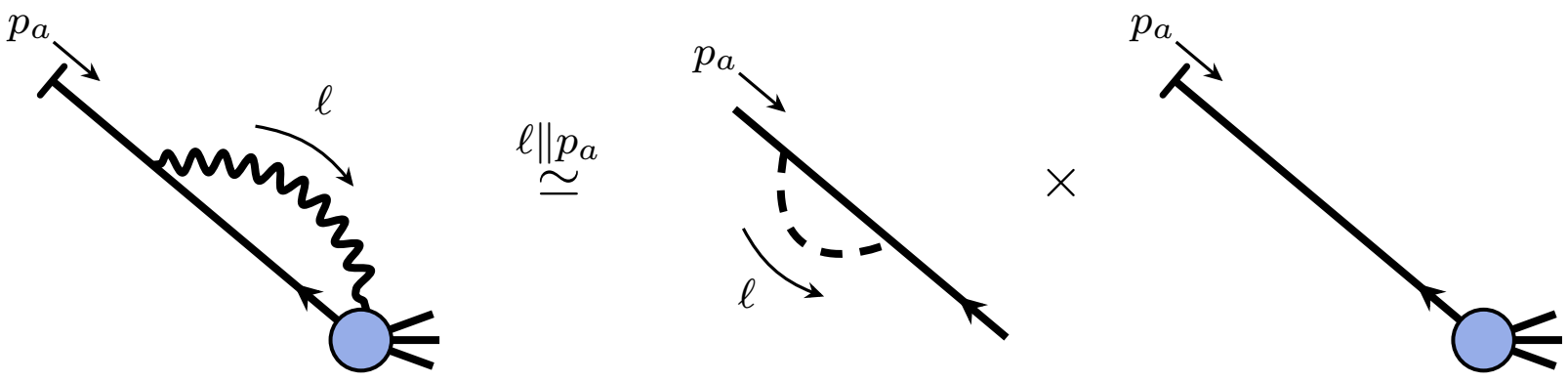
\begin{equation}\label{eq:coll_one_loop}
    \cfOneLoop
    \quad\overset{\ell\parallel p_a}{\simeq}\quad
    \cfJet{\ell} \;\times\; \cfAmp
    \;=\;
    \mathcal{C}^{(1,b)}_a(\ell)\;\A^{(0)},
\end{equation}
where the dashed line indicates the scalar bubble integral, with the \emph{bare collinear factor}
\begin{equation}\label{eq:colldipole_bare}
    \mathcal{C}^{(1,b)}_a(\ell)
    \;=\; 2\,Q_a^2\,\frac{1-1/x_\ell}{\ell^2\,(p_a-\ell)^2}\,,
    \qquad x_\ell=\frac{\ell\cdot\eta}{p_a\cdot\eta}\,.
\end{equation}
In
terms of canonical labels,
$\A^{(1)}_r\simeq\mathcal{C}^{(1,b)}_a(\ell_1)\,\A^{(0)}$ for
$\ell_1\parallel p_a$. Two features of $\mathcal{C}^{(1,b)}_a$ must be dealt with
before it can be used as a subtraction term. First, its $1/x_\ell$ term is the
soft--collinear overlap: it dominates for $\ell\to0$ at fixed direction, and at leading
power it coincides with the collinear limit of the dipole $\mathcal{S}^{(1)}_{a\bar a}$
between the two ends of the fermion line of $a$, which already subtracts it. Second, the collinear kernel is logarithmically UV divergent
($\omega_{\rm UV}=0$). So, dropping the overlap and subtracting the massified UV approximation, we define the UV-finite collinear factor
\begin{equation}\label{eq:colldipole}
    \mathcal{C}^{(1)}_a(\ell)
    \;=\; 2\,Q_a^2\left[\frac{1}{\ell^2\,(p_a-\ell)^2}-\frac{1}{(\ell^2-M^2)^2}\right],
\end{equation}
so that $\mathcal{S}^{(1)}_{a\bar a}+\mathcal{C}^{(1)}_a$ reproduces the limit.

\subsubsection{Two loops}
At two loops we need to consider four cases.

\paragraph{(i) Collinear limits on different legs, and mixed soft--collinear regions.} When the
two loop momenta become collinear to different external fermions, or one becomes
collinear and the other soft, the two limits are independent and the integrand
factorises onto $\A^{(0)}$ times the product of the one-loop kernels,
$\mathcal{C}^{(1,b)}_a\mathcal{C}^{(1,b)}_{c}$ or $\mathcal{C}^{(1,b)}_a\mathcal{S}^{(1)}_{cd}$ and no new IR factor emerges.

\paragraph{(ii) One-loop hard corrections to the collinear jet.} 
In this configuration one photon of momentum $\ell_1$ is collinear to
$p_a$ while the other momentum stays hard and corrects the collinear jet. 
The loop correction can happen either at the emission vertex or on the propagator between it and the rest of the amplitude (see equation below). As in the
soft case, each loop correction comes with its \bdry{} counterterm and with its UV counterterm. 
We collect all such diagrams in a green blob, the one-loop correction, emitting $\ell_1$, implicitly summing over all possible insertions of the photon of momentum $\ell_1$ in the hard (blue) tree-level subgraph:
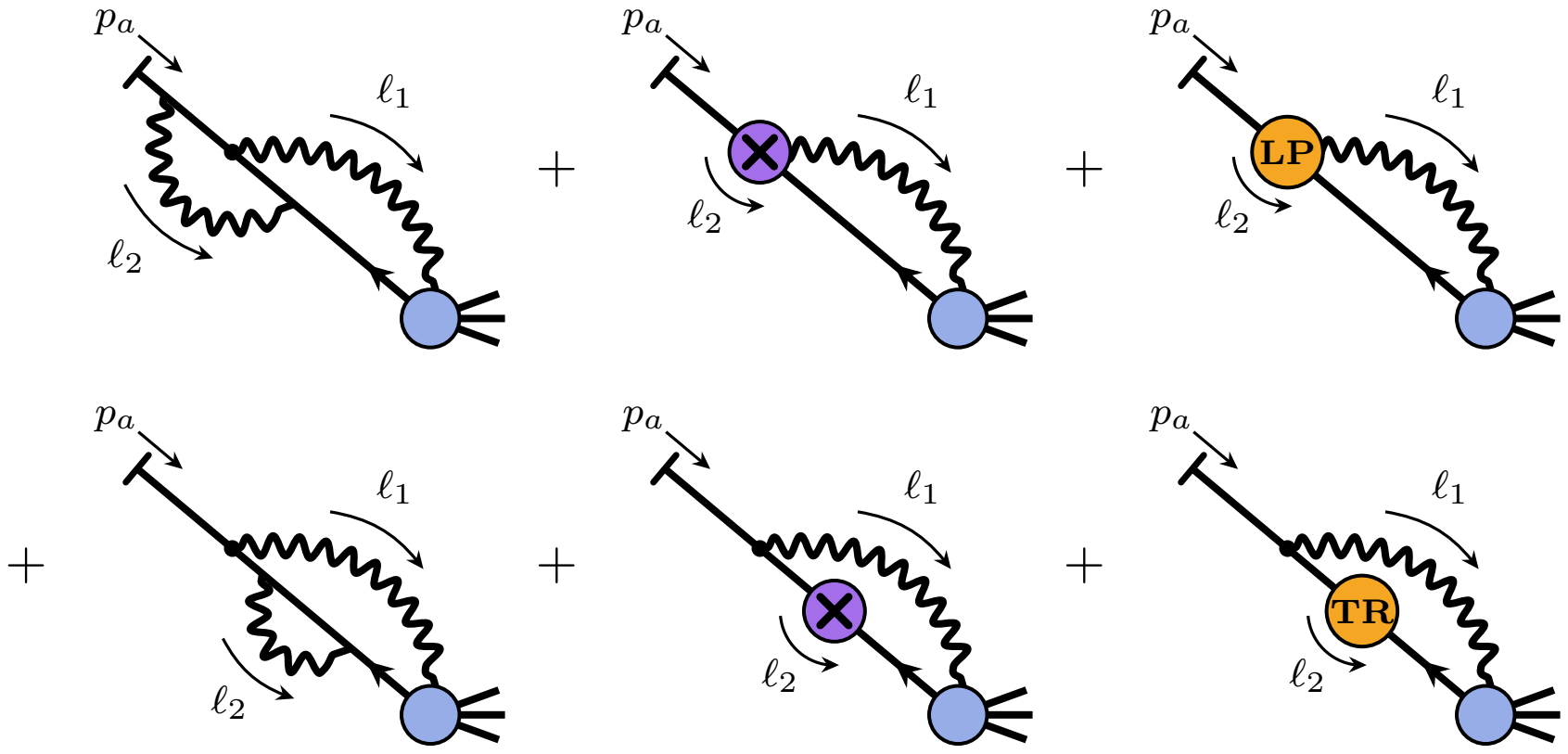
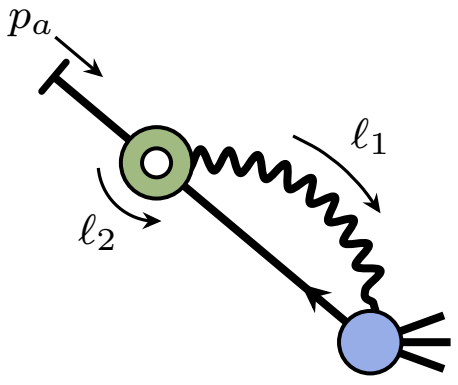
\begin{equation}\label{eq:coll_rad}
\begin{aligned}
    &\cfVertex \;+\; \cfVertexUV \;+\; \cfVertexLP \\[4pt]
    +\;\;&\cfSelf \;+\; \cfSelfUV\;+\; \cfSelfTR  \\[4pt]
    \equiv\;\;&\cfLoopCorr
    \quad\overset{\ell_1\parallel p_a}{\simeq}\quad
    \delta\mathcal{C}^{(2,sc)}_a(\ell_1,\ell_2)\;\A^{(0)} ,
\end{aligned}
\end{equation}
where we defined the two-loop single-collinear factor
\begin{equation}\label{eq:collsc}
\begin{aligned}
    \delta\mathcal{C}^{(2,sc)}_a(\ell_1,\ell_2) = -2\,Q_a^4\,(d-2)\bigg[
    &\frac{(1-x_{\ell_1})\,p_a\cdot \ell_2}{\ell_1^2\,\ell_2^2\,(p_a-\ell_1)^2\,(p_a-\ell_1-\ell_2)^2\,(p_a-\ell_2)^2} \\
    +\,&\frac{x_{\ell_1}\,p_a\cdot \ell_2}{(\ell_1^2-M^2)^2\,(\ell_2^2-M^2)^2\,((\ell_1+\ell_2)^2-M^2)}
    \bigg],
\end{aligned}
\end{equation}
whose second term is its massive UV subtraction, regular in the collinear limit.

\paragraph{(iii) Renormalisation of the collinear photon.} If the collinear photon
carries a fermion loop, the tensor-reduced insertion again multiplies the propagator by a
scalar, and the limit is dressed by the same factor $\Pi^{(1)}_r$ as the soft dipole in
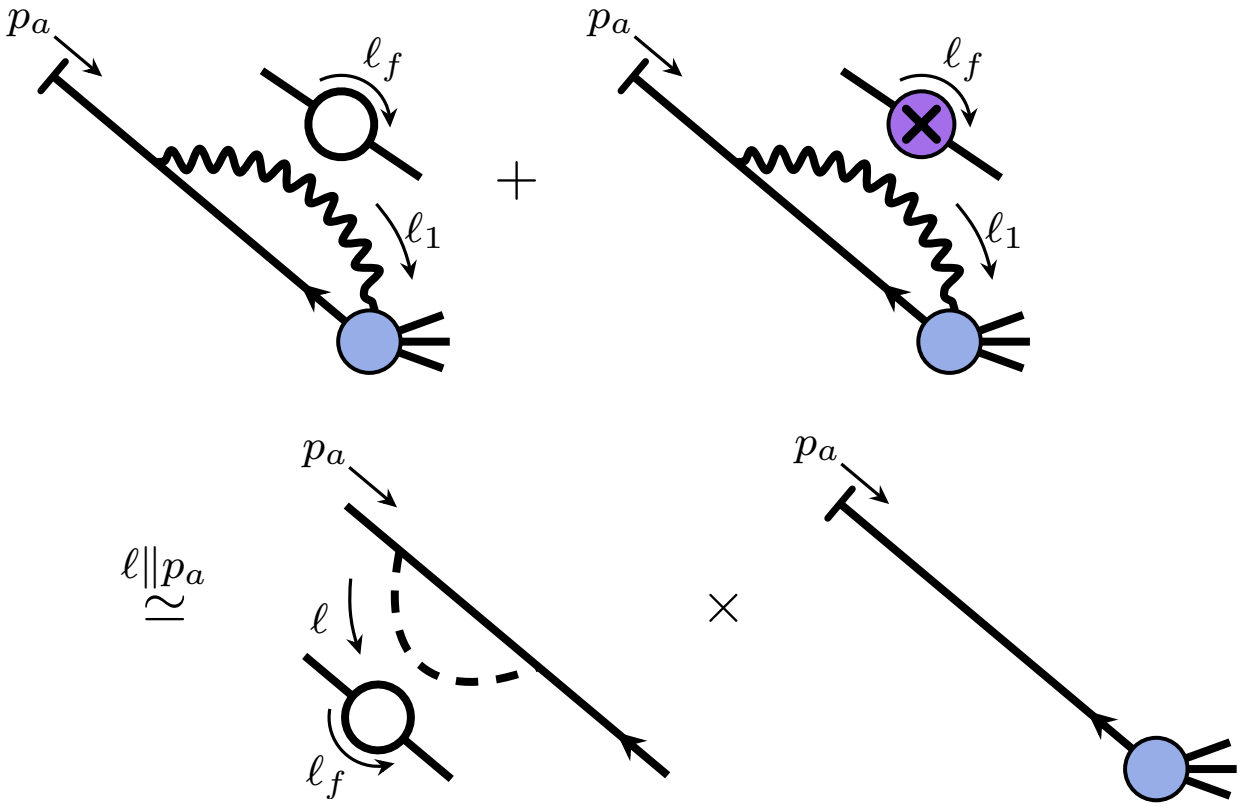
\cref{eq:softdipoleNf}, 
\begin{equation}\label{eq:coll_vacpol}
\begin{aligned}
    &\cfVacPol \;+\; \cfVacPolUV \\[4pt]
    &\qquad\overset{\ell\parallel p_a}{\simeq}\quad
    \cfJetVP{\ell} \;\times\; \cfAmp
    \;=\;
    \Pi^{(1)}_r(\ell;\ell_f)\,\mathcal{C}^{(1,b)}_a(\ell)\;\A^{(0)}.
\end{aligned}
\end{equation}
Removing the overlap, now subtracted by $\mathcal{S}^{(2,f)}_{a\bar a}$, and the UV
divergence as at one loop gives
\begin{equation}\label{eq:colldipoleNf}
    \mathcal{C}^{(2,f)}_{a}(\ell) = \Pi^{(1)}_r(\ell;\ell_f)\,\mathcal{C}^{(1)}_a(\ell)\,.
\end{equation}

\paragraph{(iv) The triple-collinear configuration.} Finally, both loop momenta may
become collinear to $p_a$. At leading power the region receives the double emission, the
one-loop corrected emission of \cref{eq:coll_rad}, and the external-leg counterterm
$\delta\mathcal{C}^\perp_a$ of \cref{eq:deltaCiperp},
\begin{equation}\label{eq:coll_double}
    \cfDouble \;+\; \cfLoopCorr
    \;+\; \cfLegCperp\,.
\end{equation}
As discussed in \cref{sec:NFCperp}, the first two terms alone do not factorise in spin space: the
Ward-identity chain leaves the transverse Dirac structure
$\bar u(p_a)[(\slashed{\ell}_1)_\perp,(\slashed{\ell}_2)_\perp]$ next to the spinor of the collinear
leg. The third term removes it, and the region factorises onto the
Born amplitude,
\begin{equation}\label{eq:coll_double_result}
    \A^{(2)}_r \;\;\overset{\ell_1,\ell_2\parallel p_a}{\simeq}\;\;
    \Sym\left[\frac{1}{2!}\,\mathcal{C}^{(1,b)}_a(\ell_1)\,\mathcal{C}^{(1,b)}_a(\ell_2)
    + \delta\mathcal{C}^{(2,sc)}_a(\ell_1,\ell_2)
    + \delta\mathcal{C}^{(2,dc)}_a(\ell_1,\ell_2)\right]\A^{(0)},
\end{equation}
with the genuine two-loop triple-collinear remainder
\begin{equation}\label{eq:colldc}
\begin{aligned}
    \delta\mathcal{C}^{(2,dc)}_a(\ell_1,\ell_2) = -Q_a^4\, &
    \frac{(2p_a\cdot \bar p_a)^2\,\big[(d-2)(x_{\ell_1}^2+x_{\ell_2}^2)-4(x_{\ell_1}+x_{\ell_2})+4\big]\,
    \ell_{1\perp}\cdot\ell_{2\perp}}{(\bar p_a+\ell_1)^2\,(\bar p_a+\ell_2)^2} \\
    \times\, & \frac{1}{\ell_1^2\,\ell_2^2\,(p_a-\ell_1)^2\,(p_a-\ell_2)^2\,(p_a-\ell_1-\ell_2)^2}\,.
\end{aligned}
\end{equation}
Here we chose $\eta=\bar p_a$, which is natural since only the fermion line of $a$
contributes; for the same reason the kernel is symmetric under
$\ell_1\leftrightarrow\ell_2$. Being proportional to $\ell_{1\perp}\cdot\ell_{2\perp}$,
it is subleading in every single-collinear limit and contributes only here; in the form
given it has no UV singularities.

The quadratic denominators $(\bar p_a+\ell_i)^2$ of \cref{eq:colldc} arise from promoting linear ones, which are not propagators of the amplitude. The linear propagators arising from naive expansion in the double-collinear limit worsen the UV power counting and lack an explicit causal Feynman prescription. The remainder~\labelcref{eq:colldc} is not the form in which the triple-collinear
singularity first appears. Isolating the nested limits of the two-loop integrand
leaves, after the $\delta\mathcal{C}^\perp_a$ cancellation, the genuine
leftover with linear (eikonal) denominators in the momentum fractions
$x_{\ell_i}=(\ell_i\cdot\eta)/(p_a\cdot\eta)$,
\begin{equation}\label{eq:colldc_lin}
    \delta\mathcal{C}^{(2,dc)}_{a,\,\mathrm{lin}}(\ell_1,\ell_2) = -Q_a^4\,
    \frac{\big[(d-2)(x_{\ell_1}^2+x_{\ell_2}^2)-4(x_{\ell_1}+x_{\ell_2})+4\big]\,
    \ell_{1\perp}\cdot\ell_{2\perp}}
    {x_{\ell_1}x_{\ell_2}\;\ell_1^2\,\ell_2^2\,(p_a-\ell_1)^2\,(p_a-\ell_2)^2\,(p_a-\ell_1-\ell_2)^2}\,.
\end{equation}
This form is homogeneous under the triple-collinear rescaling and depends on $\eta$
only through $x_{\ell_i}$.  In view of a numerical integration with a clear causal
prescription, we therefore promote the linear denominators to quadratic propagators,
$(2p_a\cdot\eta)\,x_{\ell_i}\to(\eta+\ell_i)^2$, which agree at leading power in the collinear region. The promoted integrand is no longer scaleless; its finite part defines our subtraction scheme and is compensated by the integrated counterterm.

At two loops, unlike the soft function, the collinear factor receives new radiative corrections
$\delta\mathcal{C}^{(2,sc)}_a$ and $\delta\mathcal{C}^{(2,dc)}_a$ which are not generated by exponentiation of the one-loop collinear kernel.
Together with the soft kernels of \cref{sec:softfact}, these are all the
ingredients of the local subtraction constructed in the next section.

\def\qsection{07_subtraction}\section{Local subtraction and finite-remainder integrands}
\label{sec:subtraction}
The factors of \cref{sec:localfact} describe the leading behaviour of $\A_r$ in every soft
and collinear region up to two loops. In this section we use them to subtract the
physical singularities at the integrand level. We first promote the scalar factors to operators
and define a locally finite remainder (\cref{sec:newsubtraction}). We then integrate the
subtraction and show that its poles reproduce the known infrared anomalous dimensions
(\cref{sec:polematch}). 
In appendix~\ref{sec:FFscheme}, we present an alternative scheme in which the scalar factors are replaced by form-factor amplitudes.

\subsection{A local subtraction formula}
\label{sec:newsubtraction}

We promote the soft factors \labelcref{eq:softdipole,eq:softdipoleNf} and the collinear
factors \labelcref{eq:colldipole,eq:colldipoleNf,eq:collsc,eq:colldc} of
\cref{sec:localfact} to operators acting on lower-order integrands, denoted by a hat, and
define
\begin{align}
    \hat{\mathcal{K}}^{(1)} &= \sum_{i<j} \hat{\mathcal{S}}_{ij}^{(1)}
    + \sum_i \hat{\mathcal{C}}_i^{(1)}\,, \label{eq:K1}\\
    \hat{\mathcal{K}}^{(2)} &= \sum_{i<j} \hat{\mathcal{S}}_{ij}^{(2,f)}
    + \sum_i \Big[\hat{\mathcal{C}}^{(2,f)}_{i} + \delta\hat{\mathcal{C}}_{i}^{(2,sc)}
    + \delta\hat{\mathcal{C}}_i^{(2,dc)}\Big]\,, \label{eq:K2}
\end{align}
where $i,j\in\{a,\bar a,b,\bar b,\ldots\}$ run over the external charged legs. Here and in the rest of this section $Q_i$ denotes the signed charge of leg $i$, with all momenta counted as outgoing, so that charge conservation reads $\sum_i Q_i=0$. Acting on
a lower-order integrand, $\hat{\mathcal{S}}_{ij}$ ($\hat{\mathcal{C}}_i$) multiplies each
diagram by the scalar factor $\mathcal{S}_{ij}$ ($\mathcal{C}_i$), attaches the
corresponding photon to the external legs $i$ and $j$ (to leg $i$), gives the resulting
diagram its canonical routing (\cref{sec:canonical_routings}), and sets the momentum of
that photon to zero in the original, hard part of the diagram. For example, two terms of
$\hat{\mathcal{S}}_{1\bar 2}^{(1)}\mathcal{A}^{(1)}_{e^-(1)e^+(\bar 1)\mu^-(2)\mu^+(\bar 2)}$,
on which the operator acts differently, are
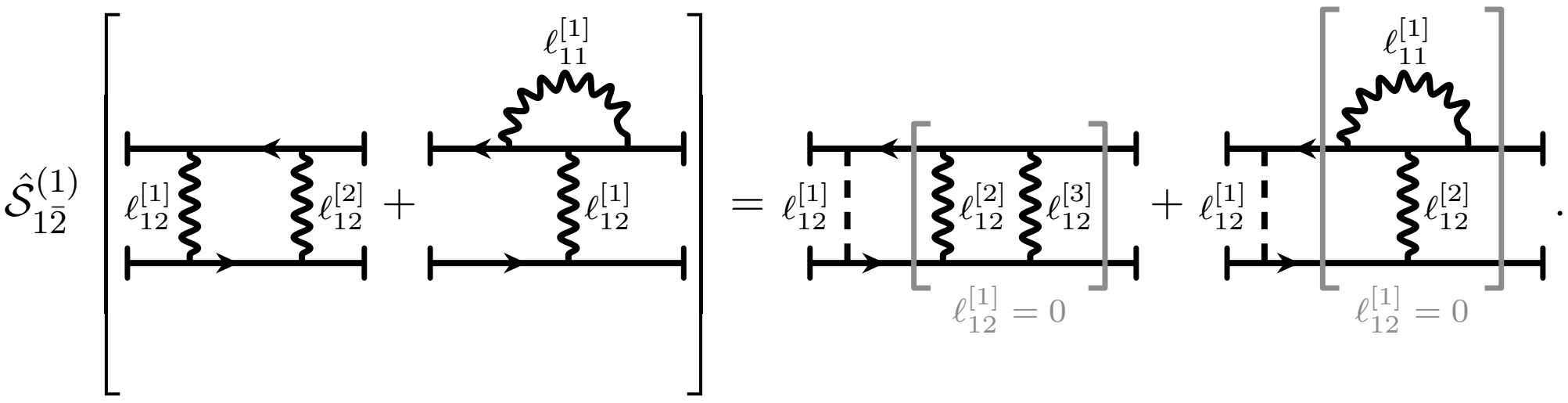
\begin{align}
    &\hat{\mathcal{S}}_{1 \bar 2}^{(1)}\left[ \ladderExchange+\vertexCorrExchange\right]= \softThreeRungLadder+\softTriangleLadder\,.
\end{align}
The operator form is needed only at the integrand level: after integration,
$\hat{\mathcal{K}}^{(L)}$ acts on lower-order amplitudes by multiplication.
Collecting the orders into
\begin{align}\label{eq:allorderK}
    \hat{\mathcal{K}}=\sum_{L\ge1}\hat \alpha^{L}\hat{\mathcal{K}}^{(L)}\,,
\end{align}
we define the finite remainder of the renormalised integrand $\A_r$ of
\cref{eq:ren_mod_amp} as
\begin{align}\label{eq:allorderF}
    \Hrem=\Sym\left[ e^{-\hat{\mathcal{K}}} \mathcal{A}_r \right]\,,
\end{align}
whose one- and two-loop terms read
\begin{align}\label{eq:F1_F2}
\begin{aligned}
    &\Hrem^{(1)}=\A_r^{(1)}-\Sym\,\hat{\mathcal{K}}^{(1)}\,\A^{(0)}\,,\\
    &\Hrem^{(2)}=\A_r^{(2)}-\Sym\,(\hat{\mathcal{K}}^{(1)}\,\Hrem^{(1)})-\frac{1}{2!}\Sym\,\big((\hat{\mathcal{K}}^{(1)})^2\big)\,\A^{(0)}-\Sym\,\hat{\mathcal{K}}^{(2)}\,\A^{(0)}\,,
\end{aligned}
\end{align}
where the photon symmetrisation operator $\Sym$ defined in \cref{eq:symoperato} acts after the photons of the scalar factors have been labelled.

\paragraph{Organising the subtraction operators by fermion currents.} Since every scalar factor is attached to definite
fermion lines, the same factors can be grouped line by line,
\begin{align}\label{eq:alternativeK}
    \hat{\mathcal{K}}^{(L)} = \sum_i \hat{\mathcal{K}}^{(L)}_i + \sum_{i<j}\hat{\mathcal{K}}^{(L)}_{ij}\,,
\end{align}
where $i,j$ now label fermion lines, with ends $i$ and $\bar i$. The same-line factors
\begin{align}
    \hat{\mathcal{K}}^{(1)}_i &= \hat{\mathcal{S}}^{(1)}_{i\bar i} + \hat{\mathcal{C}}^{(1)}_{i} + \hat{\mathcal{C}}^{(1)}_{\bar i}\,, \nonumber\\
    \hat{\mathcal{K}}^{(2)}_i &= \hat{\mathcal{S}}^{(2,f)}_{i\bar i} + \sum_{k\in\{i,\bar i\}}\Big[\hat{\mathcal{C}}^{(2,f)}_{k} + \delta\hat{\mathcal{C}}^{(2,sc)}_{k} + \delta\hat{\mathcal{C}}^{(2,dc)}_{k}\Big]
\end{align}
remove the singularities of the building blocks entering the sewing, while the
different-line factors
\begin{align}
    \hat{\mathcal{K}}^{(1)}_{ij} = \sum_{a\in\{i,\bar i\}}\sum_{b\in\{j,\bar j\}}\hat{\mathcal{S}}^{(1)}_{ab}\,,
    \qquad
    \hat{\mathcal{K}}^{(2)}_{ij} = \sum_{a\in\{i,\bar i\}}\sum_{b\in\{j,\bar j\}}\hat{\mathcal{S}}^{(2,f)}_{ab}
\end{align}
remove the soft singularities generated by the sewing. This organisation makes the
connection to individual external states less explicit than \cref{eq:K1,eq:K2}, but
assigns every term to a gauge-invariant sector with a definite loop-momentum routing,
which simplifies the implementation. The different-line factors are also unaffected by
the $\chi$-modified propagators of \cref{eq:GYprop}. Dressing the dipoles with the modified propagator $P^\chi_{\mu\nu}$ of \cref{eq:GYprop}, we consider the one-loop soft dipole $\mathcal{S}_{ab}^{(1),\chi}$ defined in~\cref{eq:modifiedOneLoopEik}, together with its two-loop extension containing a fermion loop, defined as follows:
\begin{align}
    \mathcal{S}_{ab}^{(2,f),\chi}(\ell)=\Pi^{(1)}_r(\ell;\ell_f)\,\mathcal{S}_{ab}^{(1),\chi}(\ell)\,.
\end{align}
One finds that, in the soft limit, the corresponding factors coincide with the unmodified ones, 
$
    \hat{\mathcal{K}}_{ij}^{(L),\chi} \sim \hat{\mathcal{K}}_{ij}^{(L)}$,
so the $\chi$-modified propagators leave the physical soft structure of the amplitude unchanged.
This is a direct consequence of the absence of collinear singularities from photons
connecting different fermion lines. 

\subsection{Integrated pole structure in dimensional regularisation}
\label{sec:polematch}

Having defined a local IR subtraction formula in \cref{eq:F1_F2}, we can now compute the integrated value of the subtraction operators in dimensional regularisation to show that their poles in the regulator $\epsilon$ predict the known IR anomalous dimensions \cite{Catani:1998bh,Sterman:2002qn,Aybat:2006wq,Aybat:2006mz,Dixon:2008gr,Becher:2009cu,Becher:2009qa,Gardi:2009qi} for one-loop and two-loop amplitudes with arbitrary external legs in abelian gauge theories.

\subsubsection{Isolating the integrated infrared poles} 
For a proper matching of IR poles, we  consider the full amplitude after UV renormalisation at integral level, 
\begin{align}
    \label{eq:AfromAr} \mathrm{A}= \Big(\prod_{i=1}^n\mathrm{R}_{\phi_i}^{1/2}\Big)\mathrm{A}_{\rm amp}=\Big(\prod_{i=1}^n\mathrm{J}_{i}^{1/2}(\MUV)\Big)\,\mathrm{A}_r(M)\,,
\end{align}
where we used non-calligraphic symbols, $\rm{X}=\int\mathcal{X}$, to denote the integration of the corresponding integrand $\mathcal{X}$. 
Recall that $\mathcal{A}_r$, and therefore its integral value $\mathrm{A}_r$, includes the UV counterterms ($\delta_{\rm UV}\A$) of \cref{sec:uv}, in the $M$-scheme, which remove its internal UV divergences.
Here $\mathrm{J}_i(\MUV) = \mathrm{R}_{\phi_i}/\mathrm{Z}_{\phi_i}(\MUV)$ is the residue of the two-point function for field $\phi_i$ in the renormalised theory. Because of this all $\epsilon$ poles in $\mathrm{J}_i$ are to be associated with collinear divergences of the external states. 

We split the scalar factor subtraction of~\cref{eq:allorderK}
into soft dipoles and collinear
contributions and define their integrated counterparts as 
\begin{align}
    \mathrm{S}_{ij}^{(L)}=\int_{\ell_1\ell_2\dots} \mathcal{S}_{ij}^{(L)}(\ell_1,\ell_2,\dots)\,,\hspace{0.5cm} \mathrm{C}_i^{(L)}=\int_{\ell_1\ell_2\dots} \mathcal{C}_i^{(L)}(\ell_1,\ell_2,\dots)\,,
\end{align}
where the loop integration is in the notation of \cref{eq:intnorm}, and the $(L)$ superscripts denote the coefficients in the series $\mathrm{S}_{ij} = \sum_{L=1} \hat\alpha^L\;\mathrm{S}_{ij}^{(L)}$ and similarly for $\mathrm{C}_i$. 
Therefore, following \cref{eq:AfromAr,eq:allorderF}, we get the following factorised integral form,
\begin{align}
      \label{eq:IRfactorisation} \mathrm{A}\;=\;\mathbb{Z}\times\Hint\;=\;\mathbb{S}\times\prod_{i=1}^n \mathbb{J}_i\times\Hint\,,
\end{align}
with $\mathbb{S}$ the soft function and $\mathbb{J}_i$ the jet function of leg $i$:
\begin{equation}
    \mathbb{S}=\exp\Big[\sum_{i<j}{\mathrm{S}}_{ij}\Big],
    \qquad
    \mathbb{J}_i=\mathrm{J}_i^{1/2}(\MUV)\,\exp\big[{\mathrm{C}}_i\big]\,.
\end{equation}
The jet function contains both the IR poles from the LSZ residue and the collinear counterterms of our subtraction factors. We now compare with the standard factorisation in the minimal scheme~\cite{Becher:2009cu,Becher:2009qa}:
\begin{align}\label{eq:MSbarfac}
    \mathrm{A}=\mathbb{Z}_{\overline{\rm MS}}\, \times \Hint_{\overline{\rm MS}}\,.
\end{align}
Comparing the exponentiated poles of the two factorisation formulae in~\cref{eq:IRfactorisation,eq:MSbarfac}, rather than the IR operators themselves, provides the natural way to match the poles of different schemes. The poles of the IR renormalisation factors $\mathbb{Z}$ and $\mathbb{Z}_{\overline{\rm MS}}$ in the two schemes can differ, but the poles of their logarithms must agree. What we have to verify is therefore
\begin{align}\label{eq:polecheck}
    \ln \mathbb{Z}_{\overline{\rm MS}}
    \;&\overset{\text{poles}}{=}\;
    \ln \mathbb{Z}
    \;=\;
    \mathrm{K}\;+\;\frac{1}{2}\sum_{i=1}^n\ln\mathrm{J}_i(\MUV)\,,
\end{align}
with the integrated subtraction operator $\mathrm{K}=\sum_{i<j} \mathrm{S}_{ij}+\sum_i \mathrm{C}_i$.
The contribution from the renormalised external insertions is simply given by the wave-function renormalisation factors of \cref{sec:uv}:
\begin{align}
\ln\mathrm{J}_i(\MUV)=-\ln\mathrm{Z}_{\phi_i}(\MUV)= -\delta_{\phi_i}+\frac{1}{2}\delta_{\phi_i}^2+\dots 
\end{align}
where $\delta_{\phi_i}=\delta_{2,i}$ for a fermion and $\delta_{\phi_i}=\delta_3$ for a photon, \cref{eq:deltaDefs}.

\paragraph{The poles from the minimal-subtraction scheme. }
We abelianise the QCD IR renormalisation operator of \citeres{Becher:2009cu,Becher:2009qa,Gardi:2009qi}. This operator reproduces at two loops the pole structure predicted in \citeres{Catani:1998bh,Sterman:2002qn,Aybat:2006wq,Aybat:2006mz} from the factorisation and exponentiation of the Sudakov form factor~\cite{Magnea:1990zb,Dixon:2008gr} (see \citeres{Yennie:1961ad,Weinberg:1965nx} for the classic abelian exponentiation, and \citeres{Gatheral:1983cz,Frenkel:1984pz} for its non-abelian generalisation).
The abelianisation drops all $C_A$ contributions and sets $T_Rn_f\rightarrow \nf{2}$, with the usual convention in~\cref{eq:nfkdef}. The $C_F$ component is replaced by $Q_i^2$ for external fermion contributions, while in the bosonic anomalous dimension both factors, $C_F$ and $T_Rn_f$,
belong to the same closed fermion loop; therefore, the QCD colour structure $C_F T_R n_f$ is replaced by $\nf{4}$. Accordingly, we use the QED $\beta$-function, whose first coefficient is
$\beta_0=-\frac{4}{3}\nf{2}$.
For an integrated amplitude with external charged fermions, labelled by $i,j$, and with $\na$ external photons, the abelian IR renormalisation factor reads
\begin{align}\label{eq:IRoperator}
    \ln \mathbb{Z}_{\MSb} = \hat \alpha_{\MSb} \left[\frac{\Gamma_0^{\prime}}{4\epsIR^2} +\frac{\Gamma_0}{2\epsIR}\right]+\hat\alpha_{\MSb}^2\left[-\frac{3\beta_0\Gamma_0^{\prime}}{16\epsIR^3}+\frac{\Gamma_1^{\prime}-4\beta_0\Gamma_0}{16 \epsIR^2}+\frac{\Gamma_1}{4\epsIR}\right]+\mathcal{O}(\hat \alpha_{\MSb}^3)\,,
\end{align}
where the anomalous dimension coefficients are
\begin{align}
    &\Gamma'_0=-4\sum_i Q_i^2\,,\\
    &\Gamma_0=2\sum_{i,j\neq i} Q_iQ_j L_{ij}-3\sum_iQ_i^2+\frac{4}{3}\nf{2}\na\,,\\
    &\Gamma_1'=\frac{80}{9}\nf{2}\sum_i Q_i^2\,,\\
    &\Gamma_1=-\frac{40}{9}\nf{2}\sum_{i\neq j}Q_iQ_j L_{ij}+\sum_i Q_i^4 \left(-\frac{3}{2}+2\pi^2-24\zeta_3\right)\nonumber\\
    &\qquad\qquad+\nf{2}\sum_i Q_i^2\left(\frac{130}{27}+\frac{2\pi^2}{3}\right)+4\nf{4}\na\,.
\end{align}
Here, we have introduced the logarithms 
$L_{ij}=\ln(\mu^2 / (-(p_i+p_j)^2-\mathrm{i}0^+))$ 
to make the soft structure more compact. 

To perform this comparison, we compute analytically all necessary 
soft and collinear scalar functions in 
\cref{sec:one-loop-matching,sec:two-loop-matching} and find perfect agreement.  At one loop we find the straightforward relation 
\begin{equation}
    [\ln \mathbb{Z}]^{(1)} \equiv 
    \mathrm{K}^{(1)} - \frac{1}{2}\sum_i \delta_{\phi_i}^{(1)} 
    \overset{!}{=} 
    \frac{\Gamma_0^{\prime}}{4\epsIR^2} +\frac{\Gamma_0}{2\epsIR} + \mathcal{O}(\epsIR^0)\,,
    \label{eq:1loop_MSbar_check}
\end{equation}
while at two loops the choice of coupling renormalisation scheme becomes important, since it modifies the pole structure of the exponentiated renormalisation factors (up to and including $\epsIR^{-2}$). Using \cref{eq:MSbarConversion}, we find 
\begin{equation}
\begin{aligned}
    [\ln \mathbb{Z}]^{(2)} &\equiv
    \mathrm{K}^{(2)} - \frac{1}{2}\sum_i \left(\delta_{\phi_i}^{(2)} - \frac{1}{2} (\delta_{\phi_i}^{(1)})^2  \right) 
    \\
    &\overset{!}{=}-\frac{3\beta_0}{16\epsIR^3}\Gamma_0'+\frac{\Gamma_1'-4\beta_0\Gamma_0}{16\epsIR^2}+\frac{\Gamma_1}{4\epsIR}-\Big(\delta_3^{(1)}+\frac{4\nf{2}}{3\epsilon}\Big)\left[\frac{\Gamma_0'}{4\epsIR^2}+\frac{\Gamma_0}{2 \epsIR}\right]+\mathcal{O}(\epsilon^0)\,,
\end{aligned}
\label{eq:2loop_MSbar_check}
\end{equation}
where the last term in the second line comes from the coupling scheme change.
The agreement with the abelianised QCD IR renormalisation operator confirms that the subtraction captures all infrared poles. We now provide details on the
analytic computation of the soft and collinear factors necessary to
prove the relations above.

\subsubsection{One-loop matching} \label{sec:one-loop-matching}
To verify \cref{eq:1loop_MSbar_check} we need to compute the explicit value of $\mathrm{S}_{ij}^{(1)}$, $\mathrm{C}_i^{(1)}$ and the $\delta_{\phi_i}^{(1)}$.
The soft and collinear scalar contributions at one-loop integrate as follows,
\begin{align}
    \label{eq:intSone}
    \mathrm{S}^{(1)}_{ij}=&\int_k\, \mathcal{S}_{ij}^{(1)}(k)=  Q_i Q_j
        \left[ \frac{2}{\epsilon^2}+\frac{2L_{ij}}{\epsilon}+L_{ij}^2-\frac{\pi^2}{6}+\mathcal{O}(\epsIR)\right]\,,\\
    \label{eq:intCone}
    \mathrm{C}_i^{(1)}=&\int_k\, \mathcal{C}_{i}^{(1)}(k)= Q_i^2
        \left[-\frac{2}{\epsilon}-2 L_M+\mathcal{O}(\epsIR)\right]\,,
\end{align}
whereas the wave-function renormalisation constants are reported in \cref{eq:deltaOneLoop,eq:deltaThreeOneLoop}.
To reproduce the correct collinear poles of $\ln \mathbb{Z}_{\MSb}$ it is crucial to combine the contribution $\delta_2^{(1)}$ with the single pole coefficient of collinear origin captured by $\mathrm{C}^{(1)}$. The agreement of \cref{eq:1loop_MSbar_check} is obtained by enforcing charge conservation through $\sum_{i\neq j}Q_iQ_j=-\sum_iQ_i^2$.

\subsubsection{Two-loop matching}\label{sec:two-loop-matching}
To verify \cref{eq:2loop_MSbar_check} we need to compute the poles of all contributions to the two-loop factor
\begin{align}
    \mathrm{K}^{(2)}=\sum_{i<j} \mathrm{S}_{ij}^{(2,f)}+\sum_i \Big( \mathrm{C}_{i}^{(2,f)}+\delta\mathrm{C}_{i}^{(2,sc)}+\delta\mathrm{C}_{i}^{(2,dc)}\Big) \, .
\end{align} 
The computation is straightforward as all integrals reduce to single-scale integrals, which can be either computed via direct integration or by employing a combination of numerical evaluation with \texttt{AMFlow} \cite{Liu:2022chg} and analytic reconstruction of the boundary constants via the PSLQ algorithm \cite{Ferguson:1999pslq}.
We find the following results:
\begin{align}\allowdisplaybreaks
    \label{eq:intStwo}
    &\mathrm{S}^{(2,f)}_{ab}=\nintII\,\mathcal{S}^{(2,f)}_{ab}(\ell_1,\ell_2)
    =Q_aQ_b\nf{2}\left[
      \frac{2}{\epsIR^3}
      +\frac{2\,(2L_{ab}+4L_M-3)}{3\,\epsIR^2}
      \right.\nonumber\\
    &\qquad\qquad\left.
      +\frac{4L_{ab}(6L_M-7)+12L_M^2-8L_M-24-\pi^2}{9\,\epsIR}
      +\mathcal{O}(\epsIR^0)\right],
    \\[1mm]
    \label{eq:intCtwo}
    &\mathrm{C}^{(2,f)}_{a}=\nintII\,\mathcal{C}^{(2,f)}_{a}(\ell_1,\ell_2)
    = Q_a^2\nf{2}\left[
      -\frac{4}{3\,\epsIR^2}
      -\frac{8\,(3L_M-2)}{9\,\epsIR}
      +\mathcal{O}(\epsIR^0)\right]\,,\\
    &\delta\mathrm{C}^{(2,sc)}_{a}=\nintII\, \delta \mathcal{C}_a^{(2,sc)}(\ell_1,\ell_2)= Q_a^4\left[\frac{1}{2\epsIR} +\mathcal{O}(\epsIR^0)\right]\,,\\
    &\delta\mathrm{C}^{(2,dc)}_{a}=\nintII\,\delta\mathcal{C}_a^{(2,dc)}(\ell_1,\ell_2)=-Q_a^4\left[ \frac{12\zeta_3-\pi^2+1}{2\epsIR}+\mathcal{O}(\epsIR^0) \right]\,.
\end{align}
The deepest pole agrees between the operator of \cref{eq:IRoperator} and the integral of the soft dipole in \cref{eq:intStwo}. 
For the double pole, the $\nf{2}$ components from $\mathrm{S}^{(2,f)}_{ij}$, $\mathrm{C}^{(2,f)}_{i}$ and $\delta_{2,i}^{(2)}$ match the double pole of $[\ln\mathbb{Z}]^{(2)}$ in~\cref{eq:2loop_MSbar_check},
\begin{align}
    \frac{1}{16}(\Gamma^\prime_1-4\beta_0\Gamma_0)+\frac{4}{3}\nf{2}\left(L_M-\frac{1}{3}\right)\left(\frac{1}{4}\Gamma_0'\right)\,.
\end{align}
For the $n_f$-independent pieces of the double-pole, we observe a cancellation between $\delta_{2,i}^{(2)}$ and $(\delta_{2,i}^{(1)})^2$. For the single pole, we first consider the $n_f$-independent component: the operator in~\cref{eq:IRoperator} predicts a coefficient, free of $L_M$,
\begin{align}
    \frac{1}{4}\Gamma_1\supset\sum_i Q_i^4 \left(-\frac{3}{8}+\frac{\pi^2}{2}-6\zeta_3\right)
\end{align}
which emerges from our subtraction in the following combination:
\begin{align}
     \underbrace{+\frac12}_{\delta\mathrm{C}^{(2,sc)}}
    +\underbrace{\left(-\frac12+\frac{\pi^2}{2}-6\zeta_3\right)}_{\delta\mathrm{C}^{(2,dc)}}+\underbrace{\frac{1}{8}-\frac{L_M}{2}}_{-\tfrac{1}{2}\delta_2^{(2)}}+\underbrace{\frac{L_M}{2}-\frac{1}{2}}_{+\tfrac{1}{4}(\delta_2^{(1)})^2}=-\frac{3}{8}+\frac{\pi^2}{2}-6\zeta_3\,.
\end{align}
The $\nf{2}$ component predicted by the IR  operator in our scheme, expressed in units of $\hat\alpha^2\nf{2}$ and subject to charge conservation, is
\begin{align}\label{eq:check1}
    \left(\frac{4}{3}L_M-\frac{14}{9}\right)
\sum_{i\neq j}Q_iQ_jL_{ij}
+\frac{39-28L_M-12L_M^2+\pi^2}{18}
\sum_i Q_i^2\,.
\end{align}
On the other hand, our scalar factor subtraction and the two-loop fermionic residue, respectively, give:
\begin{align}
    &\mathrm{K}^{(2)}\supset\frac{1}{\epsilon}\Big(\tfrac{2(6L_M-7)}{9}\sum_{i\neq j}Q_iQ_jL_{ij}+\tfrac{56-40L_M-12L_M^2+\pi^2}{18}\sum_iQ_i^2\Big)\label{eq:check3}\\
    &-\frac{1}{2}\sum_i\delta_{2,i}^{(2)}\supset\frac{1}{\epsilon}\Big(-\tfrac{17}{18}+\tfrac23L_M\Big)\sum_iQ_i^2\label{eq:check4}
\end{align}
The pole coefficient in \cref{eq:check1} agrees with the sum of~\cref{eq:check3,eq:check4}. Finally, the two-loop contribution related to external photon fields and proportional to $\na$, is matched entirely by the external constants $-\frac{1}{2}\na \delta_3^{(2)}+\frac{1}{4}\na (\delta_3^{(1)})^2$, justifying the absence of $\na$ components in our factor $\mathrm{K}^{(2)}$.

\def\qsection{08_checks}\section{Checks}
\label{sec:checks}

In this section we collect a number of checks of the local construction developed above.
We verify directly at the integrand level that the modified amplitudes exhibit the
expected behaviour in all relevant singular limits, that the different
representations of the sewing of \cref{sec:gluing_ct}, by projectors or by dual counterterms, are mutually consistent, and that our all-order renormalisation algorithm of~\cref{sec:uv} leads to UV-safe integrands up to four loops. We first describe how the integrands are constructed and evaluated, then how the relevant limits are identified, and finally the checks performed to validate the results.

The diagrams are generated with QGRAF \cite{Nogueira:1991ex} and their loop-momentum routings are re-computed according to the canonical routing of \cref{sec:strategy}. 
A custom Python code then groups them into gauge-invariant subsets, adds the local UV and boundary counterterms of \cref{sec:uv,sec:limits_and_obstacles} and performs the local infrared subtraction of \cref{sec:subtraction}.

In order to find the singular limits of the finite-remainder integrand of each gauge sector, we pass the loop propagators of each diagram to a C\texttt{++} code based on \citere{Gambuti:2023eqh}, which returns all (asymptotic) pinch surfaces and UV limits. The limits we test are their union over all graphs of the gauge sector. 
To verify their finiteness on all relevant IR and UV limits, we write a parametrisation (see the beginning of \cref{sec:strategy}) of every such limit in terms of longitudinal and transverse coordinates, the size of the latter being determined by a single small variable $\rho$. We then expand the amplitude as a Laurent series in $\rho$ and check that the leading power corresponds to an integrable scaling. Given the large number of limits to be checked, we fix all variables other than $\rho$ in exact rational kinematics, determining the massless external momenta with momentum twistors
\cite{Witten:2003nn, Hodges:2009hk}. We use the rational parametrisation of the momentum-twistor matrix
of \citere{Badger:2016uuq}, in which an $n$-point phase-space point is given by
$3n-10$ independent variables, and assign random rational values to those variables. The
momenta, spinors and photon polarisation vectors obtained are in general complex rational numbers 
satisfying masslessness and momentum conservation exactly. Loop
momenta, reference vectors and the regulator mass $M$ are set to random rational numbers as well.
The Dirac and tensor algebra is carried out numerically using rational arithmetic on these values. 
In the case of nested or sequential limits we simply introduce multiple small parameters (up to two at two loops) $\rho_1$ and $\rho_2$ and expand in both in the appropriate order.
We performed these checks using automated \textsc{Wolfram} scripts and repeating the check for several distinct rational kinematics.

With this procedure we have verified the UV and IR finiteness of the one-loop integrands for
$e^+e^-\to\mu^+\mu^-$, $e^+e^-\to\gamma\gamma$,
$\gamma\gamma\to\gamma\gamma$, $e^+e^-\to\mu^+\mu^-\gamma$, $e^+e^-\to\gamma\gamma\gamma$
and for the six-point process $e^+e^-\to\mu^+\mu^-\tau^+\tau^-$. 
At two loops we have verified the finiteness of $e^+e^-\to\mu^+\mu^-$,
$e^+e^-\to\gamma\gamma$, $e^+e^-\to\gamma\gamma\gamma$, $e^+e^-\to\mu^+\mu^-\gamma$ and
$\gamma\gamma\to\gamma\gamma$. 

The same technique has been used to validate at higher loop orders the building blocks for the all-order construction of local UV renormalisation described in~\cref{sec:uv_blocks}. We generate diagrams for the fermion self-energy, the photon--fermion vertex, and four-photon topologies, excluding fermion-loop corrections to photon propagators, which from three loops onwards would require additional analytic computations. The code constructs the required UV counterterms automatically at generic loop order in a nested way, using a cache of validated lower-order counterterms as inputs for the corresponding subtopologies. UV finiteness is then tested at rational kinematic points by verifying the exact vanishing of the singular coefficients in the Laurent expansion in all UV limits. We have verified the construction through four loops, with higher orders limited only by the required computational time necessary for the exact Laurent expansions. 
These checks validate the automated part of the construction of \cref{sec:uv} through four loops, leaving only the tensor reduction of bosonic self-energies as an additional input at generic loop order.

The equivalence between the sewing projectors of \cref{eq:GYprop} and the dual
counterterms of \cref{sec:gluing_ct} has also been verified pointwise at two loops. Starting
from the same Feynman-gauge integrand, including the $\delta\slashed\Sigma$, $\delta\slashed\Gamma_{\mathrm{LP}}$ and $\delta\slashed\Gamma_{T}$ insertions, we build on one side the sewn amplitude, with
the projector on every photon connecting two different fermion lines and the
$\chi$-modified propagators of \cref{sec:brokenWI}, and on the other side the Feynman-gauge
amplitude with the counterterms of \cref{sec:gluing_ct} inserted in the topologies where
they apply. The two are compared within each gauge-invariant subset, at random rational values of the external
and loop momenta and of the reference vectors $\chi$ and $\eta$. The difference vanishes identically for
$e^+e^-\to\mu^+\mu^-$, $e^+e^-\to\mu^+\mu^-\gamma$, $e^+e^-\to\gamma\gamma$,
$e^+e^-\to\mu^+\mu^-\gamma\gamma$ and for the three-line process
$e^+e^-\to\mu^+\mu^-\tau^+\tau^-$, at two independent kinematic points.

Our checks were first performed with human-written code for specific cases. These codes were then generalised to cover a larger set of amplitudes with the assistance of closely supervised AI agents. All final checks were submitted and verified by the authors. 

\def\qsection{09_conclusions}\section{Conclusions}
\label{sec:conclusions}

We have shown that the two-loop integrand of a generic massless QED amplitude, with
any number of external fermions and photons, can be brought into a form in which
every non-integrable ultraviolet and infrared singularity factorises at the integrand level. We used this to construct a universal local subtraction through which we define process-dependent finite remainders directly in four space-time dimensions.

This was made possible by three ingredients: 
(i) the ultraviolet counterterms of
\cref{sec:uv}, built recursively from the forest formula, preserve the equality of
the vertex and fermion-field renormalisation constants at the integrand level,
and render the light-by-light subgraphs harmless;
(ii) the canonical loop-momentum routing, the symmetrisation and the sewing procedure of \cref{sec:strategy}, and the \bdry{} counterterms of
\cref{sec:factorisation} align the loop momenta of different diagrams and guarantee IR factorisation locally;  
(iii) the derivation  in \cref{sec:localfact} of universal IR scalar factors which capture all physical soft and collinear limits of the amplitudes. In the soft limit we observe the exponentiation of the one-loop dipole at
the integrand level, while in the collinear sector we isolate the universal scalar factors
associated with the double- and triple-collinear configurations. After loop
integration, the resulting subtraction reproduces the expected two-loop poles in
dimensional regularisation. The cancellation of all non-integrable singularities was
confirmed numerically for several classes of processes, using a dedicated code for
semi-numerical checks on rational external kinematics.

To our knowledge, this is the first investigation of local factorisation of two-loop
integrands with an arbitrary number of massless external particles, extending the
framework of~\citeres{Anastasiou:2020sdt,Anastasiou:2022eym,Anastasiou:2024xvk,Anastasiou:2025cvy}
to processes with several collinear directions.
Indeed, our analysis answers the
non-trivial question of whether and how an amplitude factorises before integration at two loops in massless QED. Our integrand modifications guarantee local factorisation for arbitrary two-loop amplitudes involving photonic and massless-fermion corrections, including amplitudes with external off-shell photons. In particular, although some \bdry{} counterterms are not strictly required for off-shell external states, they can still be consistently inserted and may become numerically relevant in the small-off-shellness limit.
In our two-loop analysis, some of the structures we encountered, such as the integrand-level ultraviolet
renormalisation and the exponentiation of soft singularities, are valid at any order,
while the extension of the loop-polarisation counterterm beyond one loop remains the
main obstacle to higher-order factorisation. Overcoming it would be the key step towards all-order, all-leg local factorisation in abelian
gauge theories, which we regard as a natural objective. Furthermore, an important outlook is the
investigation of non-abelian theories at two loops. The techniques developed here would help to go
beyond the single-dipole configurations of quark--antiquark
annihilation~\cite{Anastasiou:2022eym} and gluon fusion~\cite{Anastasiou:2024xvk},
and to address two-loop QCD amplitudes with several coloured partons in four
dimensions. Another direction could be the extension of the formalism to mixed QCD--EW corrections, for which several processes share the infrared structure encountered here in QED two-loop amplitudes, while only some require further extensions to account for triple-gluon interactions.

Our framework leads to finite remainders which can be numerically evaluated directly in four dimensions.
The main open problem is a generic and automated treatment of threshold singularities, regulated by the Feynman causal prescription, in the presence of integrable IR and UV singularities.
Achieving this would open the door to fully numerical multi-leg two-loop QED amplitude predictions for current and future colliders.

\paragraph{Acknowledgements.} We thank Fabrizio Caola for comments on the draft. This work was partially supported by the Swiss National Science Foundation (SNSF) under grant 10010632, \textit{Local singularity structure of scattering amplitudes}. GG was funded by the ETH Zurich Postdoctoral Fellowship. GS acknowledges ETH Zurich grant ID030943.  CA acknowledges an award from Anthropic's \textit{AI for Science} Program, which provided the Claude API credits used in this work. We also thank OpenAI for providing \textit{Academic Researchers} subscriptions.
\newpage

\appendix
\addtocontents{toc}{\protect\setcounter{tocdepth}{1}}
\crefalias{section}{appendix}
\crefalias{subsection}{subappendix}
\def\qsection{A_uv_boundary_insertions}\section{Global UV subtraction for counterterm insertions}
\label{sec:appUVBoundaryInsertions}

We collect here the additional overall UV subtractions required when the one-loop
\bdry{} counterterms of \cref{sec:factorisation} are inserted into another
loop. For each case we give the subtracted diagrams, the prescription for
their overall UV counterterms, and the reason why these do not change the
amplitude. Each inserted counterterm is the UV-finite $\delta X$ of
\cref{eq:UVfinite_boundary_def}: its one-loop UV subtraction is part of its
definition, so the subdivergence of the insertion is already removed and only
the overall divergence is left. In every case the overall counterterm integrates to zero, after contraction with the physical polarisation when the insertion sits at an on-shell external photon, so the additional subtraction leaves the amplitude unchanged.

\subsection{Loop-polarisation counterterm \texorpdfstring{$\delta\slashed\Gamma^\mu_{\mathrm{LP}}$}{delta Gamma LP}}
\label{sec:appLPInsertions}

The overall UV-divergent loop-polarisation insertions at two loops occur in the
photon--fermion vertex, with the counterterm adjacent to either external
on-shell fermion. Additional external
attachments to the surrounding loop make its overall UV limit convergent.
We denote the two contributions by $\slashed\Gamma^{(2)\mu}_{\mathrm{LP},p}$ and
$\slashed\Gamma^{(2)\mu}_{\mathrm{LP},\bar p}$, retaining the normalisation of
\cref{eq:gamma_1,eq:loopPol_ct_1}. For the insertion next to $p$,
\begin{equation}
    \label{eq:appLPVertexPrepared}
    -iQ\,\Rop\slashed\Gamma^{(2)\mu}_{\mathrm{LP},p}
    ={}\appLPVertexDiagram{-34}{LP}\,,
\end{equation}
and $\Rop\slashed\Gamma^{(2)\mu}_{\mathrm{LP},\bar p}$ is the analogous diagram with the
insertion next to $\bar p$.
Here the orange blob is the loop-polarisation counterterm of
\cref{eq:loopPol_ct_1}, which includes its UV approximation
\cref{eq:looppolUV}. The surrounding photon carries momentum $\ell_2$, while $\ell_1$ is the
loop momentum inside the insertion.

To construct the remaining overall subtraction, we replace every massless quadratic
denominator of \cref{eq:appLPVertexPrepared} by $q^2-M^2$, leaving
the numerators unchanged, as in \cref{sec:uv_fermion}. The UV term
\cref{eq:looppolUV} inside the insertion already has the required massive
denominators. Writing $M$ as an argument of these
mass-regulated diagrams, the logarithmic overall UV counterterm is
\begin{equation}
    \label{eq:appLPVertexOverall}
    \UVb{\slashed\Gamma^{(2)\mu}_{\mathrm{LP},a}}
    =\lim_{\lambda\to0}
      \Rop\slashed\Gamma^{(2)\mu}_{\mathrm{LP},a}
      (\lambda p,\lambda\bar p,M;\ell_1,\ell_2) \, ,
\end{equation}
where the label $a$ can either be $p$ or $\bar p$.

The external-momentum rescaling retains the ratios
$p^\alpha/(p\cdot\eta)$ and their conjugates, which would be ill-defined if
we simply set the external momenta to zero. For a logarithmic overall
divergence, it selects the leading UV term obtained when both loop momenta
become large together. We use this prescription also for the transient
insertions below.

Each massive term in the one-loop loop-polarisation insertion integrates to
zero by the same loop-momentum reflections as its massless counterpart.
For the UV approximation included in it, we use the identity
\begin{equation}
    \label{eq:deltaSigmaMassiveIBP}
    \int_{\ell_1}\frac{\ell_1^\alpha\ell_1^\beta}{(\ell_1^2-M^2)^3}
    =\frac{g^{\alpha\beta}}{4}\int_{\ell_1}\frac{1}{(\ell_1^2-M^2)^2}\,.
\end{equation}
The surrounding factors are independent of $\ell_1$, thus, at fixed $\ell_2$, each overall counterterm
obeys
\begin{equation}
    \label{eq:appLPVertexZero}
    \int_{\ell_1}\UVb{\slashed\Gamma^{(2)\mu}_{\mathrm{LP},a}}=0.
\end{equation}

\subsection{Transient counterterm \texorpdfstring{$\delta\slashed\Gamma^\mu_{T}$}{delta Gamma T}}
\label{sec:appTransientInsertions}

\paragraph{Photon--fermion vertex.}
The transient counterterm corrects the vertex at which an on-shell photon
of momentum $p$ is emitted (here $p$ is the photon momentum, whereas in \cref{sec:appLPInsertions} it denotes the fermion momentum). Inserting it into the one-loop photon--fermion
vertex gives $\slashed\Gamma^{(2)\mu}_{T}$; the external fermion legs may be
off shell. We obtain
\begin{equation}
    \label{eq:appTransientVertexPrepared}
    -iQ\,\Rop\slashed\Gamma^{(2)\mu}_{T}
    =\appTransientVertexDiagram{T}\,.
\end{equation}
The orange blob denotes \cref{eq:transient_ct_1}, including its UV approximation
\cref{eq:transientUV}. The loop momenta are $\ell_1$ inside the insertion and $\ell_2$ in the
surrounding photon line. We introduce the common mass $M$
with the same denominator prescription as for the loop-polarisation insertions.

The insertion sits on an open fermion line, so its two reference vectors are
different external fermion momenta, $\vref_1\neq\vref_2$ (see \cref{sec:transient}).
With all denominators massive, the $T^\mu(0)$ term of \cref{eq:transient_ct_1}
coincides with its own UV approximation, since $\UV[T^\mu(0)]$ in
\cref{eq:transientUV} is precisely its massive version. The $\vref_1$ term therefore
cancels inside the insertion. In the $\vref_2$ term we use $p^2=0$, so that
$\DM{(k+\ell-p)}=\DM{(k+\ell)}-2p\cdot(k+\ell)$, and the insertion
becomes
\begin{equation}
    \label{eq:deltaGammaTMassiveOpen}
    \begin{aligned}
    \delta\slashed\Gamma_{T}^{\mu}(-k,-p,M;\ell)
    ={}&-Q^2(2-d)\,
    \frac{\slashed\vref_2}{p\cdot\vref_2}
    \Bigg[\frac{(k+2\ell)^\mu\,p\cdot(k+\ell)}{\DM[1]{\ell}\,\DM[1]{(k+\ell)}\,\DM[1]{(k+\ell-p)}}
    \\
    &\hphantom{-Q^2(2-d)\,\frac{\slashed\vref_2}{p\cdot\vref_2}\Bigg[}
    -\frac{2\ell^\mu\,\ell\cdot p}{\DM[3]{\ell}}\Bigg]
    +\mathcal{O}(p^\mu)\,,
    \end{aligned}
\end{equation}
where $\ell=\ell_1$, $k$ is the fermion momentum entering the insertion (a combination of
$q$ and $\ell_2$), and the omitted terms are proportional to $p^\mu$ and vanish upon
contraction with $\epsilon_\mu(p)$. The second term in the bracket is the UV approximation
of the first.

Let $q$ denote the momentum of one external fermion leg, with the other fixed by momentum conservation. The reference vector $\vref_2$ is an external momentum of the amplitude, not of this subgraph, and is held fixed together with $M$. The factor $1/(p\cdot\vref_2)$ in \cref{eq:deltaGammaTMassiveOpen} is then compensated by the explicit factors of $p$ in the bracket, the overall divergence is logarithmic, and its
counterterm is obtained by the common external-momentum rescaling
\begin{equation}
    \label{eq:appTransientVertexOverall}
    \UVb{\slashed\Gamma^{(2)\mu}_{T}}
    =\lim_{\lambda\to0}
      \Rop\slashed\Gamma^{(2)\mu}_{T}
      (\lambda q,\lambda p,M;\ell_1,\ell_2).
\end{equation}

To show that this counterterm vanishes after integration and contraction with the external physical photon polarisation, we use the identity
\begin{equation}
    \label{eq:deltaGammaTMassiveIBP}
    \int_{\ell_1}
    \frac{(\ell_2+2\ell_1)^\mu(\ell_2+\ell_1)^\alpha}
    {(\ell_1^2-M^2)((\ell_2+\ell_1)^2-M^2)^2}
    =\frac{g^{\mu\alpha}}{2}\int_{\ell_1}
    \frac{1}{(\ell_1^2-M^2)((\ell_2+\ell_1)^2-M^2)}\,,
\end{equation}
which follows by integration by parts and reflection $\ell_1\to-\ell_2-\ell_1$.
In the overall limit, contraction with
$p_\alpha$ shows that the first term of \cref{eq:deltaGammaTMassiveOpen} integrates to a
multiple of $p^\mu$. The second term, its UV approximation, has the same property by
\cref{eq:deltaSigmaMassiveIBP}. Since the surrounding factors are independent
of $\ell_1$, contraction with the physical photon polarisation gives, at fixed $\ell_2$,
\begin{equation}
    \label{eq:appTransientVertexZero}
    \epsilon_\mu(p)\int_{\ell_1}
       \UVb{\slashed\Gamma^{(2)\mu}_{T}}=0.
\end{equation}

\paragraph{Light-by-light scattering.}
\label{sec:appDeltaGammaTLBL}
We consider the additional two-loop light-by-light diagrams obtained by inserting
the transient counterterm of \cref{eq:transient_ct_1} at an external photon
vertex of the one-loop box. For a fixed photon of momentum $p$ and index $\mu$,
we denote these diagrams by $\Pi_{\delta\Gamma_{T}}^{(2)\mu\nu\rho\sigma}$.
With the UV subtraction \cref{eq:transientUV} included in the insertion,
\begin{equation}
    \label{eq:deltaGammaTLBLPrepared}
    \Rop\Pi_{\delta\Gamma_{T}}^{(2)\mu\nu\rho\sigma}
    =
    {\def\uvIRtype{T}\appTransientBoxDiagram}
    \;+\;\text{permutations}\,.
\end{equation}
The orange blob denotes $\delta\slashed\Gamma_{T}^\mu$, including its
one-loop UV counterterm. The sum runs over the remaining photon
orderings. We use the routing of \cref{eq:transient_ct_1}, with $\ell_1$ the
internal momentum of the insertion and $\ell_2$ the momentum in the surrounding loop.

Following \cref{sec:uv_lbl}, we give all propagators the common mass $M$
and use $S_M$ of \cref{eq:massification_rule} on the fermion lines.
On a closed fermion loop a single reference vector is used,
$\vref_1=\vref_2=\vref$. Combining the two terms in \cref{eq:transient_ct_1}, with $p^2=0$
and dropping a term proportional to $p^\mu$, which vanishes against $\epsilon_\mu(p)$,
gives the massive insertion
\begin{equation}
    \label{eq:deltaGammaTMassiveDef}
    \delta\slashed\Gamma_{T}^{\mu}(-\ell_2,-p,M;\ell_1)
    =-Q^2(2-d)\,
    \frac{\slashed\eta}{p\cdot\eta}\,
    \frac{(\ell_2+2\ell_1)^\mu\,p\cdot(\ell_2+\ell_1)}
    {(\ell_1^2-M^2)((\ell_2+\ell_1)^2-M^2)((\ell_2+\ell_1-p)^2-M^2)}\,.
\end{equation}
Taking $\ell_1$ large at fixed $\ell_2$ and $p$ gives its one-loop UV
counterterm, which is \cref{eq:transientUV} with $k\to\ell_2$ and $\ell\to\ell_1$, the latter
being already written with massive denominators.

With the massive insertion of
\cref{eq:deltaGammaTMassiveDef} and its UV counterterm \cref{eq:transientUV}, we define the
additional overall counterterm by rescaling the external momenta at fixed $M$,
\begin{equation}
    \label{eq:deltaGammaTLBLOverall}
    \UVb{\Pi_{\delta\Gamma_{T}}^{(2)\mu\nu\rho\sigma}}
    =\lim_{\lambda\to0}
    \Rop\Pi_{\delta\Gamma_{T}}^{(2)\mu\nu\rho\sigma}
      \left(\lambda p_1,\lambda p_2,\lambda p_3,\lambda p_4,M\right)\,.
\end{equation}

The same argument as for \cref{eq:appTransientVertexZero} applies here:
the rest of the box is independent of the insertion's loop momentum, so the
integrated counterterm vanishes after contraction with the external photon
polarisation. Thus
\begin{equation}
    \label{eq:deltaGammaTLBLZero}
    \epsilon_\mu(p)\int_{\ell_1,\ell_2}
    \UVb{\Pi_{\delta\Gamma_{T}}^{(2)\mu\nu\rho\sigma}}=0\,.
\end{equation}
The cancellation holds for each allowed transient insertion separately. 

\subsection{Self-energy counterterm \texorpdfstring{$\delta\slashed\Sigma$}{delta Sigma}}
\label{sec:appOverallUVDeltaS1}

\paragraph{Fermion self-energy.}
Inserting $\delta\slashed\Sigma$ on the internal fermion propagator of
the one-loop self-energy gives the additional two-loop contribution
$\slashed\Sigma^{(2)}_{\delta\Sigma}$,
\begin{equation}
    \label{eq:appDeltaSigmaFermionPrepared}
    -i\,\Rop\slashed\Sigma^{(2)}_{\delta\Sigma}
    =\appSigmaInsertionDiagram{TR}\,.
\end{equation}

Here $\ell_1$ is the loop momentum inside the insertion and $\ell_2$ the
surrounding photon momentum. 
The orange blob denotes \cref{eq:CTdeltaSigma}, including its UV approximation
\cref{eq:deltaSigmaUV}. 

The overall degree of divergence is one. At fixed $M$, we therefore retain
the constant and linear terms in the external fermion momentum $q$:
\begin{equation}
    \label{eq:appDeltaSigmaFermionOverall}
    \UVb{\slashed\Sigma^{(2)}_{\delta\Sigma}(q,M)}
    = \Rop\slashed\Sigma^{(2)}_{\delta\Sigma}(0,M)
    +q_\alpha\left.
       \frac{\partial}{\partial q_\alpha}
       \Rop\slashed\Sigma^{(2)}_{\delta\Sigma}(q,M)
       \right|_{q=0} \, .
\end{equation}
Reflection of $\ell_1$ makes the massive insertion's integral vanish,
while \cref{eq:deltaSigmaMassiveIBP} gives the same result for its UV
approximation; both identities hold for each Taylor coefficient, so at fixed $\ell_2$
\begin{equation}
    \label{eq:appDeltaSigmaFermionZero}
    \int_{\ell_1}\UVb{\slashed\Sigma^{(2)}_{\delta\Sigma}}=0.
\end{equation}

\paragraph{Photon--fermion vertex.}
There are two placements of $\delta\slashed\Sigma$ on the internal
fermion propagators, one on either side of the external photon vertex.
We denote their sum by $\slashed\Gamma^{(2)\mu}_{\delta\Sigma}$,
{\uvTwoBaselineFL%
\begin{equation}
    \label{eq:appDeltaSigmaVertexPrepared}
    -iQ\,\Rop\slashed\Gamma^{(2)\mu}_{\delta\Sigma}
    ={\def\uvIRtype{TR}\uvGamTwoRbCTa}
      +{\def\uvIRtype{TR}\uvGamTwoRbCTb}\,.
\end{equation}}
The logarithmic overall divergence is
removed by the zeroth-order term in the external fermion momenta $q,q'$:
\begin{equation}
    \label{eq:appDeltaSigmaVertexOverall}
    \UVb{\slashed\Gamma^{(2)\mu}_{\delta\Sigma}}
    =\left.\Rop\slashed\Gamma^{(2)\mu}_{\delta\Sigma}(q,q',M)
      \right|_{q=q'=0}.
\end{equation}

The same reflection and integration-by-parts argument applies to each
vertex placement. Since the surrounding factors are independent of $\ell_1$, we obtain, at fixed $\ell_2$,
\begin{equation}
    \label{eq:appDeltaSigmaTwoPointVertexZero}
    \int_{\ell_1}\UVb{\slashed\Gamma^{(2)\mu}_{\delta\Sigma}}=0.
\end{equation}

\paragraph{Light-by-light scattering.}
\label{sec:appDeltaSigmaLBL}

We consider the additional two-loop light-by-light diagrams obtained by inserting
the self-energy \bdry{} counterterm of \cref{eq:CTdeltaSigma} into the one-loop
box. The UV subtraction \cref{eq:deltaSigmaUV} included in the insertion removes the UV divergence of the
inner loop, but the resulting two-loop contribution still requires an overall
subtraction. Denoting the diagrams with a $\delta\slashed\Sigma$ insertion
by $\Pi_{\delta\Sigma}^{(2)\mu\nu\rho\sigma}$, we have
\begin{equation}
    \label{eq:deltaSigmaLBLPrepared}
    \Rop\Pi_{\delta\Sigma}^{(2)\mu\nu\rho\sigma}
    =
    {\def\uvIRtype{TR}\uvBoxTwoSECT}
    \;+\;\text{permutations}\,.
\end{equation}
The orange blob denotes $\delta\slashed\Sigma$, including its one-loop UV
counterterm. The sum includes all insertion positions and
photon orderings. For a fixed placement, we denote the momentum through the
insertion by $\ell_2$ and its internal loop momentum by $\ell_1$. As for the
other insertions, we keep the normalisation of \cref{eq:CTdeltaSigma}.

To construct the overall counterterm, we follow \cref{sec:uv_lbl} and give all
propagators the common mass $M$, using $S_M$ of \cref{eq:massification_rule} on
the fermion lines. The massive \bdry{} insertion is defined by the same
averaging under $\ell_1\leftrightarrow \ell_2-\ell_1$ that gives
\cref{eq:CTdeltaSigma}, now applied to the massive self-energy:
\begin{align}
    \label{eq:deltaSigmaMassiveDef}
    \delta\slashed\Sigma(\ell_2,M;\ell_1)
    &=\frac12\left[
        \slashed\Sigma(\ell_2,M;\ell_2-\ell_1)
        -\slashed\Sigma(\ell_2,M;\ell_1)
      \right]
    \nonumber\\
    &=Q^2(2-d)\,
      \frac{\frac{\slashed \ell_2}{2}-\slashed\ell_1}
           {(\ell_1^2-M^2)((\ell_2-\ell_1)^2-M^2)}\,.
\end{align}

Since the insertion lies on the fermion loop, its one-loop UV counterterm follows from
\cref{eq:SigmaTaylorIntro} with massive numerators: it is the sum of the constant and linear
terms in its momentum Taylor expansion around $\ell_2=0$. The mass terms of the numerators cancel in the
antisymmetric combination, and the result is \cref{eq:deltaSigmaUV} with $k\to\ell_2$ and
$\ell\to\ell_1$, which already has the required massive form.
Both terms of the counterterm blob in \cref{eq:deltaSigmaLBLPrepared} are replaced
by their massive versions, \cref{eq:deltaSigmaMassiveDef,eq:deltaSigmaUV}.
The additional overall counterterm is then
\begin{equation}
    \label{eq:deltaSigmaLBLOverall}
    \UVb{\Pi_{\delta\Sigma}^{(2)\mu\nu\rho\sigma}}
    =\left.\Rop\Pi_{\delta\Sigma}^{(2)\mu\nu\rho\sigma}(p_1,\dots,p_4,M)
      \right|_{p_1=p_2=p_3=p_4=0}\,.
\end{equation}

Both massive insertions integrate to zero at fixed $\ell_2$. For
\cref{eq:deltaSigmaMassiveDef} this follows from antisymmetry under
$\ell_1\to \ell_2-\ell_1$. In \cref{eq:deltaSigmaUV}, the odd term vanishes
and the two $\ell_2$-dependent terms cancel by \cref{eq:deltaSigmaMassiveIBP}.
Since the remaining factors in the box are independent of $\ell_1$, we obtain
\begin{equation}
    \label{eq:deltaSigmaLBLZero}
    \int_{\ell_1,\ell_2}\UVb{\Pi_{\delta\Sigma}^{(2)\mu\nu\rho\sigma}}=0\,.
\end{equation}
The cancellation holds for each insertion separately. 
\def\qsection{B_gluing_derivation}\section{Derivation of the dual gluing counterterms}
\label{sec:appGluing}
We collect here the derivation of the counterterms listed in
\cref{sec:gluing_ct}. The strategy is as follows: we select a gauge-invariant subset of amplitudes and sew it with the projectors $P_{\mu\nu}$. We then use the tree-level Ward identities to algebraically cancel all terms proportional to the sewn momenta. The remaining terms are identified with local counterterms to be added when the sewing photons are instead connected by Feynman-gauge propagators. We proceed in three steps of increasing
complexity: the tree-level $e^+e^-\to\gamma^*\gamma^*$ subamplitude, where the
cancellation is complete and nothing is left over; the one-loop subamplitude, which
produces counterterms related to the transverse component of the loop-polarisation vertex. Finally, we study the case with an external
photon, which produces the transient ones. We show that adding further external photons proceeds
identically and generates no new structures.

\subsection{Sewing tree-level subamplitudes}
We begin with a simple example where we construct the gauge-invariant contribution of the amplitude for $e^+(p_1)e^-(p_2) \to  \mu^-(p_3) \mu^+(p_4)$ proportional to $Q_e^2 Q_\mu^2$.

To make manifest the absence of additional collinear divergences in the sewing procedure, we use the projectors $P_{\mu\nu}({\ell_1})$ and $P_{\rho\sigma}({\ell_2})$, with the sewn momenta $\ell_1$ and $\ell_2$ flowing out of the $e^+e^-$ line into the $\mu^+\mu^-$ line. The amplitude can be pictorially represented by
\begin{equation}
\mathcal{A}^{(1),Q_e^2Q_\mu^2}_{e^+(p_1)e^-(p_2) \to \mu^-(p_3)\mu^+(p_4)}
=
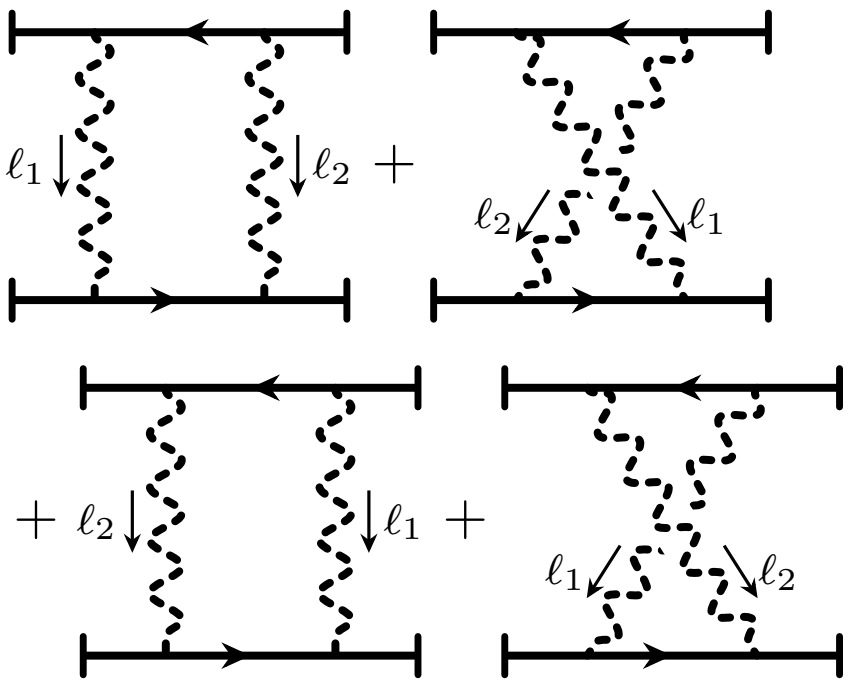
\begin{aligned}[c]
&\sewLad{sewGY}{\sewkone}{\sewktwo} + \sewLadX{sewGY}{\sewkone}{\sewktwo}
\\[4pt]
&+ \sewLad{sewGY}{\sewktwo}{\sewkone} + \sewLadX{sewGY}{\sewktwo}{\sewkone}
\end{aligned}\,,
\end{equation}
where we introduce the diagrammatic representation of the sewing propagator,
a dashed wavy line, whose expansion into the Feynman-gauge piece and the two
longitudinal ones is 
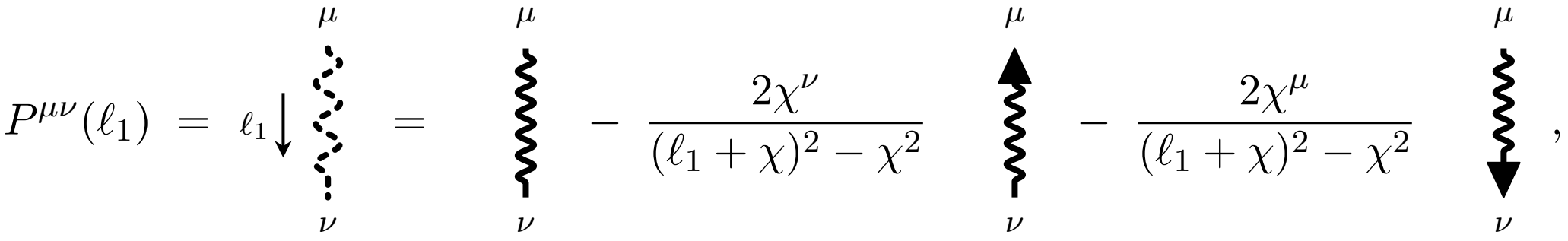
\begin{align}\label{eq:sewingpropdiag}
    P^{\mu\nu}({\ell_1}) \;=\; \sewglyphSewn
    \;&=\; \sewglyphG
    \;-\; \frac{2\chi^{\nu}}{({\ell_1}+\chi)^2-\chi^2}\;\sewglyphLmu
    \;-\; \frac{2\chi^{\mu}}{({\ell_1}+\chi)^2-\chi^2}\;\sewglyphLnu \,,
\end{align}
where the solid arrowhead marks the index that is contracted with the photon momentum, \ie the
leg made longitudinal by the projector.
All terms proportional to ${\ell_1}^\mu$, ${\ell_1}^\nu$, ${\ell_2}^\rho$, and ${\ell_2}^\sigma$—namely the additional contributions with respect to the Feynman-gauge result—cancel among the diagrams through the usual Ward-identity mechanism. For example:
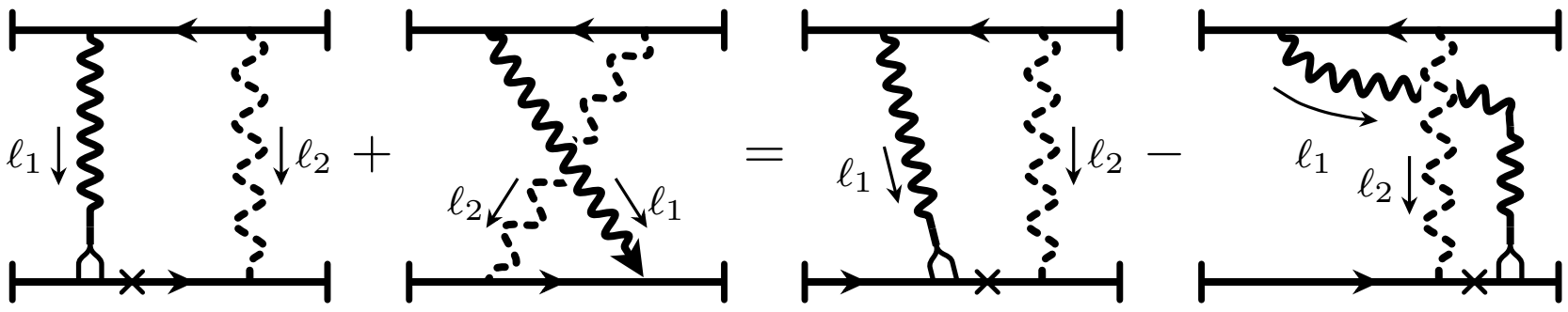
\begin{align}
    \begin{gathered}
    \exLadderCancellation
    \end{gathered}\,.
\end{align}
For the contributions with polarisations directed both above and below to cancel, the amplitude must be invariant under the exchange $({\ell_1} \leftrightarrow {\ell_2})$: a property that is automatically reproduced by the sewing procedure of building blocks. Therefore, the algebraic simplifications of the additional terms from the projectors $P({\ell_1})$ and $P({\ell_2})$ lead to the standard Feynman-gauge amplitude:
\begin{equation}
\mathcal{A}^{(1),Q_e^2Q_\mu^2}_{e^+(p_1)e^-(p_2) \to \mu^-(p_3)\mu^+(p_4)}
=
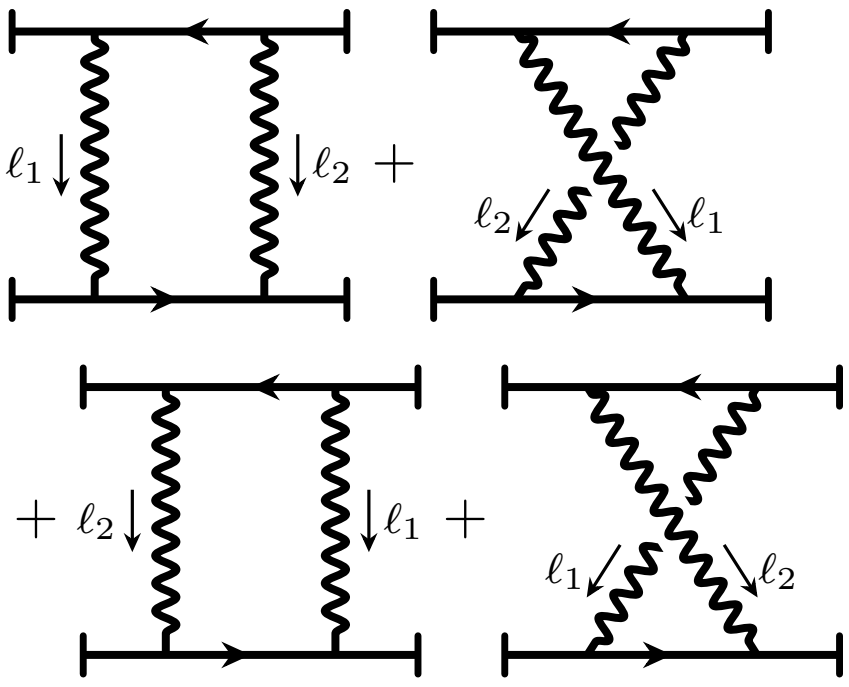
\begin{aligned}[c]
&\sewLad{qphot}{\sewkone}{\sewktwo} + \sewLadX{qphot}{\sewkone}{\sewktwo}
\\[4pt]
&+ \sewLad{qphot}{\sewktwo}{\sewkone} + \sewLadX{qphot}{\sewktwo}{\sewkone}
\end{aligned}\,.
\end{equation}
The sewing projectors are therefore not needed in this case since with the proper loop routing, the one-loop ladder diagrams are free of collinear divergences. However, the sewing procedure is a systematic tool for deriving collinear-finite integrands, as we will see in the next example, where the subamplitudes can develop new singularities in Feynman gauge in limits involving the sewing propagators.

\subsection{Sewing the one-loop blocks without external photons} 
We now focus on sewing the one-loop subamplitude together with the \bdry{} counterterms introduced in~\cref{sec:limits_and_obstacles}. We show that they generate additional effective counterterms within the sewing procedure, and that, through suitable algebraic simplifications analogous to those discussed in the lower-order case, the number of extra terms can be reduced to a minimal set. The remaining contributions are then interpreted as new counterterms to be added to the Feynman-gauge amplitudes. The two-loop contribution we focus on is:
 \begin{align}
\mathcal{A}^{(2),Q_e^4Q_\mu^2}_{e^+(p_1)e^-(p_2) \to  \mu^-(p_3) \mu^+(p_4)}=&\,i\,
\mathcal{A}^{(1),\mu\rho}_{e^+(p_1) e^-(p_2)\rightarrow \gamma({\ell_1},\mu)+\gamma({\ell_2},\rho)}\,\frac{-iP_{\mu\nu}({\ell_1})}{\ell_1^2}\,\frac{-iP_{\rho\sigma}({\ell_2})}{\ell_2^2}   \nonumber \\
&\,\mathcal{A}^{(0),\nu\sigma}_{\gamma({\ell_1},\nu)+\gamma({\ell_2},\sigma)\rightarrow \mu^-(p_3)+\mu^+(p_4)}\,.
\end{align}
All terms in $P_{\mu\nu}({\ell_1})P_{\rho\sigma}({\ell_2})$ proportional to ${\ell_1}^\nu$ and ${\ell_2}^\sigma$ cancel algebraically via the tree-level Ward identities applied to the fermion chain of $\mathcal{A}^{(0),\nu\sigma}_{\gamma({\ell_1},\nu)+\gamma({\ell_2},\sigma)\rightarrow \mu^-(p_3)+\mu^+(p_4)}$. We remain only with
\begin{align}
    i\,\frac{-i}{\ell_1^2}\,\frac{-i}{\ell_2^2}\left(\mathcal{A}^{(1),\nu\sigma}_{gg}+\mathcal{A}^{(1),\nu\sigma}_{{\ell_1}g}+\mathcal{A}^{(1),\nu\sigma}_{g{\ell_2}}+\mathcal{A}^{(1),\nu\sigma}_{{\ell_1}{\ell_2}}\right)\mathcal{A}^{(0)}_{\nu\sigma,\,\gamma({\ell_1},\nu)+\gamma({\ell_2},\sigma)\rightarrow \mu^-(p_3)+\mu^+(p_4)} \label{eq:leftoverAx}
\end{align}
where we have isolated the standard Feynman-gauge contribution,
\begin{align}
    \mathcal{A}^{(1),\nu\sigma}_{gg}\equiv\mathcal{A}^{(1),\mu\rho}_{e^+(p_1) e^-(p_2)\rightarrow \gamma({\ell_1},\mu)+\gamma({\ell_2},\rho)}g_\mu^\nu g_\rho^\sigma\,, \label{def:Agg}
\end{align}
and the additional terms
\begin{align}
    &\mathcal{A}^{(1),\nu\sigma}_{{\ell_1}g}\equiv \mathcal{A}^{(1),\mu\rho}_{e^+(p_1) e^-(p_2)\rightarrow \gamma({\ell_1},\mu)+\gamma({\ell_2},\rho)}\left(-2\frac{\ell_{1,\mu} \chi^\nu}{({\ell_1}+\chi)^2-\chi^2}\right)g_\rho^\sigma\,, \label{def:k1g}\\    &\mathcal{A}^{(1),\nu\sigma}_{g{\ell_2}}\equiv \mathcal{A}^{(1),\mu\rho}_{e^+(p_1) e^-(p_2)\rightarrow \gamma({\ell_1},\mu)+\gamma({\ell_2},\rho)}\left(-2\frac{\ell_{2,\rho} \chi^\sigma}{({\ell_2}+\chi)^2-\chi^2}\right)g_\mu^\nu\,, \label{def:gk2}\\
    &\mathcal{A}^{(1),\nu\sigma}_{{\ell_1}{\ell_2}}\equiv \mathcal{A}^{(1),\mu\rho}_{e^+(p_1) e^-(p_2)\rightarrow \gamma({\ell_1},\mu)+\gamma({\ell_2},\rho)}\left(-2\frac{\ell_{1,\mu} \chi^\nu}{({\ell_1}+\chi)^2-\chi^2}\right)\left(-2\frac{\ell_{2,\rho} \chi^\sigma}{({\ell_2}+\chi)^2-\chi^2}\right)\,. \label{def:k1k2}
\end{align}
The amplitude $\mathcal{A}^{(1),\mu\rho}_{e^+(p_1) e^-(p_2)\rightarrow \gamma({\ell_1},\mu)+\gamma({\ell_2},\rho)}$ contains the standard QED diagrams and the additional terms with the counterterms $\delta\slashed \Gamma_{\mathrm{LP}}(p_1,-{\ell_i};\ell)$ for solving the loop-polarisation issue related to the triangle corrections close to the external antifermion (and fermion). It also contains the counterterm-diagrams that tensor-reduce the fermion self-energy correction $\delta\slashed\Sigma({\ell_i}+p_1;\ell)$ for ${\ell_i}={\ell_1},{\ell_2}$. By applying algebraic simplification via Ward identities, we are left with the following contributions,
\begin{align}
\mathcal{A}^{(1),\nu\sigma}_{{\ell_1}g}
&=
\sewslot{\leftoverKoneGa} + \sewslot{\leftoverKoneGb} + \sewslot{\leftoverKoneGc} \nonumber\\
&\hspace{1.5em} + \sewslot{\leftoverKoneGd} + \sewslot{\leftoverKoneGe} + \sewslot{\leftoverKoneGf} \nonumber\\
&\hspace{1.5em} + \sewslot{\leftoverKoneGg} + \sewslot{\leftoverKoneGh}\,,
\\
\mathcal{A}^{(1),\nu\sigma}_{g{\ell_2}}
&=
\sewslot{\leftoverKtwoGa} + \sewslot{\leftoverKtwoGb} + \sewslot{\leftoverKtwoGc} \nonumber\\
&\hspace{1.5em} + \sewslot{\leftoverKtwoGd} + \sewslot{\leftoverKtwoGe} + \sewslot{\leftoverKtwoGf} \nonumber\\
&\hspace{1.5em} + \sewslot{\leftoverKtwoGg} + \sewslot{\leftoverKtwoGh}\,,
\\
\mathcal{A}^{(1),\nu\sigma}_{{\ell_1}{\ell_2}}
&=
\sewslot{\leftoverKoneKtwoa} + \sewslot{\leftoverKoneKtwob} + \sewslot{\leftoverKoneKtwoc} \nonumber\\
&\hspace{1.5em} + \sewslot{\leftoverKoneKtwod} + \sewslot{\leftoverKoneKtwoe} + \sewslot{\leftoverKoneKtwof} \nonumber\\
&\hspace{1.5em} + \sewslot{\leftoverKoneKtwog} + \sewslot{\leftoverKoneKtwoh}\,.
\end{align}

\noindent We can introduce the following counterterms, each given also as a blob with the external spinor and the propagators of its legs stripped off. As in \cref{sec:gluing_ct}, $\ell_i$ denotes the momentum entering the blob, as drawn, which is minus the sewn momentum of \cref{def:k1g,def:gk2,def:k1k2}; this is why the eikonal factors read $(\ell-\chi)^2-\chi^2$. The index at the open end of each photon is written in the diagrams: $\nu$ for $\ell_1$ and $\sigma$ for $\ell_2$, as in \cref{def:k1g,def:gk2,def:k1k2}, and $\mu$ for an on-shell external photon. A photon whose end at the blob, opposite to its open end, carries the solid arrowhead, or the pinch, is contracted there with its own momentum and contributes the factor $\chi$ with the index of its open end:
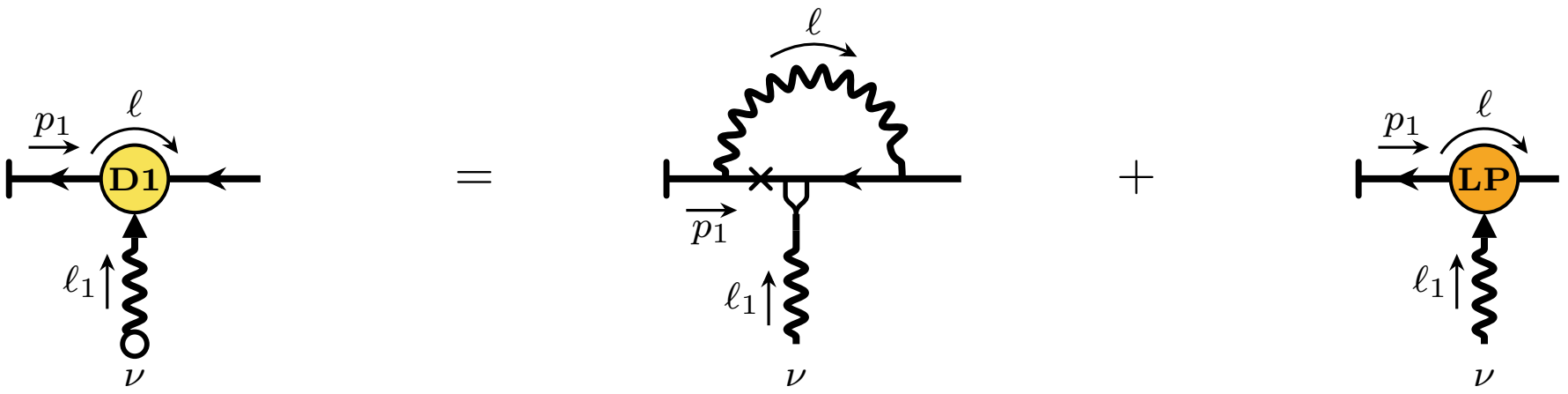
\begin{align}
    &\sewslot{\LHSdeltaGammaperp}\;=\;\sewslot{\RHSdeltaGammaperpa} + \sewslot{\RHSdeltaGammaperpb}  \nonumber\label{eq:defGammaperp}\\
    &\qquad\;=\;\frac{2\chi^{\nu}}{(\ell_1-\chi)^2-\chi^2}iQ\Big[\slashed\Sigma(p_1;\ell)-\ell_{1,\rho}\,\delta\slashed\Gamma^\rho_{\mathrm{LP}}(p_1,-\ell_1;\ell)\Big]\,,\\
    &\sewslot{\LHSdeltaSigmaperp}\;=\;\sewslot{\RHSdeltaSigmaperp}\nonumber\\
    &\qquad\;=\;iQ\,\frac{2\chi^{\nu}}{(\ell_1-\chi)^2-\chi^2}\,\delta\slashed\Sigma(p_1+\ell_1;\ell)\,, \label{eq:defSigmaPerp}\\
    &\sewslot{\LHSdeltaGammafourPT}\;=\;\sewslot{\RHSdeltaGammafourPT}\nonumber\\
    &\qquad\;=\;-iQ^2\,\frac{2\chi^{\sigma}}{(\ell_2-\chi)^2-\chi^2}\,\delta\slashed\Gamma^\nu_{\mathrm{LP}}(p_1,-\ell_1;\ell)\,. \label{eq:defGammaCTfourPT}
\end{align}
In the previous equations, the white blob at the end of a photon line restricts, as in \cref{sec:gluing_ct}, the counterterm to the topologies in which that photon is attached to an external (anti-)fermion. The counterterms $D_1$ and $D_{10}$ provide a genuine correction to the three-point one-loop vertex. Together with the tensor-reduced bubble insertion and the $\delta\slashed\Gamma^\mu_{\mathrm{LP}}$ 
counterterm, they ensure that the total three-point vertex $\slashed\Gamma^\mu$ is longitudinally oriented. We could incorporate them into the original 
counterterm $\delta\slashed\Gamma^\mu_{\mathrm{LP}}$ by defining
\begin{equation}
    \delta\tilde{\slashed\Gamma}^{\nu}_{\mathrm{LP}} = \delta\slashed\Gamma_{\mathrm{LP}}^{\nu} + \frac{1}{-iQ}\big(D_1^{\nu} + D_{10}^{\nu}\big) \,,
\end{equation}
which brings the construction closer to the formulation of the loop-polarisation counterterms introduced in~\citere{Anastasiou:2026kpm}.
However,  $D_2$, \cref{eq:defGammaCTfourPT}, depends exclusively 
on $\delta\slashed\Gamma_{\mathrm{LP}}^\mu$.

The same counterterms are needed when the photons are attached next to the external fermion $p_2$. We call these mirror rules $\tilde D_i$ and do not list them, since they follow from the $D_i$ by a fermion$\leftrightarrow$antifermion reflection. Their diagrams are the reflections of those of $D_i$, the fermion $p_2$ sitting on the right. Every pinch therefore moves to the other side of the insertion it is adjacent to (the LP, T or TR blob, or the self-energy on the external leg) and, by \cref{eq:ward_tree}, contributes a sign: a term with $n$ pinches picks up $(-1)^n$, and the Dirac chain is read in the reversed order. The photon labels and indices follow the reflected picture, which at $p_2$ means $\ell_1\leftrightarrow\ell_2$ and $\nu\leftrightarrow\sigma$. In their expressions $\delta\slashed\Gamma^\mu_{\mathrm{LP}}(p_2,k;\ell)$ is the loop-polarisation counterterm of the external fermion, with $p_2$ entering from the external leg as in the footnote to \cref{eq:fullTriangle}. By contrast, $\slashed\Sigma$, $\delta\slashed\Sigma$ and $\delta\slashed\Gamma^\mu_{T}$ keep the momentum entering from the left, \ie minus the sum of $p_2$ and of the photon momenta that enter the line between $p_2$ and the insertion, e.g.~$-p_2$ in $\tilde D_1$ and $-p_2-\ell_2$ in $\tilde D_{10}$.
By incorporating the rules $D_1$, $D_{10}$, $D_2$ of~\cref{eq:defGammaperp,eq:defSigmaPerp,eq:defGammaCTfourPT} and their mirrors, we fully account for all contributions generated by the sewing procedure 
in $\mathcal{A}^{(1),\nu\sigma}_{{\ell_1}g}$ and $\mathcal{A}^{(1),\nu\sigma}_{g{\ell_2}}$ 
within the Feynman gauge. We leave the UV renormalisation of these counterterms implicit. Their introduction also requires the corresponding UV approximations, as well as global UV counterterms when they are embedded within an additional loop. Their derivation closely follows that presented in the main text for the other counterterms, and the resulting expressions can be understood as the algebraic implementation of the Ward identities on the UV approximations of the amplitudes sewn with the sewing projectors.

The remaining contributions in $\mathcal{A}^{(1),\nu\sigma}_{{\ell_1}{\ell_2}}$ can be captured by introducing the counterterms $D_3$, $D_{11}$ and their mirrors:
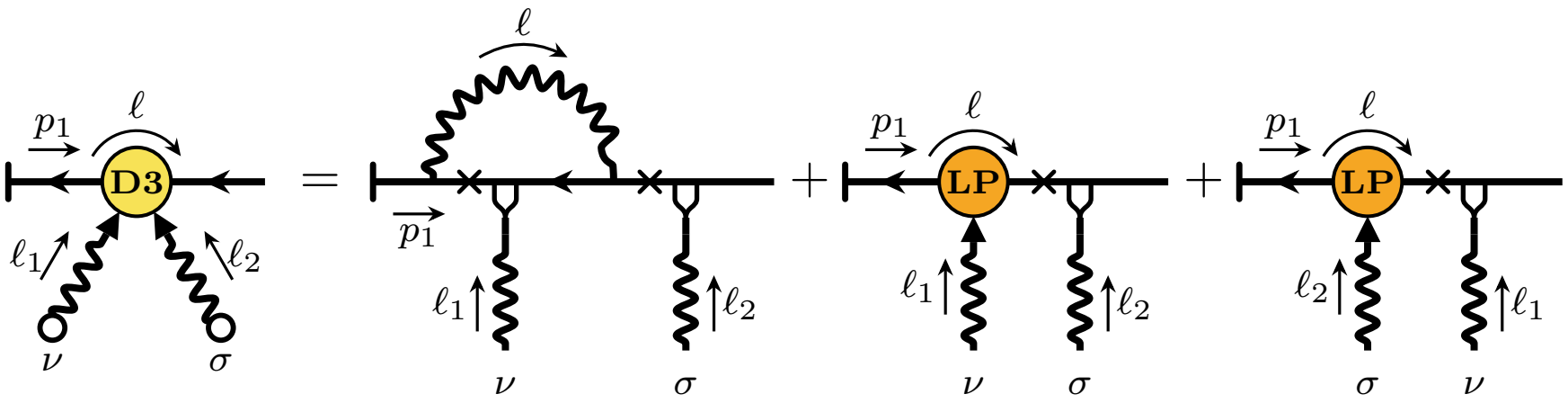
\begin{align}
    &\LHSdeltaGammaCC\;=\;\RHSdeltaGammaCCa + \RHSdeltaGammaCCb + \RHSdeltaGammaCCc \label{eq:defGammaCC}\\
    &\qquad\;=\;iQ^2\,\frac{4\chi^{\nu}\chi^{\sigma}}{[(\ell_1-\chi)^2-\chi^2][(\ell_2-\chi)^2-\chi^2]}\Big[\slashed\Sigma(p_1;\ell)-\sum_{i=1,2}\ell_{i,\rho}\,\delta\slashed\Gamma^\rho_{\mathrm{LP}}(p_1,-\ell_i;\ell)\Big]\,,\nonumber\\
    &\sewslot{\LHSdeltaSigmaCC}\;=\;\sewslot{\RHSdeltaSigmaCCa} + \sewslot{\RHSdeltaSigmaCCb} \label{eq:defSigmaCC}\\
    &\qquad\;=\;iQ^2\,\frac{4\chi^{\nu}\chi^{\sigma}}{[(\ell_1-\chi)^2-\chi^2][(\ell_2-\chi)^2-\chi^2]}\sum_{i=1,2}\delta\slashed\Sigma(p_1+\ell_i;\ell)\,.\nonumber
\end{align}
These new four-point Feynman rules are symmetric under the exchange of the photon momenta, and each of them is inserted once per pair of photons, since its right-hand side already contains both orderings. They are required to cancel the singularities introduced by the previous counterterms $D_1$, $D_{10}$, $D_2$ and their mirrors, \cref{eq:defGammaperp,eq:defSigmaPerp,eq:defGammaCTfourPT}, in the complementary limit to the one in which those counterterms were originally needed.
\subsection{Sewing the one-loop blocks with external photons} 
We now consider the presence of an external photon to introduce the counterterms associated with transient singularities arising in limits involving the on-shell photon momentum. We focus on the following contribution,
\begin{align}
\mathcal{A}^{(2),Q_e^5Q_\mu^2}_{e^+(p_1)e^-(p_2) \to  \mu^-(p_3) \mu^+(p_4)\gamma(p_5)}=&\,i\,
\mathcal{A}^{(1),\mu\rho}_{e^+(p_1) e^-(p_2)\rightarrow \gamma({\ell_1},\mu)\gamma({\ell_2},\rho)\gamma(p_5)}\,\frac{-iP_{\mu\nu}({\ell_1})}{\ell_1^2}\,\frac{-iP_{\rho\sigma}({\ell_2})}{\ell_2^2}   \nonumber \\
&\,\mathcal{A}^{(0),\nu\sigma}_{\gamma({\ell_1},\nu)\gamma({\ell_2},\sigma)\rightarrow \mu^-(p_3)\mu^+(p_4)}\,.
\end{align}
The algebraic cancellation of the additional terms proportional to ${\ell_1}^\nu$ and ${\ell_2}^\sigma$ proceeds exactly as in the case without photons. Consequently, the leftover can be decomposed as in~\cref{eq:leftoverAx}, with a straightforward extension of the definitions in~\cref{def:Agg,def:k1g,def:gk2,def:k1k2}. We focus here only on the non-trivial contributions in~\cref{eq:leftoverAx}, namely those that do not follow from a straightforward Ward-identity cancellation or from the cancellation mechanism discussed previously in absence of external photons:
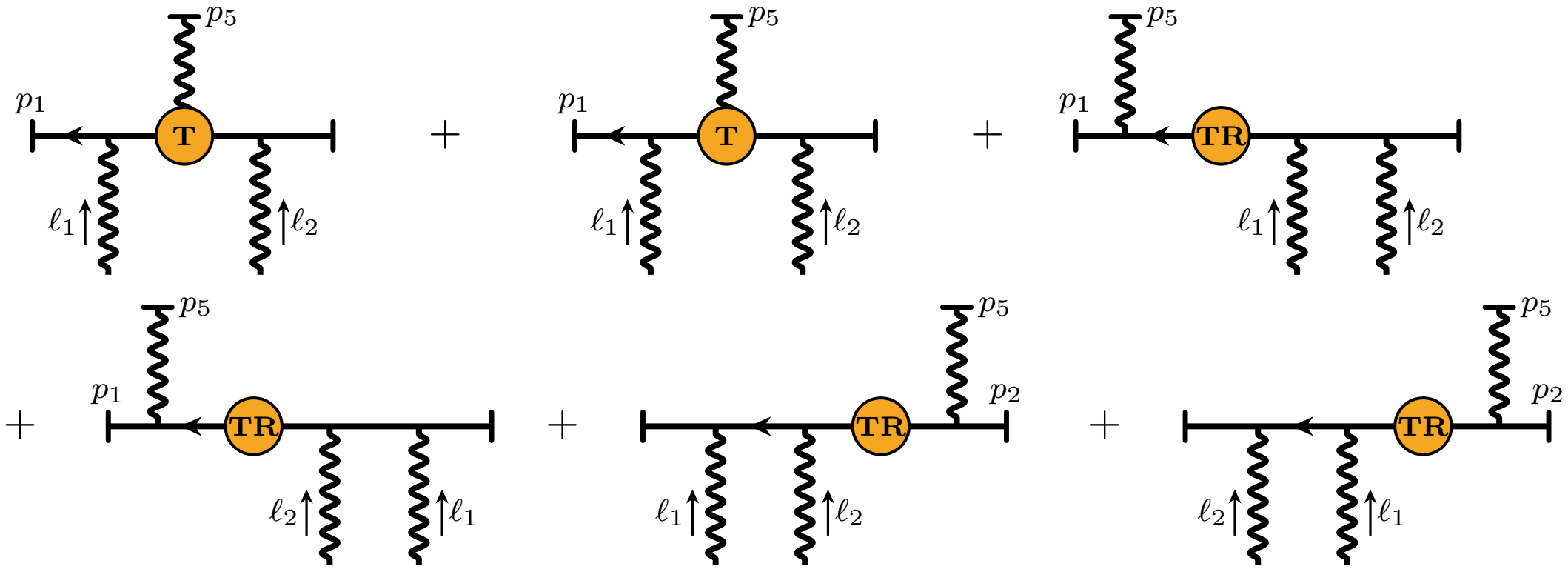
\begin{align}
    &\sewslot{\NonTrivialTransientDiagsa} + \sewslot{\NonTrivialTransientDiagsb} + \sewslot{\NonTrivialTransientDiagsc} \nonumber\\
&\hspace{1.5em} + \sewslot{\NonTrivialTransientDiagsd} + \sewslot{\NonTrivialTransientDiagse} + \sewslot{\NonTrivialTransientDiagsf} \,.\label{eq:nontrivialPHEXT}
\end{align}

No transient counterterms, $\delta\slashed\Gamma^\mu_{T}$, arise when a fermion or antifermion line is external, since in this case the one-loop triangle correction does not induce transient singularities associated with on-shell external photon momenta. In addition, the $\delta\Sigma$ contributions associated with topologies of the type shown below are either already included in the counterterms discussed in the absence of external photons, or cancel algebraically among the terms in $\mathcal{A}_{{\ell_1} g}$, $\mathcal{A}_{g {\ell_2}}$, and $\mathcal{A}_{{\ell_1} {\ell_2}}$:
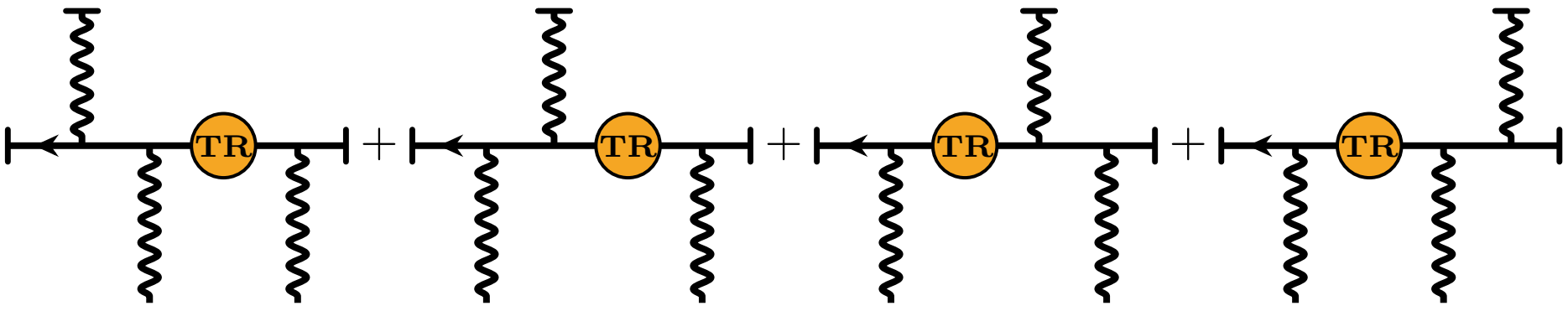
\begin{equation}\label{eq:noissuesTransient}
    \NoIssueTransientDiagsa + \NoIssueTransientDiagsb + \NoIssueTransientDiagsc + \NoIssueTransientDiagsd \,.
\end{equation}

\noindent The contributions described in~\cref{eq:nontrivialPHEXT} generate the following terms in the amplitude:
\begin{align}
\mathcal{A}^{(1),\nu\sigma}_{{\ell_1}g}
&\supset
\sewslot{\TRleftoverKoneGa} + \sewslot{\TRleftoverKoneGb} \nonumber\\
&\hspace{1.5em} + \sewslot{\TRleftoverKoneGc} + \sewslot{\TRleftoverKoneGd}\,,
\\
\mathcal{A}^{(1),\nu\sigma}_{g{\ell_2}}
&\supset
\sewslot{\TRleftoverKtwoGa} + \sewslot{\TRleftoverKtwoGb} \nonumber\\
&\hspace{1.5em} + \sewslot{\TRleftoverKtwoGc} + \sewslot{\TRleftoverKtwoGd}\,,
\\
\mathcal{A}^{(1),\nu\sigma}_{{\ell_1}{\ell_2}}
&\supset
\sewslot{\TRleftoverKoneKtwoa} + \sewslot{\TRleftoverKoneKtwob} \nonumber\\
&\hspace{1.5em} + \sewslot{\TRleftoverKoneKtwoc} + \sewslot{\TRleftoverKoneKtwod}\,.
\end{align}

These terms can be captured by introducing in Feynman gauge the counterterms $D_4$, $D_5$, $D_{12}$ and $D_7$, together with the mirrors $\tilde D_4$ and $\tilde D_7$, where $q$ is the momentum entering from the left leg of the blob and $p$ that of the on-shell external photon:
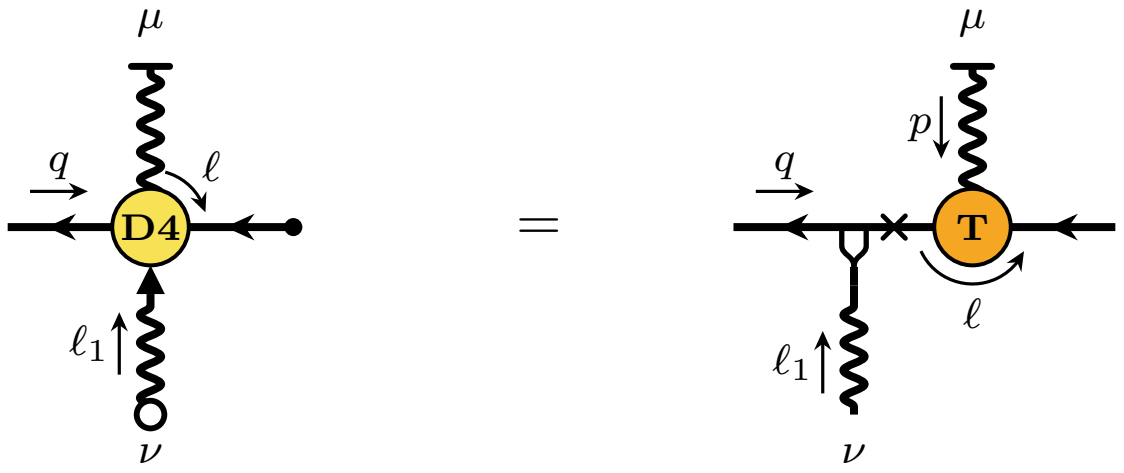
\begin{align}
    &\sewslot{\LHSdeltaGammaTCL}\;=\;\sewslot{\RHSdeltaGammaTCL}\nonumber\\
    &\qquad\;=\;iQ^2\,\frac{2\chi^{\nu}}{(\ell_1-\chi)^2-\chi^2}\,\delta\slashed\Gamma^\mu_{T}(q+\ell_1,-p;\ell) \,, \\
    &\sewslot{\LHSdeltaGammaTCC}\;=\;\sewslot{\RHSdeltaGammaTCCa} + \sewslot{\RHSdeltaGammaTCCb} \nonumber\\
    &\qquad\;=\;iQ^3\,\frac{4\chi^{\nu}\chi^{\sigma}}{[(\ell_1-\chi)^2-\chi^2][(\ell_2-\chi)^2-\chi^2]}\sum_{i=1,2}\delta\slashed\Gamma^\mu_{T}(q+\ell_i,-p;\ell) \,,\\
    &\sewslot{\LHSdeltaSigmaTC}\;=\;\sewslot{\RHSdeltaSigmaTCa} + \sewslot{\RHSdeltaSigmaTCb}\nonumber\\
    &\qquad\;=\;iQ\,\frac{2\chi^{\nu}}{(\ell_1-\chi)^2-\chi^2}\Big[\delta\slashed\Sigma(q+\ell_1;\ell)-\delta\slashed\Sigma(q;\ell)\Big] \,,\\
    &\sewslot{\LHSdeltaSigmaTCCLL}\;=\;\sewslot{\RHSdeltaSigmaTCCLL}\nonumber\\
    &\qquad\;=\;-iQ^2\,\frac{4\chi^{\nu}\chi^{\sigma}}{[(\ell_1-\chi)^2-\chi^2][(\ell_2-\chi)^2-\chi^2]}\,\delta\slashed\Sigma(q+\ell_1+\ell_2;\ell)\,.
\end{align}
Here, the black dot denotes an internal fermionic state in the amplitude, \ie a fermion line that is not contracted with an external spin polarisation. It may subsequently be connected to either an external or an internal photon. The counterterms $D_5$ and $D_{12}$ are their own mirrors.

The insertion of an additional external photon does not introduce novel counterterms related to the transient $\delta\slashed\Gamma_{T}$ insertion. Regarding the bubble insertion, we have already specified that we perform the tensor reduction of any fermionic self-energy. For this reason, in the amplitude we can now have diagrams like
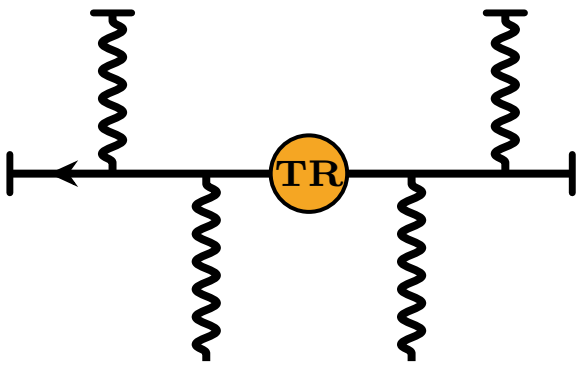
\begin{align}
    \sewslot{\twophotdiagdeltaS} \,,
\end{align}
which would require an extension of the counterterm $D_{11}$ in~\cref{eq:defSigmaCC} and of its mirror $\tilde D_{11}$ to a unique, more general counterterm $D_{8}$:
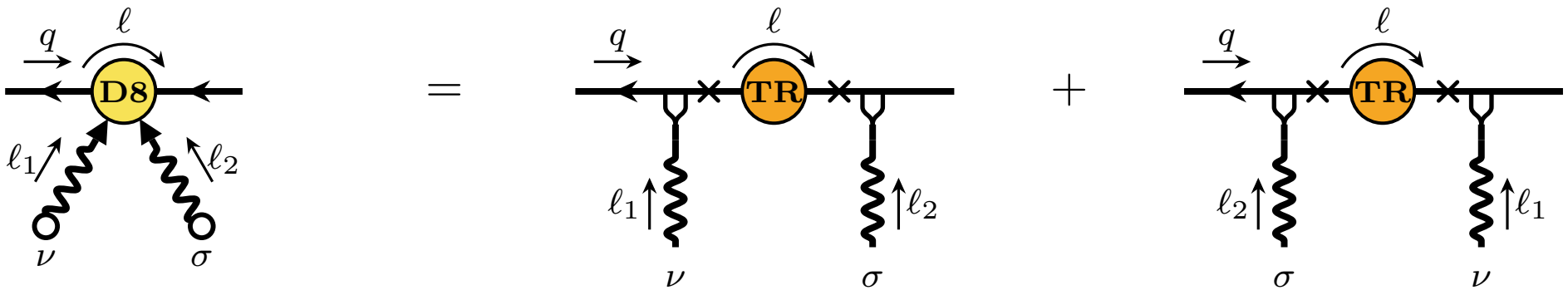
\begin{align}
    &\sewslot{\newLHSdeltaSigmaCC}\;=\;\sewslot{\newRHSdeltaSigmaCCa} + \sewslot{\newRHSdeltaSigmaCCb} \nonumber\\
    &\qquad\;=\;iQ^2\,\frac{4\chi^{\nu}\chi^{\sigma}}{[(\ell_1-\chi)^2-\chi^2][(\ell_2-\chi)^2-\chi^2]}\sum_{i=1,2}\delta\slashed\Sigma(q+\ell_i;\ell)\,,
\end{align}
where the fermions could be external or internal, so that $D_{11}$ and $\tilde D_{11}$ are recovered for $q=p_1$ and $q=-p_2-\ell_1-\ell_2$. In the same way, $D_6$ of \cref{sec:gluing_ct},
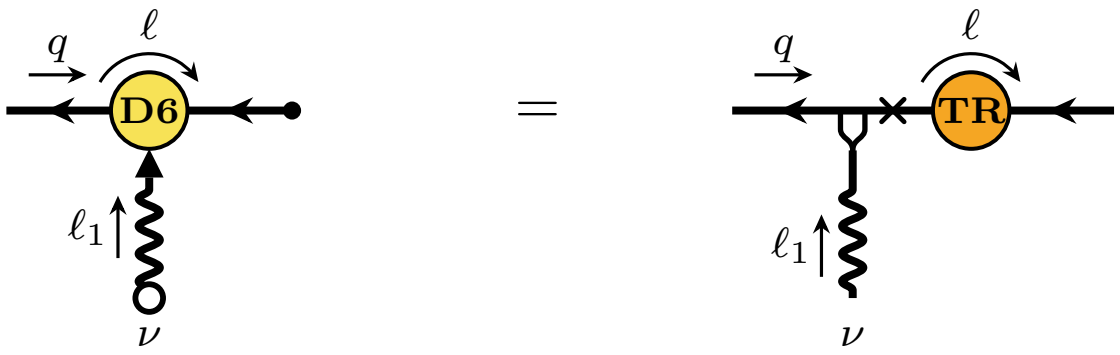
\begin{align}
    &\sewslot{\LHSfinaldeltaSigmaL}\;=\;\sewslot{\RHSfinaldeltaSigmaL}
    \;=\;iQ\,\frac{2\chi^{\nu}}{(\ell_1-\chi)^2-\chi^2}\,\delta\slashed\Sigma(q+\ell_1;\ell)\,,
\end{align}
and its mirror $\tilde D_6$ contain $D_{10}$, $\tilde D_{10}$ and $D_{12}$ as special cases, and $D_8$ is its own mirror.

\paragraph{Truncated Ward-identity chain.} The last rule, $D_9$, is the dual of the third diagram of \cref{eq:leftover}; its mirror $\tilde D_9$ is the dual of the mirror diagram at $p_2$. The Ward-identity chain of the same-line photon $\ell_2$ stops at the photon $k_1$ closest to $p_1$, external or exchanged with another line, since one step further $\ell_2$ would become a self-energy correction of the amputated external leg. The rule reads
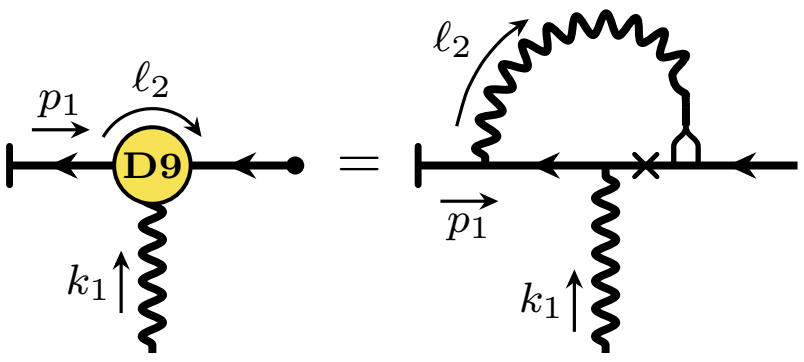
\begin{align}
    &\LHSdeltaSigmaBdyL\;=\;\RHSdeltaSigmaBdyL
    \;=\;-2iQ^3\,\frac{\slashed\chi\,(\slashed p_1-\slashed\ell_2)\,\gamma^\nu}{\ell_2^2\,(p_1-\ell_2)^2\left[(\ell_2+\chi)^2-\chi^2\right]}\,,
\end{align}
where $\nu$ is the index of $k_1$, at whose vertex $\ell_2$ is injected back into the line, and the rest of the diagram is the Feynman-gauge one. Their $\chi$ is the one of the $\chi$-modified propagator of \cref{eq:1loop_no_ward}, with $\ell_2$ oriented as drawn. They are inserted only when a TR insertion sits on the same fermion line between two of its photons, $k_i$ and $k_{i+1}$ with $1\le i\le n-1$, and integrate to zero because the TR insertion does.

\def\qsection{C_ff}\section{The form-factor subtraction scheme}\label{sec:FFscheme}
The scalar factors defined in \cref{sec:localfact} encode the universal infrared structure of charged pairs of fermions (dipoles) which is sufficient for our subtraction formula in~\cref{eq:F1_F2}. In this appendix, we show how the same can be achieved by replacing the scalar factors by suitable combinations of physical amplitudes: the electromagnetic form factor of a massless
fermion pair, $\gamma^*\to f\bar f$. 
This corresponds to an alternative finite-remainder scheme, in the spirit of
\citeres{Anastasiou:2026kpm,Haindl:2025jte}. 
The vector form factor is the natural reference: the current is neutral, and the amplitude has exactly one soft dipole and two collinear
directions, and its local renormalisation is given by the same counterterms of \cref{sec:uv}. 
An alternative amplitude that can serve as input for the subtraction is the integrand for Higgs-boson production via a Yukawa interaction, though we do not investigate this direction further in this paper as it would require a separate UV regularisation from the one discussed in \cref{sec:uv}.

Let $\slashed \Gamma^{(L)\mu}_Q(p_a,p_b;\ell_1,\ldots,\ell_L)$ be the $L$-loop vertex integrand for
a fermion of charge $Q$ (UV and \bdry{} counterterms included), canonically routed and symmetrised by $\Sym$ of \cref{sec:canonical_routings} and normalised so that $\Gamma^{(0)\mu}=\gamma^\mu$. 
With it we define the local form-factor ratio 
\begin{align}\label{eq:FFratio}
    &f^{(L)}_{Q}(s_{ab};\ell_1,\ldots,\ell_L)\;\equiv\;
    \frac{\mathrm{Tr}\big[\slashed p_b\,\slashed \Gamma^{(L)\mu}_{Q}\,\slashed p_a\,\gamma_\mu\big]}
         {4(2-d)\,p_a\cdot p_b}\,,
\end{align}
so that $f_Q^{(0)}=1$ and we decompose the one- and two-loop form-factor ratios by isolating their dependence on the fermion charges:
\begin{align}
    f^{(1)}_Q=Q^2 f^{(1)}\,,\qquad f^{(2)}_Q=Q^4 f^{(2)}_{\gamma}+Q^2\,\nf{2}\,f^{(2)}_{f}\,.
\end{align}
After integration, $f^{(1)}_Q$
and $f^{(2)}_Q$ are the coefficients of the massless form factor, known analytically~\cite{Moch:2005tm,Gehrmann:2005pd}.
With $Q_i$ the signed (outgoing) charge of leg $i$, the one-loop subtraction factor is the sum of the form factors
of all dipoles,
\begin{align}\label{eq:FF1}
    \Kff^{(1)}=-\frac12\sum_{i\neq j} Q_i Q_j\, f^{(1)}(s_{ij})\,,
\end{align}
where $i,j$ label external fermionic states, which include the case of $j$ being the antiparticle of $i$ where $Q_iQ_j f^{(1)}=-f_{Q_i}^{(1)}$. The integrand $\Kff^{(1)}$ reproduces the factor $\hat{\mathcal{K}}^{(1)}$ up to finite terms. We therefore define the finite remainder in the form-factor scheme as follows
\begin{align}
        \HFF^{(1)}=\A^{(1)}_r-\Sym\,\hatKff^{(1)}\A^{(0)}\,.
\end{align}
The operational properties of $\hatKff$ can be understood from the factor of the scalar subtraction $\mathcal{\hat K}$: it acts on the integrand by introducing photon connections between fermion lines, which are then symmetrised where necessary.

We introduce the genuine two-loop factor as
\begin{equation}\label{eq:FF2}
    \Kff^{(2)}=\frac12\sum_{i} Q_i^4\,\tilde f^{(2)}_{\gamma}(s_{i\bar i})
    \;-\;\frac12\,\nf{2}\sum_{i\neq j} Q_iQ_j\, f^{(2)}_{f}(s_{ij})\,,
    \qquad \tilde f^{(2)}_{\gamma}\equiv f^{(2)}_{\gamma}-\tfrac12\big(f^{(1)}\big)^2\,,
\end{equation}
where $i$ runs over the external fermionic legs, each line contributing twice, through $i$ and $\bar\imath$, and the $\tfrac12\big(f^{(1)}\big)^2$ subtraction accounts for the exponentiation of the one-loop factor. 
The two-loop form-factor $\Kff^{(2)}$ reproduces
$\hat{\mathcal{K}}^{(2)}$ up to finite terms: the $\nf{2}$ contribution of $\Kff^{(2)}$ corresponds to the fermionic 
loop correction to the lower-order subtraction, while the contribution proportional to $Q_i^4$ has the same 
poles after integration of the sum $\delta \mathcal{C}_i^{(2,sc)}+\delta \mathcal{C}_i^{(2,dc)}$. 
The finite remainder reads
\begin{align}
    \HFF^{(2)}=\A^{(2)}_r
  -\Sym\,\big(\hatKff^{(1)}\,\HFF^{(1)}\big)
  -\frac{1}{2!}\,\Sym\,\big(\hatKff^{(1)}\big)^2\A^{(0)}
  -\Sym\,\hatKff^{(2)}\A^{(0)}\,,
\end{align}
with the same structure as \cref{eq:F1_F2}. 

The integrands of the form factors used to define the form-factors $\Kff$ must themselves satisfy local factorisation: $\Gamma^{\mu}_Q$ includes the \bdry{}
counterterms of \cref{sec:factorisation}, in particular
$\delta\slashed\Gamma^{\,\mu}_{\mathrm{LP}}$ of \cref{eq:loopPol_ct_1} and
$\delta\mathcal{C}^{\perp}_i$ of \cref{eq:deltaCiperp}, which removes the transverse
commutator of \cref{sec:NFCperp}. Its projection then reproduces in the
triple-collinear region the full combination of \cref{eq:coll_double_result}, including
$\delta\mathcal{C}^{(2,dc)}$.

We conclude with a few remarks on the comparison between the two schemes. The scalar subtraction is compact and, being
formulated in terms of elementary scalar integrals, provides analytic control over the
poles and the finite remainder, and it proves the finiteness of the form-factor scheme.
The form-factor scheme trades the construction of the two-loop scalar factor for a vertex
amplitude whose integrated value is known in closed form. 
It would be interesting to compare their numerical performance, which we expect to depend on how closely the process K-factor resembles the form-factor ratio. 
Building on \citere{Anastasiou:2026kpm} (where the form-factor subtraction is based on QCD integrands for Higgs-boson production and is applied to a single charged dipole, but follows the same logic as the one presented here), the form-factor scheme appears promising at the cross-section level. There, the combination of real and virtual corrections reduces the calculation to the difference between the physical K-factor of the process of interest and that of Higgs production. Conversely, the availability of a new analytic subtraction formulated entirely in terms of scalar quantities as in \cref{sec:newsubtraction} opens the possibility of matching its structure directly to that of real-radiation subtraction frameworks.

\bibliographystyle{apsrev4-1}
\bibliography{biblio}

\end{document}